\documentclass[aps,prd,superscriptaddress,amsmath,amssymb,reprint,nofootinbib,floatfix]{revtex4-2}
\usepackage{graphicx}
\usepackage{amsmath}
\usepackage{booktabs}
\usepackage{xcolor}
\usepackage[colorlinks=true,linkcolor=red,citecolor=blue,urlcolor=blue]{hyperref}
\providecommand{\GRoneD}{\texttt{GR1D}}

\begin{document}

\title{Radial stability and nonlinear dynamics of two-fluid neutron stars across multiple turning points}

\author{Asim Kumar Saha}
\affiliation{Indian Institute of Science Education and Research Bhopal, Bhopal 462066, India}
\author{Ritabrata Das}
\affiliation{Indian Institute of Science Education and Research Bhopal, Bhopal 462066, India}
\author{Ritam Mallick}
\email{mallick@iiserb.ac.in}
\affiliation{Indian Institute of Science Education and Research Bhopal, Bhopal 462066, India}

\begin{abstract}
Neutron stars that contain dark matter (DM) coupled to the hadronic matter (HM) only through gravity are two-fluid stars with two separately conserved particle numbers. We study their radial stability with linear perturbation theory and general-relativistic two-fluid hydrodynamics. Along sequences of fixed DM particle number, the lowest radial mode changes sign at the mass maximum to within $5\times10^{-5}$ in central density for DM fractions up to $20\%$, where the Jacobian of the two particle numbers vanishes, whereas sequences of fixed DM fraction miss the onset by up to $7\times10^{-3}$. The radial spectrum splits into two families. DM-dominated modes are oscillations of the DM inside an almost rigid hadronic star, held up mainly by the hadronic gravity acting on the relative displacement of the fluids; co-moving modes carry the instability. Following one sequence through three turning points, one more co-moving mode becomes unstable at each, while the DM family stays stable. Nonlinear evolutions reproduce the predicted frequencies and growth rates and the collapse or migration of unstable stars. The mode families and the turning-point behaviour are reproduced when the equations of state of the two fluids are exchanged, so they do not depend on whether the dominant fluid is the stiffer or the softer one. These results provide the equilibrium benchmark for the accretion-induced collapse studied in a companion Letter.
\end{abstract}

\maketitle

\section{Introduction}\label{sec:intro}
Neutron stars (NSs) are natural laboratories for matter under extreme conditions. Their mass, radius and oscillation frequencies are governed by the equation of state (EOS)~\cite{Glendenning2000,LattimerPrakash2007,Ozel_2016}, which is constrained by gravitational-wave detections, X-ray timing and mass--radius measurements~\cite{Abbott2017,Bogdanov_2019,Bogdanov_2021,Abbott_2018,De_2018,Miller_2019,Riley_2021,Fasano_2019}. NSs can also capture dark matter (DM) over their lifetime, or form in environments rich in it~\cite{Goldman1989,deLavallaz2010,Kouvaris2012,Guver2012,Bramante2014,Baryakhtar2017,Kouvaris2015,Shawqi2024}, which makes them probes of a DM sector that laboratory searches have not yet found~\cite{Bertone2018}. The DM can form a compact core, an extended halo, or be distributed throughout the star~\cite{Das2020,Leung2013,Giangrandi2022,Sun2023,Konstantinou2024,Kumar2025,karan2026}. It can be absorbed into a single effective EOS that allows for DM--baryon interactions~\cite{Panotopoulos2017,Dutra2022,Lourenco2022}, and it can also affect the thermal evolution and stability of the star, through self-interaction, annihilation and accretion~\cite{Chen2018,Avila2024,Fuller2014,Kumar2022,Acevedo2020,Ilie2020,Issifu2025,Robles2025}. If instead the DM does not interact with ordinary matter except through gravity, the star is a two-fluid object: a hadronic fluid (HM) and a DM fluid, each with its own EOS, each conserving its own baryon number, and both sourcing one metric~\cite{Ivanytskyi2019,Das2020,Giangrandi2022,Mariani2023,Barbat2024,Mafa2024}. Two questions then arise that have a textbook answer for ordinary stars. Where along a sequence of equilibria does the star become radially unstable? And can a star that is stable be driven to collapse by adding DM to it? DM-induced collapse underlies NS bounds on asymmetric DM~\cite{KouvarisTinyakov2011,Kouvaris2012,Bramante2014} and has been proposed as a source of black holes below the NS maximum mass~\cite{Takhistov2021,Dasgupta2021}.

For a single fluid, the first question is settled by the turning-point criterion: the fundamental radial mode passes through zero frequency at the maximum of the mass along the sequence, which is also where the baryon number is maximal~\cite{Chandrasekhar1964,Bardeen_1966,Sorkin1982,Friedman1988}. A two-fluid star has two conserved baryon numbers, $N_{\rm HM}$ and $N_{\rm DM}$, and its equilibria form a two-parameter family. The appropriate generalization is that a zero-frequency mode exists where the Jacobian of $(N_{\rm HM},N_{\rm DM})$ with respect to the two central densities vanishes~\cite{Henriques1990,Leung2012,Kain2021,Hippert2023}, a criterion recently proven equivalent to the vanishing of a radial-mode frequency~\cite{Chen2025}, and spherically symmetric evolutions with fermionic DM have shown that static solutions beyond this critical curve collapse~\cite{Gleason2022}. Stellar oscillations probe the interior of a star and its stability, and the radial modes of single-fluid stars obey a Sturm--Liouville problem~\cite{Chandrasekhar1964,Gondek1997,Kokkotas2001,Sagun2020,Sun2021,Sen2022,Routaray2023,Li2024,Misner1973,Chanmugam_1977}. Non-radial modes couple to spacetime perturbations and radiate gravitational waves~\cite{Thorne1967,Lindblom1983,Detweiler1985,Kokkotas1992,Andersson1998,Benhar2004}; they have recently been extended to realistic EOSs and exotic matter~\cite{Roy2024,Kumar_A_2024,Roy2025,Guha2025,Jyothilakshmi2025,Zheng2023,Gao2025} and to DM-admixed stars~\cite{Sotani2025,Thakur2024,Kumar2026,Zheng2026}. Linear radial modes of two-fluid stars have been studied in detail~\cite{Leung2012,Caballero2024,Kumar_A_2025}.

This paper addresses the first question in full: where two-fluid stars lose radial stability, which mode carries the instability, and what happens at later turning points. We combine the linear radial modes with general-relativistic two-fluid hydrodynamics, so that each statement about stability is checked by an evolution. A companion Letter~\cite{CompanionPRL} uses these results as the equilibrium benchmark for the second question, the collapse of stable stars by accreted DM. Section~\ref{sec:formalism} presents the formalism: the two-fluid equilibria and equations of state (Sec.~\ref{sec:equil}), the radial perturbations (Sec.~\ref{sec:pert}) and the hydrodynamic scheme (Sec.~\ref{sec:hydro}). Section~\ref{sec:results} gives the results: tests of the code (Sec.~\ref{sec:tests}), the stability boundary (Sec.~\ref{sec:boundary}), the two families of radial modes (Sec.~\ref{sec:families}), the later turning points (Sec.~\ref{sec:later}) and the nonlinear evolution of the onset (Sec.~\ref{sec:onset}). Section~\ref{sec:disc} discusses the results and gives our conclusions. The derivation of the two-fluid hydrodynamic equations is given in Appendix~\ref{app:hydrodynamics}; Appendix~\ref{app:swap} repeats the perturbative analysis with the equations of state of the two fluids exchanged.

\section{Formalism}\label{sec:formalism}

\subsection{Equations of state}\label{sec:equil}
\emph{Cold equations of state.} Both fluids are single polytropes, $P_i=K_i\rho_i^{\Gamma_i}$, with specific internal energy $\epsilon_i=K_i\rho_i^{\Gamma_i-1}/(\Gamma_i-1)$ and energy density $e_i=\rho_i(1+\epsilon_i)$. The parameters are listed in Table~\ref{tab:eos}. Densities are given in units $G=c=M_\odot=1$ (i.e.\ in $M_\odot^{-2}$); the codes use geometrized SI units, in which $10^{-10}\,{\rm m^{-2}}$ corresponds to $2.180\times10^{-4}\,M_\odot^{-2}$ ($1.35\times10^{14}\,{\rm g\,cm^{-3}}$), and we use $M_\odot=1476.6$~m. With these parameters the single-fluid HM star reaches a maximum gravitational mass of $2.2176\,M_\odot$ and a maximum baryonic mass of $2.4361\,M_\odot$ at $\rho_{c}=1.735\times10^{-3}\,M_\odot^{-2}$. Baryon numbers $N_i$ are quoted as rest masses in $M_\odot$; offsets in $N_{\rm HM}$ (baryonic mass $M_{b,\rm HM}$) are distinct from gravitational masses $M$.

\begin{table}[tb]
\caption{Polytropic parameters. $K$ is given in SI-geometrized units, where $P$ and $\rho$ are both in m$^{-2}$, and in units $G=c=M_\odot=1$.}
\label{tab:eos}
\begin{tabular}{lccc}
\toprule
Fluid & $\Gamma$ & $K$ [m$^{2(\Gamma-1)}$] & $K$ [$G=c=M_\odot=1$] \\
\midrule
Hadronic matter (HM) & 2.000 & $4.0\times10^{8}$ & 183.5 \\
Dark matter (DM) & 1.795 & $8.0\times10^{7}$ & 731 \\
\bottomrule
\end{tabular}
\end{table}

\subsection{Radial perturbations}\label{sec:pert}
We label the fluids \(i \in \{\mathrm{1}, \mathrm{2}\}\), where 1 and 2 are the inner and outer fluids respectively. Each fluid has its own energy density $e_i$, pressure $P_i$ and barotropic equation of state $P_i=P_i(e_i)$. Both fluids source a single static, spherically symmetric metric, given by Eq.~\eqref{eq:metric_hydro} in the static limit with $\alpha=e^{\nu}$ and $X=e^{\lambda}$. The equilibrium configurations solve the two-fluid TOV system
\begin{gather}
m'=4\pi r^2 e_T,\qquad  
\nu'=e^{2\lambda}\left(\frac{m}{r^2}+4\pi r P_T\right),\nonumber \\[3 pt]
P_i'=-\mathcal{H}_i\,\nu',
\label{eq:tov}
\end{gather}
where a prime denotes $d/dr$, $e_T=e_1+e_2$ and $P_T=P_1+P_2$ are the total energy density and pressure, and $\mathcal{H}_i\equiv e_i+P_i$ is the enthalpy density of fluid $i$. The metric is shared and each fluid is in hydrostatic equilibrium separately, so each fluid has its own surface radius $R_i$, defined by $P_i(R_i)=0$. We denote the fluid with the smaller radius by 1 and the other by 2. The adiabatic index of each fluid is $\gamma_i P_i=c_i^2\,\mathcal{H}_i$, with sound speed $c_i^2=dP_i/de_i$.
We perturb each fluid by a radial Lagrangian displacement $\delta r_i=\xi_i(r)\,e^{i\omega t}$, so that $\omega^2>0$ represents an oscillation and $\omega^2<0$ an instability. The two fluids share the metric, and the frequency $\omega$. We use the renormalised displacements $\zeta_i\equiv r^2e^{-\nu}\xi_i$. The linearised equations keep the structure of the single-fluid problem, with one set of coefficients for each fluid:
\begin{equation}
\mathcal{W}_i=\frac{e^{3\lambda+\nu}\mathcal{H}_i}{r^2},\qquad
\mathcal{P}_i=\frac{e^{\lambda+3\nu}\gamma_i P_i}{r^2},
\label{eq:WP}
\end{equation}
\begin{equation}
\mathcal{Q}^{(0)}_i=\frac{e^{\lambda+3\nu}\mathcal{H}_i}{r^2}
\left[(\nu')^2+\frac{4\nu'}{r}-8\pi e^{2\lambda}P_T\right].
\label{eq:Q0}
\end{equation}
Here $\mathcal{W}_i$ is the inertia of fluid $i$, $\mathcal{P}_i$ its pressure stiffness, and $\mathcal{Q}^{(0)}_i$ the gravitational potential term. Eq.~\eqref{eq:Q0} is the single-fluid potential with the pressure in the last term replaced by the total pressure $P_T$. Throughout, $j$ denotes the other fluid ($j\neq i$). The gravitational coupling between the fluids introduces the new quantities
\begin{align}
f_i&=\frac{4\pi}{r}\,e^{3\lambda+3\nu}\,\gamma_iP_i\,\mathcal{H}_j ,\nonumber\\[3pt]
\kappa_i&=4\pi r\,e^{2\lambda}\mathcal{H}_i=\frac{f_j}{\mathcal{P}_j},
\label{eq:fkappa}
\end{align}
\begin{align}
\mathcal{G}&=\frac{4\pi}{r}\,e^{3\lambda+3\nu}\,\mathcal{H}_1\mathcal{H}_2 ,\nonumber\\[3pt]
\mathcal{K}&=\kappa_1f_2+\kappa_2f_1 ,\nonumber\\[3pt]
\mathcal{S}&=-\frac{\mathcal{G}}{r}-\mathcal{K},
\label{eq:GKS}
\end{align}
\begin{align}
f_i'={}&f_i\bigg[-\frac{1}{r}+12\pi r\,e^{2\lambda}\left(e_T+P_T\right)\nonumber\\
&\qquad-\nu'\left(2+\frac{1}{c_i^2}+\frac{1}{c_j^2}\right)\bigg]\nonumber\\[3pt]
&+\mathcal{G}\,\big(c_i^2\big)' .
\label{eq:fprime}
\end{align}
Here $f_i$ is the pressure response of fluid $i$ to the displacement of fluid $j$, $\kappa_i$ is the change in the metric caused by fluid $i$, and $\mathcal{G}$, $\mathcal{K}$ and $\mathcal{S}$, which are symmetric under $1\leftrightarrow2$, carry the mutual gravitational pull of the two fluids. All coupling quantities in Eqs.~\eqref{eq:fkappa}--\eqref{eq:fprime} vanish when the other fluid is absent ($\mathcal{H}_j=0$), except $\kappa_i$. Eq.~\eqref{eq:fprime} contains $(c_i^2)'$, so the sound-speed profile of each equation of state must be smooth.

These coefficients define a coupled second-order Sturm--Liouville system for $\zeta_1$ and $\zeta_2$. Instead of integrating that system directly, we rearrange the coefficient expressions into an equivalent first-order form, which avoids derivatives of the coupling terms. For each fluid we define the following quantity
\begin{equation}
\eta_i\equiv\mathcal{P}_i\,\zeta_i'-f_i\,\zeta_j ,
\label{eq:eta}
\end{equation}
and the problem becomes four first-order equations,
\begin{align}
\frac{d\zeta_i}{dr}&=\frac{\eta_i}{\mathcal{P}_i}+\kappa_j\,\zeta_j ,\nonumber\\
\frac{d\eta_i}{dr}&=-\left(\omega^2\mathcal{W}_i+\mathcal{Q}_i\right)\zeta_i+\mathcal{S}\,\zeta_j-\kappa_i\,\eta_j ,
\label{eq:firstorder}
\end{align}
for $i=1,2$, with the diagonal potential
\begin{equation}
\mathcal{Q}_i=\mathcal{Q}^{(0)}_i-\frac{\mathcal{G}}{r}+f_i'-\kappa_j f_i .
\label{eq:Qi}
\end{equation}
Eqs.~\eqref{eq:firstorder} hold for $0<r<R_1$. The coefficient $\kappa_i=f_j/\mathcal{P}_j$ remains finite everywhere, so no division by a vanishing pressure occurs near $R_1$. In the region $R_1<r<R_2$ only fluid 2 is present. There $\mathcal{H}_1=0$ gives $f_i=\mathcal{G}=\mathcal{K}=\mathcal{S}=\kappa_1=0$, and the system reduces to
\begin{equation}
\frac{d\zeta_2}{dr}=\frac{\eta_2}{\mathcal{P}_2},\qquad
\frac{d\eta_2}{dr}=-\left(\omega^2\mathcal{W}_2+\mathcal{Q}^{(0)}_2\right)\zeta_2 ,
\label{eq:outer}
\end{equation}
which is the single-fluid system for fluid 2, evaluated in the metric of the whole star. In the limit $\mathcal{H}_j\to0$ throughout the star, Eqs.~\eqref{eq:firstorder} reduce to the single-fluid pair with $\eta=\mathcal{P}\zeta'$.

The system~\eqref{eq:firstorder}--\eqref{eq:outer} is closed by four boundary conditions. (i) \emph{Regularity at the centre.} For each fluid,
\begin{equation}
\zeta_i=\zeta_{0i}\,r^3+\mathcal{O}(r^5),\qquad
\eta_i(0)=3\,\zeta_{0i}\,e^{3\nu_c}\gamma_iP_{c,i},
\label{eq:bc_centre}
\end{equation}
where the subscript $c$ denotes central values. Regularity leaves a two-parameter family of solutions, labelled by $\eta_1(0)$ and $\eta_2(0)$. The equations are linear, so the overall scale is arbitrary. The ratio $\eta_2(0)/\eta_1(0)$, however, is not free: it is fixed together with $\omega^2$ by the surface conditions, and it sets the relative amplitude of the two fluids in a given mode. (ii) \emph{Inner surface.} The Lagrangian pressure perturbation of fluid 1 vanishes at its surface, which requires
\begin{equation}
\eta_1(R_1)=0 ,
\label{eq:bc_R1}
\end{equation}
with $\zeta_1$, $\zeta_1'$ and $\zeta_2$ finite. (iii) \emph{Matching at $R_1$.} The displacement of fluid 2 and its derivative are continuous across $R_1$, so $\zeta_2(R_1^+)=\zeta_2(R_1^-)$, and from Eq.~\eqref{eq:eta},
\begin{equation}
\eta_2(R_1^+)=\eta_2(R_1^-)+f_2\,\zeta_1\big|_{R_1}.
\label{eq:bc_match}
\end{equation}
The jump vanishes when $e_1(R_1)=0$, as for polytropes, and then $\eta_2$ is itself continuous. (iv) \emph{Outer surface.} The Lagrangian pressure perturbation of fluid 2 vanishes at the stellar surface,
\begin{equation}
\eta_2(R_2)=0 ,
\label{eq:bc_R2}
\end{equation}
with $\zeta_2$ finite, as in the single-fluid case. 

Integrating two independent regular solutions from the centre and imposing Eqs.~\eqref{eq:bc_R1} and \eqref{eq:bc_R2} gives a $2\times2$ linear system for their amplitudes. The eigenfrequencies $\omega_n^2$ are the roots of its determinant $D(\omega^2)$, and the null vector at each root gives the relative amplitude of the two fluids in that mode. Unlike the single-fluid case, where $\omega^2$ is the only shooting parameter, the coupled problem has two regular solutions at the centre and two surface conditions, so it is a vector-valued eigenvalue problem. It remains self-adjoint, so $\omega^2$ is real. In practice, we first integrate the background, Eq.~\eqref{eq:tov}, and fix $\nu$ by the exterior matching. For a trial $\omega^2$, we then integrate two basis solutions, $A$ and $B$, with central values $(\eta_1,\eta_2)(0)=(1,0)$ and $(0,1)$, using Eq.~\eqref{eq:firstorder} up to $R_1$. Each solution is carried across $R_1$ with Eq.~\eqref{eq:bc_match} and continued to $R_2$ with Eq.~\eqref{eq:outer}. The physical solution is $aA+bB$, and the two surface conditions become
\begin{equation}
\mathbb{M}(\omega^2)
\begin{pmatrix} a\\ b\end{pmatrix}
\equiv
\begin{pmatrix}
\eta_1^A(R_1) & \eta_1^B(R_1)\\[2pt]
\eta_2^A(R_2) & \eta_2^B(R_2)
\end{pmatrix}
\begin{pmatrix} a\\ b\end{pmatrix}=0 .
\label{eq:Mmatrix}
\end{equation}
A non-trivial solution exists only if
\begin{equation}
D(\omega^2)\equiv\det\mathbb{M}(\omega^2)=0 ,
\label{eq:det}
\end{equation}
and at each root the ratio $b/a$ follows from the null vector of $\mathbb{M}$. We use the determinant rather than solving the two conditions one after the other. That alternative divides by $\eta_1^B(R_1)$ and develops poles wherever this quantity vanishes, whereas $D$ involves no division.

To locate the roots, we evaluate $D$ on a grid of $\omega^2$ that starts slightly below zero, so that unstable modes are included, and extends above the highest mode of interest. The two basis columns are normalised by their magnitude at the surface, which keeps $D$ of order unity without changing its sign. Each sign change is then bracketed and refined with Brent's method. The lowest root is the fundamental mode, and $\omega_0^2>0$ indicates stability.

When the fluids are weakly coupled, modes of the HM and DM families approach each other in avoided crossings. Two close roots then produce no net sign change of $D$, so the grid must be refined locally. The integration stops slightly inside each surface, at $P_i=10^{-9}P_{c,i}$, because $\mathcal{P}_i\to0$ there. We checked that the roots do not move appreciably when this cutoff is varied. Since $f_i'$ contains $(c_i^2)'$, the tabulated equations of state must be interpolated smoothly to avoid spurious structure in the coefficients.

\subsection{Hydrodynamics}\label{sec:hydro}

Our formalism and numerical scheme follow the GR1D code of O'Connor and Ott \cite{O_Connor_2010, O_Connor_2015}, which evolves spherically symmetric general-relativistic hydrodynamics in  radial-gauge, polar-slicing (RGPS) coordinates using a conservative finite-volume formulation. We extend that single-fluid framework to two non-interacting fluids, which are coupled only through gravity. Each fluid keeps its own conservation laws and equation of state, and both fluids share a common metric. We work in $G=c=1$ units and assume spherical symmetry in spherical polar coordinates $x^\mu=(t,r,\theta,\phi)$ with the dynamical metric:
\begin{equation}
\begin{aligned}
ds^2={}&-\alpha^2(t,r)\,dt^2
+X^2(t,r)\,dr^2+r^2\,d\Omega^2,
\end{aligned}
\label{eq:metric_hydro}
\end{equation}
where $\alpha$ is the lapse and $X$ the radial metric function.

The star consists of a hadronic (neutron-star) fluid and a
dark-matter fluid, $i\in\{\mathrm{HM},\mathrm{DM}\}$, with
the following assumptions:
\begin{enumerate}
\item Each fluid is a perfect fluid,
$T^{(i)}_{\mu\nu}=\rho_i h_i u^{(i)}_\mu u^{(i)}_\nu
+P_i g_{\mu\nu}$, with its own equation of state
$P_i=P_i(\rho_i,\epsilon_i)$ and purely radial velocity
$v_i$ measured by the Eulerian observer.

\item The two fluids interact only gravitationally, i.e.,
there is no particle exchange and no energy--momentum
exchange between them.

\item Consequently, the rest-mass current of each fluid,
$\nabla_\mu(\rho_i u^\mu_{(i)})=0$, and its stress--energy
tensor, $\nabla_\mu T^{\mu\nu}_{(i)}=0$, are conserved
separately.

\item The fluids source the geometry through the total
stress--energy tensor,
\begin{equation*}
G_{\mu\nu}=8\pi
\left(T^{\rm HM}_{\mu\nu}+T^{\rm DM}_{\mu\nu}\right),
\end{equation*}

\end{enumerate}

For each fluid we evolve the conserved variables
$D_i=X\rho_iW_i$, $S_i=\rho_i h_iW_i^2v_i$ and
$\tau_i=E_i-D_i$, where
$E_i=\rho_i h_iW_i^2-P_i$ is the energy density and
$W_i=(1-v_i^2)^{-1/2}$.

Using the continuity equation (Eq.~\eqref{eq:cont}) and
the momentum and energy conservation equations
(Eqs.~\eqref{eq:momentum_conservation} and \eqref{eq:energy_conservation}) derived in
Sec.~\ref{app:hydrodynamics}, the hydrodynamic equations of each fluid
take the conservative form
\begin{equation}
\boxed{
\begin{aligned}
\frac{\partial\mathbf U_i}{\partial t}
&+\frac{1}{r^2}\frac{\partial}{\partial r}
\left(r^2\frac{\alpha}{X}\mathbf F_i \right) =\mathbf S_i,\\
&
\qquad\qquad\qquad\qquad i=\mathrm{HM},\,\mathrm{DM}.
\end{aligned}
}
\label{eq:hydro}
\end{equation}

with
\begin{equation}
\mathbf U_i=
\begin{pmatrix}
D_i\\[2pt]
S_i\\[2pt]
\tau_i
\end{pmatrix},
\qquad
\mathbf F_i=
\begin{pmatrix}
D_iv_i\\[2pt]
S_iv_i+P_i\\[2pt]
S_i-D_iv_i
\end{pmatrix}.
\end{equation}

The first component is the continuity equation, which
has no source term, the second the momentum equation
and the third the energy equation. The source vector is
\begin{align}
S^{(D)}_i &=0,\\[4pt]
S^{(S)}_i
&=\alpha X\Bigg[
(S_iv_i+P_i-E_i)\frac{m}{r^2}
-4\pi r E_i(P+Sv)_{\rm tot}
\Bigg.\nonumber\\
&\qquad\Bigg.
-4\pi r E_{\rm tot}(S_iv_i+P_i)
+8\pi r S_iS_{\rm tot}
\Bigg]
+\frac{2\alpha P_i}{Xr},
\label{eq:source_momentum}
\\[6pt]
S^{(\tau)}_i
&=4\pi r\alpha X\Big[
(E_i+P_i+S_iv_i)S_{\rm tot}
\Big.\nonumber\\
&\qquad\Big.
-S_i(E+P+Sv)_{\rm tot}
\Big].
\label{eq:source_energy}
\end{align}

where
\begin{equation}
\begin{aligned}
(P+Sv)_{\rm tot}
&=\sum_j(P_j+S_jv_j),\\
E_{\rm tot}&=\sum_jE_j,\\
S_{\rm tot}&=\sum_jS_j,\\
(E+P+Sv)_{\rm tot}
&=\sum_j(E_j+P_j+S_jv_j).
\end{aligned}
\end{equation}

These follow from Eqs.~\eqref{eq:momentum_conservation} and
\eqref{eq:mom_source_term} after eliminating the metric derivatives
with the Einstein equations,
\begin{equation}
\begin{aligned}
\frac{\alpha'}{\alpha}
&=X^2\left[
\frac{m}{r^2}
+4\pi r(P+Sv)_{\rm tot}
\right],\\[4pt]
\frac{X'}{X}
&=X^2\left[
4\pi r E_{\rm tot}
-\frac{m}{r^2}
\right],\\[4pt]
\frac{\dot X}{X}
&=-4\pi r\alpha X S_{\rm tot}.
\end{aligned}
\label{eq:metric_derivatives_hydro}
\end{equation}

The two fluids are coupled only through the metric. The system is closed by the two equations of state, which are used to recover the primitive variables $(\rho_i,\epsilon_i,v_i)$ from $\mathbf U_i$ at each step. In this paper both equations of state are cold polytropes, so $P_i$ depends on $\rho_i$ only; the internal energy produced in shocks is evolved but does not contribute to the pressure.

\emph{Numerical setup.} The hydrodynamic equations are evolved on a uniform grid of $\Delta r=50$~m, with PPM reconstruction (plain MC-limited TVD reconstruction in the five innermost cells), HLLE fluxes, second-order Runge--Kutta time integration and a Courant factor of $0.5$. Both fluids share a constant atmosphere; cells with density below twice its value are reset to it. Primitive variables are recovered with a Newton--Raphson iteration on the pressure, to a relative tolerance of $10^{-10}$. The stars evolved here are two-fluid TOV profiles that extend to $70$~km.

\section{Results}\label{sec:results}

\subsection{Code tests}\label{sec:tests}
\begin{figure}[tb]
\centering
\includegraphics[width=\linewidth]{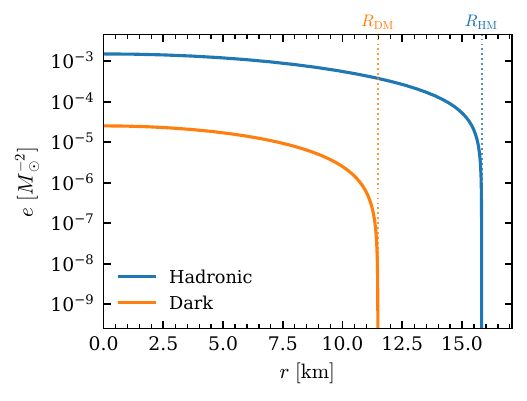}
\caption{Density profiles of the reference DM-core star.}
\label{fig:profile}
\end{figure}

\begin{figure}[tb]
\centering
\includegraphics[width=\linewidth]{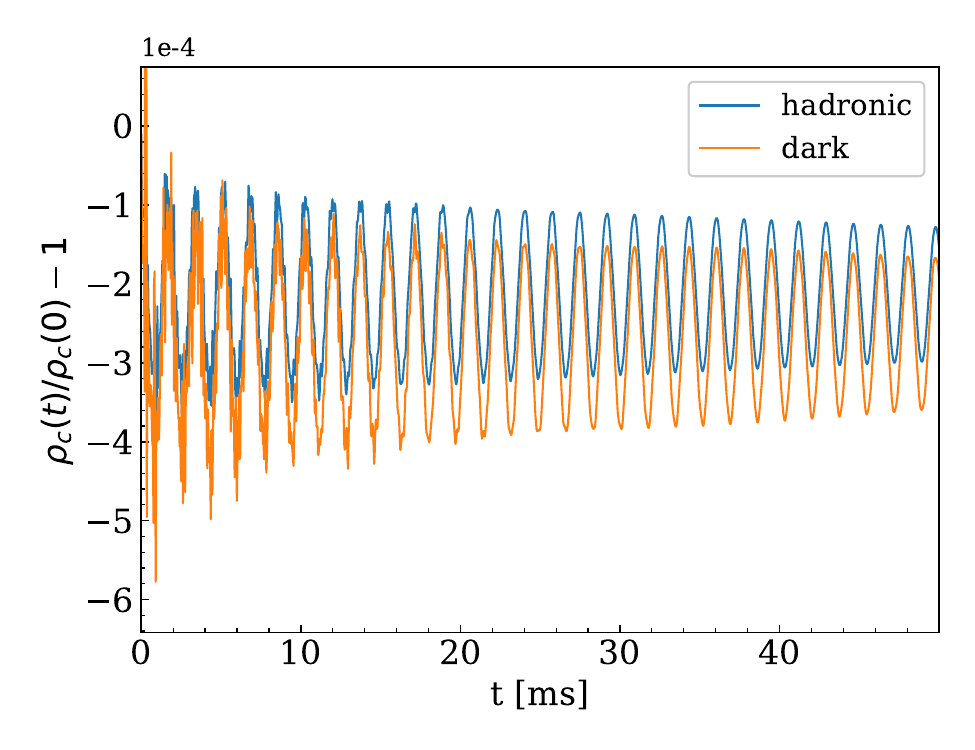}\\
\includegraphics[width=\linewidth]{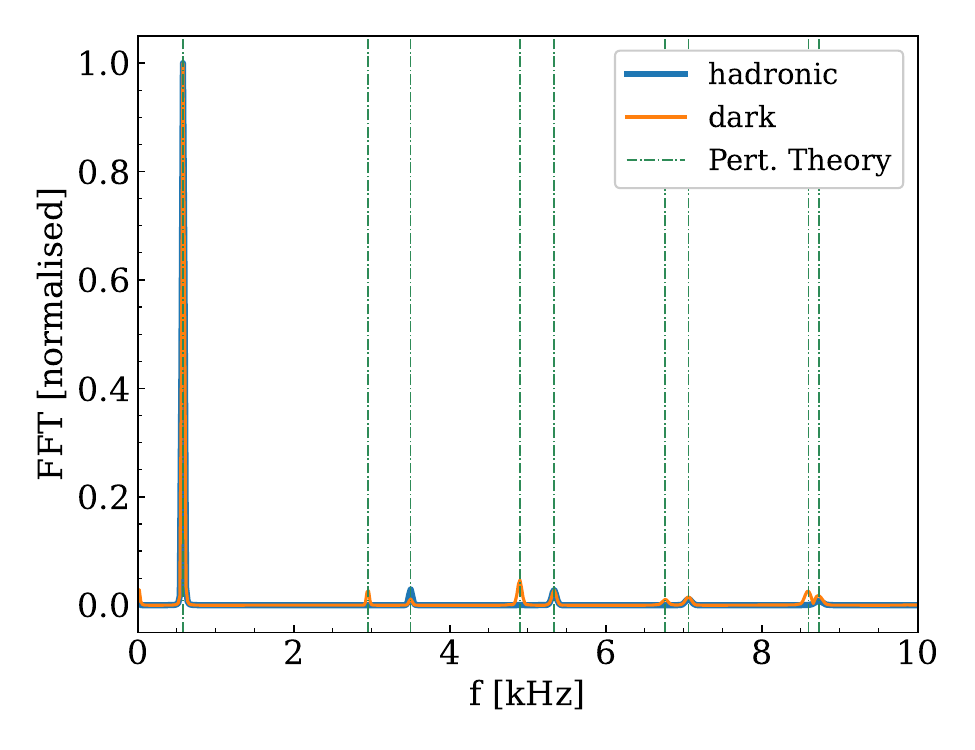}
\caption{Top: central densities of the reference star over $50$~ms. Bottom: their FFT spectra (blue HM, orange DM); dash-dotted lines mark the perturbative frequencies.}
\label{fig:fft}
\end{figure}

\emph{Static star.} We evolve the reference DM-core star ($0.6\%$ DM; HM radius $15.82$~km, DM radius $11.48$~km; Fig.~\ref{fig:profile}) without any perturbation for $50$~ms. The central densities stay within $1.5\times10^{-3}$ (HM) and $2.0\times10^{-3}$ (DM) of their initial values, and the total rest masses are conserved to $5\times10^{-8}$ (HM) and $3\times10^{-6}$ (DM) (Fig.~\ref{fig:fft}, top).

\begin{figure}[tb]
\centering
\includegraphics[width=\linewidth]{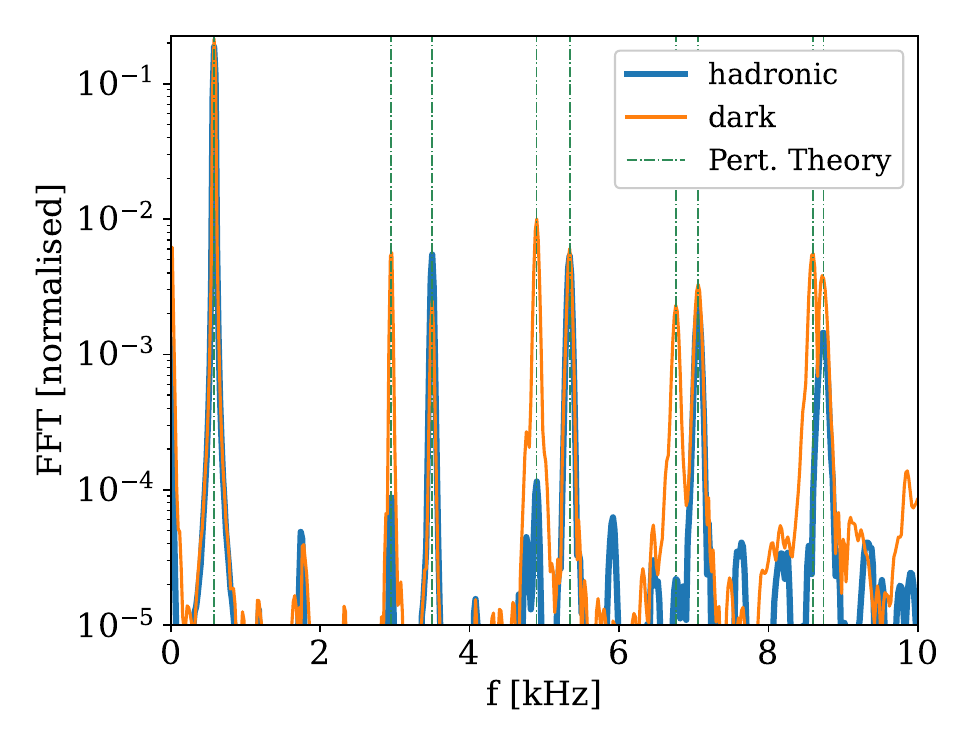}
\caption{FFT spectra of Fig.~\ref{fig:fft} on a logarithmic scale. At each mode the fluid with the larger peak is the dominant fluid of that mode.}
\label{fig:fftlog}
\end{figure}

\emph{Mode spectrum.} The oscillations seeded by truncation error contain every perturbative mode up to $9$~kHz. Table~\ref{tab:modecheck} compares the FFT peak of each mode, taken from the central density of its dominant fluid, with the perturbative frequency of Table~\ref{tab:modes_core}. All nine agree to within $0.09\%$, below the frequency resolution $1/T=0.02$~kHz of the $50$~ms run; the peak positions are read from a zero-padded spectrum. The logarithmic spectra (Fig.~\ref{fig:fftlog}) show that the dominant fluid of each mode in the simulation agrees with the energy fractions of Table~\ref{tab:modes_core}.

\begin{table}[t]
  \centering
  \caption{Radial modes of the DM-core configuration with frequencies up to $10\,\mathrm{kHz}$, listed in order of increasing frequency $f$. Each mode is labelled $X_{m,n}$, where $X\in\{\mathrm{HM},\mathrm{DM}\}$ is the fluid that carries most of the mode's kinetic energy, $m$ is the number of nodes in the eigenfunction of that dominant fluid and $n$ the number of nodes in the other fluid. This labelling is a classification by dominant fluid and nodal structure and does not denote fundamental modes or overtones. The node columns give the number of zero crossings of the HM and DM eigenfunctions $\eta_{\rm HM}$ and $\eta_{\rm DM}$ inside each fluid. The last column, $E_{\rm DM}/E$, is the fraction of the mode's kinetic energy in the dark matter, so values near 0 or 1 indicate modes confined to one fluid and intermediate values indicate strongly coupled modes.}
  \begin{tabular}{c c c c c}
    \toprule
    Mode & $f$ [kHz] & Nodes in $(\eta_\mathrm{HM}|\eta_\mathrm{DM})$& $E_\mathrm{DM}/E$ \\
    \midrule
    HM$_{0,0}$ & 0.582 & $(0|0)$ & 0.004 \\
    DM$_{0,1}$ & 2.951 & $(1|0)$ & 0.976 \\
    HM$_{1,0}$ & 3.499 & $(1|0)$ & 0.021 \\
    DM$_{1,2}$ & 4.898 & $(2|1)$ & 0.984 \\
    HM$_{2,1}$ & 5.340 & $(2|1)$ & 0.015 \\
    DM$_{2,3}$ & 6.763 & $(3|2)$ & 0.986 \\
    HM$_{3,2}$ & 7.062 & $(3|2)$ & 0.014 \\
    DM$_{3,4}$ & 8.598 & $(4|3)$ & 0.975 \\
    HM$_{4,3}$ & 8.736 & $(4|3)$ & 0.025 \\
    \bottomrule
  \end{tabular}
  \label{tab:modes_core}
\end{table}

\begin{table}[tb]
\caption{Perturbative mode frequencies and FFT peaks of the unperturbed $50$~ms evolution of the reference star.}
\label{tab:modecheck}
\begin{tabular}{lccc}
\toprule
Mode & $f_{\rm pert}$ [kHz] & $f_{\rm sim}$ [kHz] & Difference \\
\midrule
HM$_{0,0}$ & 0.582 & 0.5825 & $+0.084\%$ \\
DM$_{0,1}$ & 2.951 & 2.9512 & $+0.006\%$ \\
HM$_{1,0}$ & 3.499 & 3.4987 & $-0.009\%$ \\
DM$_{1,2}$ & 4.898 & 4.8961 & $-0.038\%$ \\
HM$_{2,1}$ & 5.340 & 5.3374 & $-0.049\%$ \\
DM$_{2,3}$ & 6.763 & 6.7623 & $-0.010\%$ \\
HM$_{3,2}$ & 7.062 & 7.0611 & $-0.013\%$ \\
DM$_{3,4}$ & 8.598 & 8.5923 & $-0.066\%$ \\
HM$_{4,3}$ & 8.736 & 8.7310 & $-0.057\%$ \\
\bottomrule
\end{tabular}
\end{table}

\subsection{The stability boundary}\label{sec:boundary}
\begin{figure}[t]
\centering
\includegraphics[width=\linewidth]{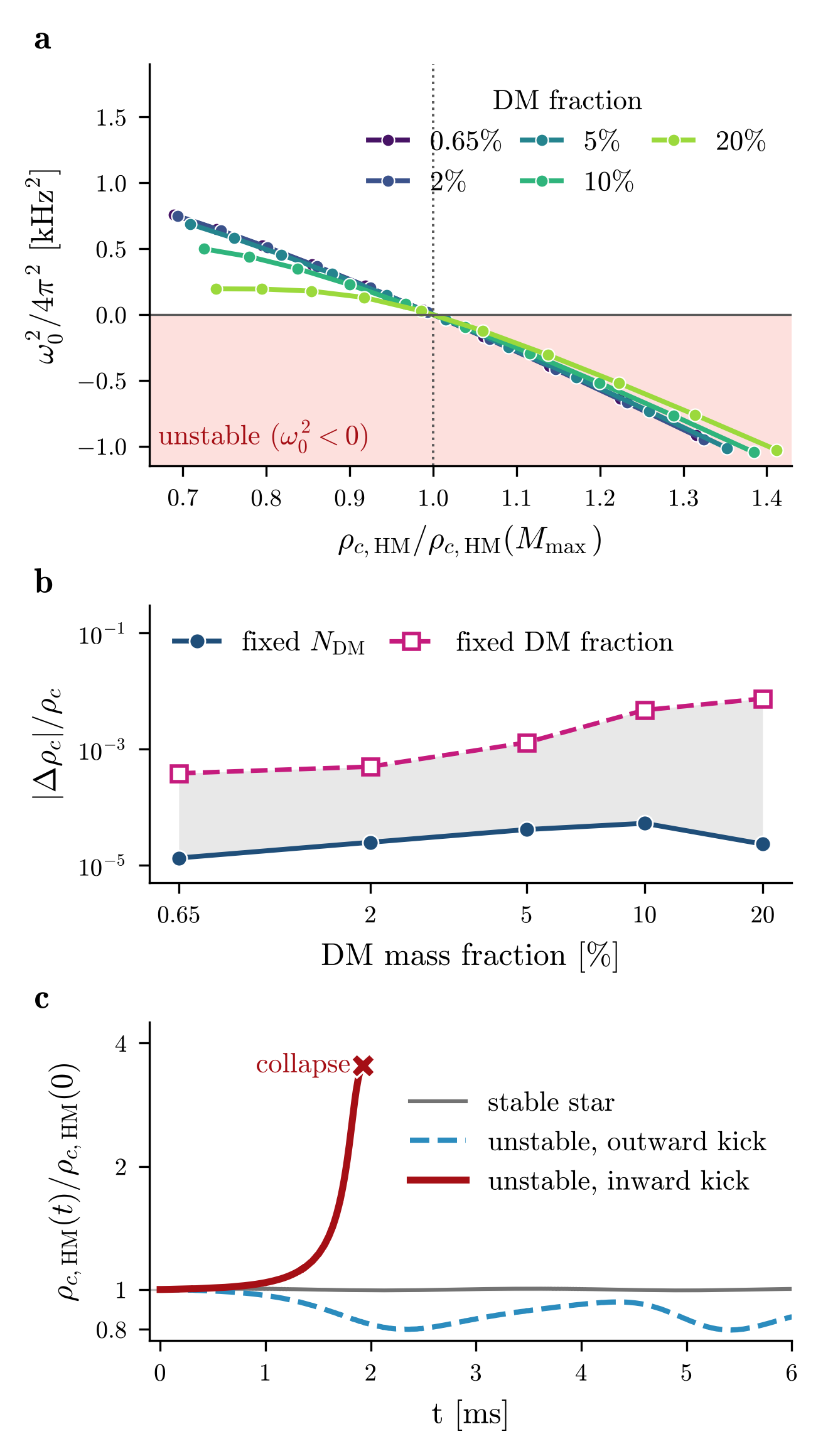}
\caption{Turning point of two-fluid stars. (a) Squared frequency of the lowest radial mode along sequences of fixed DM baryon number, for five DM fractions, against the HM central density normalized to its value at the mass maximum; negative values are unstable. (b) Relative offset in central density between the mass maximum and $\omega_0^2=0$, for sequences of fixed DM baryon number and of fixed DM mass fraction. (c) Nonlinear evolution near the turning point: central HM density of a stable star and of an unstable star kicked inward (collapse) and outward (migration), at $20\%$ DM.}
\label{fig:tp}
\end{figure}

Figure~\ref{fig:tp}(a) shows the squared frequency of the lowest mode along sequences of fixed $N_{\rm DM}$ for DM fractions between $0.65\%$ and $20\%$. In every case $\omega_0^2$ changes sign at the maximum of the gravitational mass, which along these sequences coincides with the maximum of $N_{\rm HM}$, as the first law $dM=\tilde\mu_{\rm HM}dN_{\rm HM}+\tilde\mu_{\rm DM}dN_{\rm DM}$ requires; here $\tilde\mu_i=\alpha h_i$, with $h_i=1+\epsilon_i+P_i/\rho_i$ the specific enthalpy, is the redshifted chemical potential per unit rest mass of fluid $i$, uniform within that fluid in equilibrium. The relative offset in central density between the two is at most $5.3\times10^{-5}$ [Fig.~\ref{fig:tp}(b)]. Along sequences of fixed DM mass fraction, by contrast, $N_{\rm DM}$ varies and the mass maximum is displaced from the onset by $3.8\times10^{-4}$ at $0.65\%$ DM and $7.4\times10^{-3}$ at $20\%$. Fixed-fraction M--R curves, common in the literature, therefore do not locate the stability boundary. The boundary itself is the curve on which the Jacobian $J\equiv\det\partial(N_{\rm HM},N_{\rm DM})/\partial(\rho_{c,\rm HM},\rho_{c,\rm DM})$ vanishes, which we trace below.

Only one mode changes sign at the first turning point. It has no nodes in either fluid and is the fundamental mode of the coupled star, not a purely hadronic mode: the share of its kinetic energy carried by the DM grows from $0.004$ at $0.65\%$ DM to $0.39$ at $20\%$ (Table~\ref{tab:tp}). The DM-dominated modes stay stable, and the frequency of the lowest of them rises beyond the maximum. One mode with $\omega^2<0$ is sufficient for instability, so the star becomes unstable at the turning point even though the DM-dominated modes are nowhere near zero frequency there. Section~\ref{sec:families} explains why the two families behave so differently, and Sec.~\ref{sec:later} follows one sequence through two further turning points.

Table~\ref{tab:tp} lists, for each DM fraction, the maximum gravitational mass on the sequence of fixed DM baryon number, the HM central density there, the radii of both fluids, and the relative offset in HM central density between the mass maximum and $\omega_0^2=0$ for sequences at fixed DM baryon number ($N$), fixed DM gravitational mass ($M$) and fixed DM mass fraction ($F$). The DM fraction refers to the star at $\rho_{c,\rm HM}=1.74\times10^{-3}\,M_\odot^{-2}$; along the fixed-$N$ sequence at $20\%$ it varies between $19.96\%$ and $20.44\%$.

\begin{table*}[t]
\caption{Turning points of two-fluid sequences. Offsets are $(\rho_{c,\rm HM}^{M_{\max}}-\rho_{c,\rm HM}^{\omega^2=0})/\rho_{c,\rm HM}^{\omega^2=0}$. The last column is the DM share of the kinetic energy of the zero-frequency mode.}
\label{tab:tp}
\small\setlength{\tabcolsep}{4pt}\begin{tabular}{ccccccccc}
\toprule
DM [\%] & $M_{\max}$ [$M_\odot$] & $\rho_{c,\rm HM}$ [$10^{-3}M_\odot^{-2}$] & $R_{\rm HM}$ [km] & $R_{\rm DM}$ [km] & offset ($N$) & offset ($M$) & offset ($F$) & $E_{\rm DM}/E$ \\
\midrule
0.65 & 2.2025 & 1.7405 & 15.22 & 10.88 & $-1.3\times10^{-5}$ & $+3.8\times10^{-4}$ & $+3.8\times10^{-4}$ & 0.004 \\
2 & 2.1874 & 1.7287 & 15.14 & 14.45 & $+2.5\times10^{-5}$ & $+5.0\times10^{-4}$ & $+5.0\times10^{-4}$ & 0.023 \\
5 & 2.1905 & 1.6926 & 15.05 & 21.06 & $-4.1\times10^{-5}$ & $-1.3\times10^{-3}$ & $-1.3\times10^{-3}$ & 0.088 \\
10 & 2.2504 & 1.6537 & 14.98 & 31.93 & $+5.3\times10^{-5}$ & $-4.7\times10^{-3}$ & $-4.7\times10^{-3}$ & 0.209 \\
20 & 2.4650 & 1.6216 & 14.90 & 51.67 & $-2.3\times10^{-5}$ & $-7.4\times10^{-3}$ & $-7.4\times10^{-3}$ & 0.388 \\
\bottomrule
\end{tabular}
\end{table*}

\begin{figure}[tb]
\centering
\includegraphics[width=\linewidth]{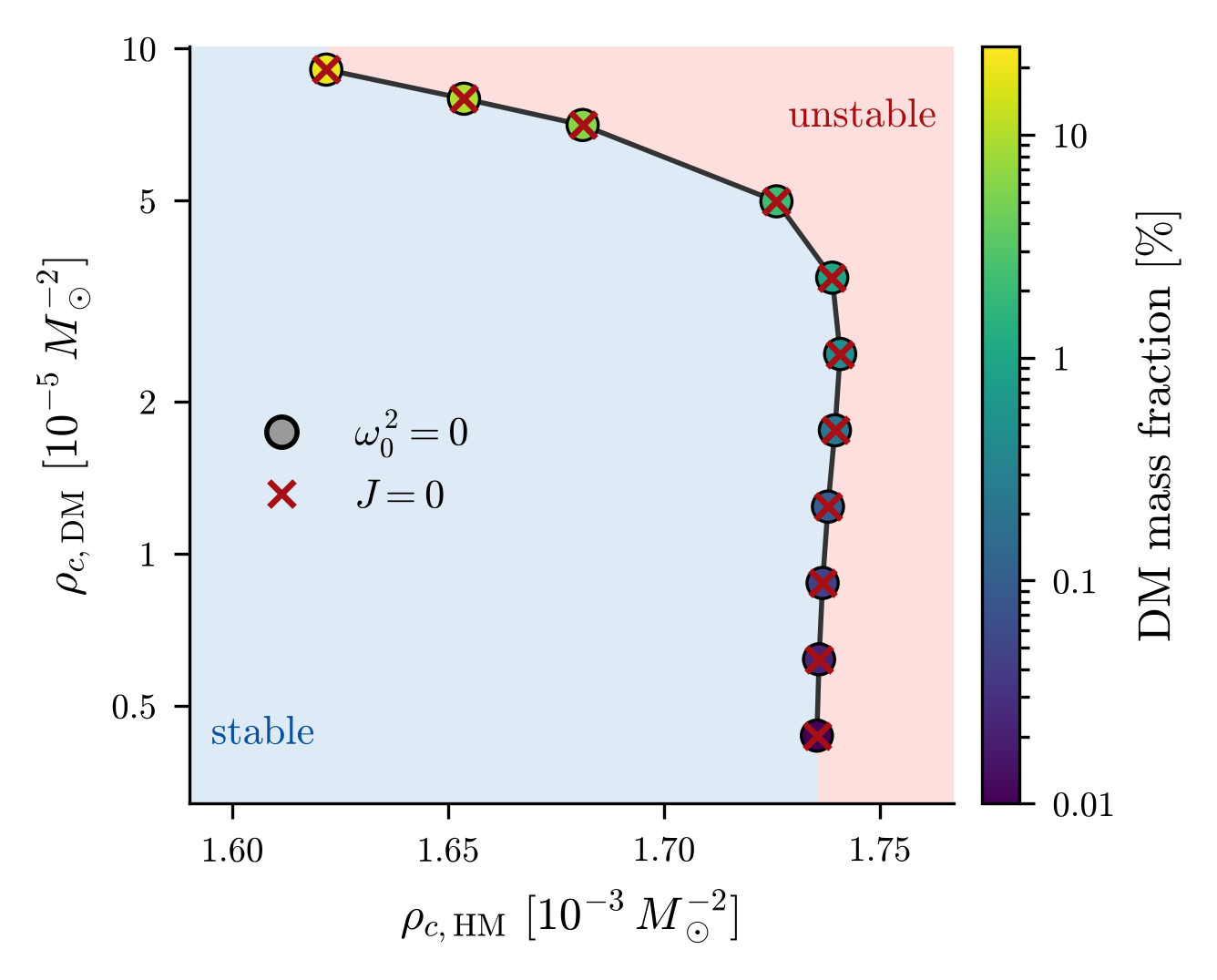}
\caption{Stability boundary in the plane of central densities. Circles: HM central density where the lowest radial mode has zero frequency, along lines of fixed DM central density. Crosses: where the Jacobian $J$ of the two baryon numbers vanishes. Circle colour gives the DM mass fraction; the shaded regions mark stable (blue) and unstable (red) equilibria.}
\label{fig:cc}
\end{figure}

\emph{Critical curve.} Along lines of fixed $\rho_{c,\rm DM}$ we locate the HM central density at which $\omega_0^2=0$ and, independently, the one at which $J$ vanishes. Table~\ref{tab:cc} and Fig.~\ref{fig:cc} show that the two coincide to within $2.7\times10^{-5}$. The ratio of DM to HM displacement in the zero-frequency mode equals the ratio $-J_{21}/J_{22}$ from the null vector of the Jacobian to within $2\times10^{-4}$, i.e.\ the zero mode is the perturbation that connects neighbouring equilibria with the same baryon numbers. The last two rows are the onsets of the $10\%$ and $20\%$ fixed-$N$ sequences.

\begin{table*}[t]
\caption{Critical curve. $\Delta$ is the relative difference between the HM central densities at $J=0$ and at $\omega_0^2=0$; the zero-mode ratio is the ratio of DM to HM displacement; the null-vector ratio is the prediction from the Jacobian; DM is the DM gravitational-mass fraction.}
\label{tab:cc}
\small\setlength{\tabcolsep}{4pt}\begin{tabular}{ccccccc}
\toprule
$\rho_{c,\rm DM}$ [$10^{-5}M_\odot^{-2}$] & $\rho_{c,\rm HM}(\omega_0^2=0)$ [$10^{-3}M_\odot^{-2}$] & $\Delta$ & null-vector ratio & zero-mode ratio & $E_{\rm DM}/E$ & DM [\%] \\
\midrule
0.4361 & 1.73533 & $-1.8\times10^{-5}$ & 1.0742 & 1.0850 & 0.0000 & 0.01 \\
0.6170 & 1.73583 & $+1.8\times10^{-5}$ & 1.0929 & 1.0904 & 0.0000 & 0.02 \\
0.8743 & 1.73665 & $-1.2\times10^{-7}$ & 1.0973 & 1.0973 & 0.0001 & 0.05 \\
1.2384 & 1.73790 & $-1.0\times10^{-5}$ & 1.1044 & 1.1062 & 0.0002 & 0.10 \\
1.7530 & 1.73950 & $-7.9\times10^{-7}$ & 1.1172 & 1.1174 & 0.0008 & 0.21 \\
2.4834 & 1.74072 & $-2.5\times10^{-5}$ & 1.1318 & 1.1317 & 0.0024 & 0.44 \\
3.5147 & 1.73888 & $-2.7\times10^{-5}$ & 1.1493 & 1.1494 & 0.0077 & 0.97 \\
4.9777 & 1.72595 & $-1.1\times10^{-5}$ & 1.1722 & 1.1721 & 0.0272 & 2.23 \\
7.0491 & 1.68107 & $+5.3\times10^{-6}$ & 1.2031 & 1.2031 & 0.1173 & 6.16 \\
7.9474 & 1.65359 & $+4.8\times10^{-7}$ & 1.2112 & 1.2112 & 0.2094 & 9.98 \\
9.0746 & 1.62167 & $+1.2\times10^{-5}$ & 1.2078 & 1.2078 & 0.3876 & 19.97 \\
\bottomrule
\end{tabular}
\end{table*}

\subsection{Two families of radial modes}\label{sec:families}
\emph{Reference star.} We use the DM-core star of Sec.~\ref{sec:tests}, with $\rho_{c,\rm HM}=1.516\times10^{-3}$ and $\rho_{c,\rm DM}=2.536\times10^{-5}\,M_\odot^{-2}$ ($M=2.195\,M_\odot$, DM mass fraction $0.66\%$, $R_{\rm HM}=15.82$~km, $R_{\rm DM}=11.48$~km). Its nine lowest modes alternate between HM-dominated ($E_{\rm DM}/E\le0.025$) and DM-dominated ($E_{\rm DM}/E\ge0.975$) modes (Table~\ref{tab:families}).

\emph{One fluid held rigid.} To isolate each family we solve Eqs.~\eqref{eq:firstorder} on the same background with the displacement of one fluid set to zero, $\zeta_j=\eta_j=0$, keeping all coupling coefficients, and impose only the surface condition of the moving fluid. The DM oscillating inside a rigid HM reproduces the DM-dominated modes to better than $0.2\%$, and the HM oscillating with a rigid DM reproduces the HM-dominated overtones to $0.3\%$ (Table~\ref{tab:families}). The HM fundamental is the exception: holding the DM rigid raises it from $0.582$ to $0.612$~kHz, because in this mode the DM moves with the HM.

\begin{table}[tb]
\caption{Lowest radial modes of the reference star [kHz]: full two-fluid problem, the DM moving inside a rigid HM, the HM moving with a rigid DM, and the DM alone with all coupling coefficients removed ($\mathcal{H}_{\rm HM}=0$ in the perturbation equations, background unchanged).}
\label{tab:families}
\begin{tabular}{lcccc}
\toprule
Mode & full & DM in rigid HM & HM, rigid DM & DM, no coupling \\
\midrule
HM$_{0,0}$ & 0.582 & -- & 0.612 & -- \\
DM$_{0,1}$ & 2.951 & 2.957 & -- & 0.938 \\
HM$_{1,0}$ & 3.499 & -- & 3.491 & -- \\
DM$_{1,2}$ & 4.898 & 4.904 & -- & 4.062 \\
HM$_{2,1}$ & 5.340 & -- & 5.333 & -- \\
DM$_{2,3}$ & 6.763 & 6.768 & -- & 6.188 \\
HM$_{3,2}$ & 7.062 & -- & 7.058 & -- \\
DM$_{3,4}$ & 8.598 & 8.602 & -- & 8.155 \\
HM$_{4,3}$ & 8.736 & -- & 8.732 & -- \\
\bottomrule
\end{tabular}
\end{table}

\emph{What sets the DM frequencies.} In Eqs.~\eqref{eq:firstorder} the term $-\mathcal{G}/r$ appears in $\mathcal{Q}_i$ [Eq.~\eqref{eq:Qi}] and in $\mathcal{S}$ [Eq.~\eqref{eq:GKS}], so that $\eta_i'$ contains $(\mathcal{G}/r)(\zeta_i-\zeta_j)$: the mutual gravitational pull of the two fluids acts on their relative displacement and not on a common one. When the DM moves through a nearly static HM, this term is a restoring force proportional to the hadronic enthalpy density $\mathcal{H}_{\rm HM}$. Removing all coupling coefficients lowers the DM fundamental from $2.951$ to $0.938$~kHz (last column of Table~\ref{tab:families}), so about $90\%$ of its $\omega^2$ comes from the HM. A Newtonian estimate of the breathing frequency of a polytropic gas in the potential of a uniform background of density $\rho$, $\omega^2=(3\Gamma_{\rm DM}-1)\,4\pi G\rho/3$, evaluated with $\rho=\rho_{c,\rm HM}$ and redshifted by the central lapse, gives $2.66$~kHz for the reference star and agrees with the DM fundamental to within $16\%$ along the fixed-$N_{\rm DM}$ sequence up to the turning point; at higher compactness it fails.

\emph{Eigenfunctions and nodes.} In HM$_{0,0}$ the two displacements inside the DM core are proportional (correlation coefficient $1.000$, weighted by the DM density) and differ by $12\%$ in amplitude: the fluids move together. In the DM-dominated modes the HM displacement in the core is small, $|\xi_{\rm DM}-\xi_{\rm HM}|/|\xi_{\rm DM}|=0.99$, and the HM responds as a driven oscillator. Its number of nodes equals the number of HM-family frequencies below the frequency of the mode: one for DM$_{0,1}$ (above $0.61$~kHz), two for DM$_{1,2}$, three for DM$_{2,3}$ and four for DM$_{3,4}$. This is the origin of the node in the HM part of DM$_{0,1}$. In the HM-dominated overtones the DM inside the core moves opposite to the HM (correlation $-0.5$ to $-0.9$), as an oscillator driven above its own lowest frequency ($2.96$~kHz) does. The node count of the dominant fluid is therefore the order of the mode within its family, and the node count of the other fluid reflects only where the mode lies in the other family's spectrum.

\begin{figure*}[t]
\centering
\includegraphics[width=0.85\linewidth]{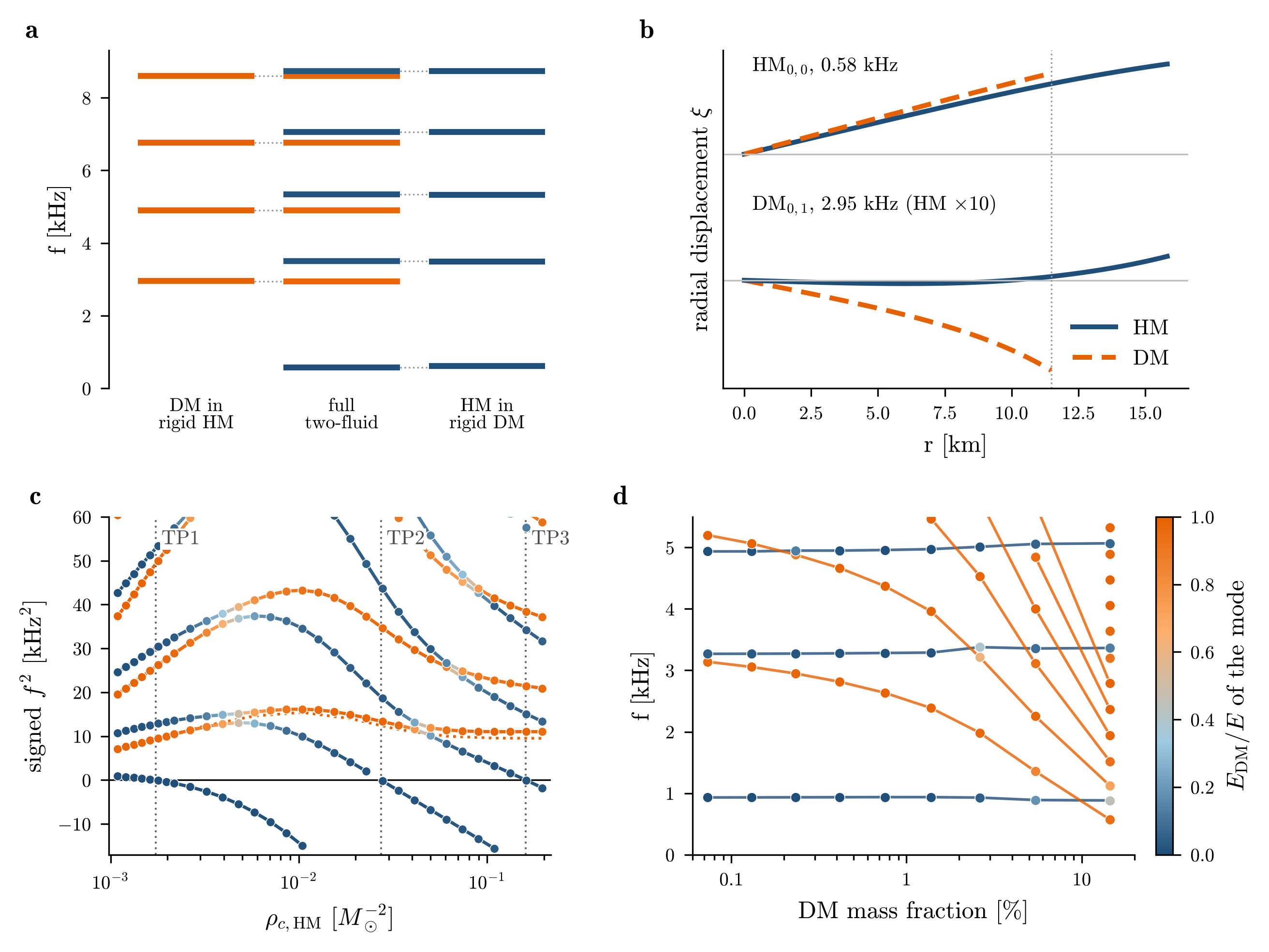}
\caption{The two families of radial modes. (a) Frequencies of the reference star: full two-fluid problem (centre, coloured by the DM share of the kinetic energy), the DM moving inside a rigid HM (left) and the HM moving with a rigid DM (right). (b) Radial displacements of HM$_{0,0}$, in which the fluids move together, and of DM$_{0,1}$, in which the DM moves and the HM (magnified $10\times$) responds; the dotted line is the DM surface. (c) Signed $f^2$ of all modes with $-4<f<8$~kHz along the fixed-$N_{\rm DM}$ sequence through three turning points (vertical dotted lines), coloured by $E_{\rm DM}/E$; points of neighbouring stars are joined in order of frequency, so the lines follow each mode through the avoided crossings; the orange dotted line is the DM fundamental in a rigid HM. (d) Frequencies against DM mass fraction at fixed $\rho_{c,\rm HM}=1.09\times10^{-3}\,M_\odot^{-2}$; lines join the $k$-th HM-dominated (blue) and the $k$-th DM-dominated (orange) mode of neighbouring stars.}
\label{fig:families}
\end{figure*}

\emph{More DM.} At fixed $\rho_{c,\rm HM}=1.09\times10^{-3}\,M_\odot^{-2}$ we raise $\rho_{c,\rm DM}$ from $6.54\times10^{-6}$ to $5.2\times10^{-5}\,M_\odot^{-2}$ [DM mass fraction $0.1$--$14.5\%$, Fig.~\ref{fig:families}(d)]. The DM fundamental falls from $3.14$ to $1.98$~kHz at $2.6\%$ and $1.36$~kHz at $5.4\%$, mainly because the DM extends beyond the HM surface ($R_{\rm DM}=18.6$~km $>R_{\rm HM}=17.1$~km at $2.6\%$), where the HM provides no restoring force. At $14.5\%$ the lowest mode of the star is DM-dominated ($0.57$~kHz, $E_{\rm DM}/E=0.95$): the two families have exchanged order. We stopped this scan at $14.5\%$ and have not followed it to a DM-driven instability. This is consistent with the growth of the DM share of the zero mode at the turning point, from $0.004$ at $0.65\%$ to $0.39$ at $20\%$ DM (Table~\ref{tab:tp}).

\subsection{Successive turning points}\label{sec:later}
We follow the fixed-$N_{\rm DM}$ sequence of the reference star ($N_{\rm DM}=0.0151\,M_\odot$) to $\rho_{c,\rm HM}=2\times10^{-1}\,M_\odot^{-2}$. $N_{\rm HM}$ has a maximum at $\rho_{c,\rm HM}=1.741\times10^{-3}$ (TP1), a minimum at $2.728\times10^{-2}$ (TP2) and a maximum at $1.603\times10^{-1}\,M_\odot^{-2}$ (TP3) [Fig.~\ref{fig:families}(c)]. At TP1 the HM fundamental becomes unstable. At TP2 the lowest HM overtone crosses zero ($f=1.41$~kHz at $2.29\times10^{-2}$, $f^2<0$ with $|f|=0.44$~kHz at $2.77\times10^{-2}\,M_\odot^{-2}$), and at TP3 the next HM overtone does ($1.27$~kHz at $1.33\times10^{-1}$, $|f|=0.23$~kHz unstable at $1.61\times10^{-1}\,M_\odot^{-2}$). The DM fundamental stays between $2.67$ and $4.02$~kHz on the whole sequence and follows the DM-in-rigid-HM frequency [dotted line in Fig.~\ref{fig:families}(c)] to within $1\%$ up to $3.3\times10^{-3}\,M_\odot^{-2}$ and $7\%$ beyond. The turning-point rule of a single fluid, one more unstable mode at each turning point, therefore holds for the co-moving family alone. This follows from the generalized turning-point theorem~\cite{Sorkin1982,Caballero2024}: a mode passes through $\omega^2=0$ only where a static perturbation that conserves both baryon numbers exists, i.e.\ where $J=0$; on a fixed-$N_{\rm DM}$ sequence this happens at the extrema of $N_{\rm HM}$, and the static perturbation (the step to the neighbouring equilibrium) is dominated by the HM when the DM fraction is small. The DM-dominated modes are held up by the HM restoring force, which is positive, and can reach zero only if the self-gravity of the DM overcomes it and the DM pressure, i.e.\ near a turning point of the DM itself (an extremum of $N_{\rm DM}$ at fixed $N_{\rm HM}$). Near $\rho_{c,\rm HM}\approx4\times10^{-3}$ and $4\times10^{-2}\,M_\odot^{-2}$ the DM fundamental and an HM overtone come close and exchange character in avoided crossings ($E_{\rm DM}/E\approx0.6$); there the labels by node number or by dominant fluid change, and modes must be followed by continuity. In the scan window $-4<f<8$~kHz an unstable mode with $|f|>4$~kHz drops out, which is why the number of negative entries in Fig.~\ref{fig:families}(c) falls between turning points.

\emph{Counting unstable modes.} Because unstable modes with $|f|>4$~kHz leave the window of Fig.~\ref{fig:families}(c), we recount them with the search extended to $f=-25$~kHz at stars on either side of each turning point and in each interval (Table~\ref{tab:count}). The number of modes with $\omega^2<0$ is $0$, $1$, $2$ and $3$ in the four intervals, and it changes by exactly one across each extremum of $N_{\rm HM}$: the maximum at TP1, the minimum at TP2 and the maximum at TP3. No mode regains stability on this sequence, so the minimum at TP2 adds an unstable mode just as the maxima do. The unstable modes deepen monotonically away from the turning point at which they appear, reaching $f^2=-(7.35\,{\rm kHz})^2$ for the fundamental mode at the end of the sequence.

\begin{table}[tb]
\caption{Unstable radial modes along the fixed-$N_{\rm DM}$ sequence of the reference star ($N_{\rm DM}=0.0151\,M_\odot$), searched down to $f=-25$~kHz; $|f|$ of each mode with $\omega^2<0$.}
\label{tab:count}
\begin{tabular}{cccl}
\toprule
$\rho_{c,\rm HM}$ [$M_\odot^{-2}$] & $N_{\rm HM}$ [$M_\odot$] & $n_{\rm unstable}$ & $|f|$ [kHz] \\
\midrule
$1.31\times10^{-3}$ & 2.3622 & 0 & -- \\
$1.69\times10^{-3}$ (before TP1) & 2.4034 & 0 & -- \\
$1.79\times10^{-3}$ (after TP1) & 2.4035 & 1 & 0.29 \\
$8.72\times10^{-3}$ & 1.5906 & 1 & 3.50 \\
$2.645\times10^{-2}$ (before TP2) & 1.2253 & 1 & 5.64 \\
$2.808\times10^{-2}$ (after TP2) & 1.2253 & 2 & 5.73, 0.57 \\
$6.54\times10^{-2}$ & 1.3297 & 2 & 6.71, 3.13 \\
$0.1555$ (before TP3) & 1.3894 & 2 & 7.24, 4.43 \\
$0.1652$ (after TP3) & 1.3894 & 3 & 7.27, 4.50, 0.51 \\
$0.1962$ & 1.3877 & 3 & 7.35, 4.71, 1.33 \\
\bottomrule
\end{tabular}
\end{table}

\subsection{Nonlinear evolution of the onset}\label{sec:onset}
We evolve stars on either side of the turning point at $10\%$ and $20\%$ DM. At $10\%$ DM the stable star has with $\rho_{c,\rm HM}=1.53\times10^{-3}$ and the unstable star $\rho_{c,\rm HM}=1.79\times10^{-3}\,M_\odot^{-2}$, on the same fixed-$N_{\rm DM}$ sequence; the unstable star is kicked both inward and outward. At $20\%$ DM the stable and unstable stars have $\rho_{c,\rm HM}=1.49\times10^{-3}$ and $1.76\times10^{-3}\,M_\odot^{-2}$ ($\rho_{c,\rm DM}=8.22\times10^{-5}$ and $9.99\times10^{-5}\,M_\odot^{-2}$); at $10\%$, $\rho_{c,\rm DM}=7.22\times10^{-5}$ and $8.74\times10^{-5}\,M_\odot^{-2}$. The kick is the same for both fluids, a coordinate velocity growing linearly with radius, $v^r=\pm10^{-3}\,r/R$, with $R$ the outer radius of the star, and zero outside it. Table~\ref{tab:onset} compares the simulated frequencies and growth rates with perturbation theory. The growth rates are fitted with $A\sinh(\sigma t)+c$ to the central density perturbation between $0.05$ and $0.6$~ms.

\begin{table*}[t]
\caption{Onset simulations. $f_0$: fundamental frequency of the stable star; $\sigma$: growth rate of the unstable star, fitted separately to the HM and DM central densities, for the inward and outward kicks.}
\label{tab:onset}
\small\setlength{\tabcolsep}{4pt}\begin{tabular}{lcccccc}
\toprule
DM & $f_0$ pert. [kHz] & $f_0$ sim. [kHz] & $\sigma$ pert. [ms$^{-1}$] & $\sigma$ in (HM, DM) & $\sigma$ out (HM, DM) & $\alpha_c$ at end of collapse \\
\midrule
$10\%$ & 0.4214 & 0.419 & 2.83 & 2.97, 2.81 & 2.74, 2.57 & 0.011 at 1.73~ms \\
$20\%$ & 0.3537 & 0.356 & 2.63 & 3.11, 2.84 & 2.95, 2.67 & 0.013 at 1.93~ms \\
\bottomrule
\end{tabular}
\end{table*}

Figure~\ref{fig:tp}(c) shows the evolutions. A star on the stable side oscillates at the predicted fundamental frequency ($0.419$ against $0.421$~kHz at $10\%$; $0.356$ against $0.354$~kHz at $20\%$). A star just beyond the turning point, kicked inward, collapses: both central densities grow exponentially with fitted rates of $2.8$--$3.0\,{\rm ms}^{-1}$ at $10\%$ (perturbative $2.83\,{\rm ms}^{-1}$) and $2.8$--$3.1\,{\rm ms}^{-1}$ at $20\%$ (perturbative $2.63\,{\rm ms}^{-1}$), and the central lapse falls below $0.02$ within $2$~ms. The DM density grows at the same rate as the HM density, as expected for a single coupled mode. Kicked outward, the same star expands and oscillates about a less compact configuration with the same $N_{\rm HM}$ and $N_{\rm DM}$ on the stable branch. The linear criterion and the nonlinear evolution therefore agree in where the instability sets in, which mode carries it, and how fast it grows.

The outward-kicked unstable stars expand, reach a minimum central density of $0.79$ ($10\%$) and $0.80$ ($20\%$) of the initial value, and then oscillate about a less compact configuration, ending at $0.87$ and $0.94$ of the initial value after $10$~ms.

\section{Discussion and conclusions}\label{sec:disc}
\emph{Relation to earlier work.} Two classes of radial modes in DM-admixed stars were found in Ref.~\cite{Leung2012}, where the nuclear matter hardly moves in the DM-dominated modes at small DM fraction, and the analogous co-moving and counter-moving families of superfluid neutron stars are known since Ref.~\cite{Comer1999}. Recent work describes the DM-dominated fundamental as an oscillation of the DM core with the hadronic matter moving in antiphase~\cite{KhuntSingha2026}, reports avoided crossings between two-fluid modes~\cite{JimenezMamani2026}, and finds that some $J=0$ curves mark an overtone reaching zero inside an unstable region~\cite{JimenezPastorTolos2026}. To our knowledge the identification of the DM family with the DM oscillating in a rigid hadronic star, the origin of its frequency in the relative-displacement coupling, the node rule of the passive fluid, and the fact that only the co-moving family loses stability at successive turning points have not been shown before.

The turning-point criterion carries over to two-fluid stars when it is applied to sequences of fixed particle numbers, in agreement with the general equivalence of the static and dynamical criteria~\cite{Chen2025}. What the mode analysis and the evolutions add is the identity of the unstable mode and its behaviour beyond the first turning point: the instability is always carried by the co-moving family, and the DM-dominated family, set by the hadronic gravity acting on the relative displacement, stays stable unless the DM approaches its own turning point. Sequences of fixed DM fraction, often used to present DM-admixed stars, do not locate the onset. These conclusions hold for polytropic equations of state and DM fractions up to $20\%$. Appendix~\ref{app:swap} repeats the perturbative analysis with the equations of state of the two fluids exchanged: the two families, the coincidence of $\omega_0^2=0$ with $J=0$ and the successive unstable modes are unchanged, so the mode that carries the instability is the one of the dominant fluid whether it is the stiffer or the softer of the two. A DM-dominated instability requires stars dominated by DM, which we have not followed. The companion Letter~\cite{CompanionPRL} uses the stability boundary established here to show that DM falling onto a stable star can nevertheless collapse it.

\begin{acknowledgments}
The authors thank the Indian Institute of Science Education and Research (IISER) Bhopal for providing all the research and infrastructure facilities. We thank S.~Haque for aiding in the development of the code, and E.~O'Connor and C.~D.~Ott for making \GRoneD\ publicly available. We used Claude Opus~5.5 (Anthropic) to assist with developing the manuscript.
\end{acknowledgments}

\textit{Data and code availability.}---The raw simulation outputs and the hydrodynamics and perturbation codes, including the runs of Appendix~\ref{app:swap}, are available from the authors upon reasonable request.

\bibliography{prd_refs}

\begin{thebibliography}{92}%
\makeatletter
\providecommand \@ifxundefined [1]{%
 \@ifx{#1\undefined}
}%
\providecommand \@ifnum [1]{%
 \ifnum #1\expandafter \@firstoftwo
 \else \expandafter \@secondoftwo
 \fi
}%
\providecommand \@ifx [1]{%
 \ifx #1\expandafter \@firstoftwo
 \else \expandafter \@secondoftwo
 \fi
}%
\providecommand \natexlab [1]{#1}%
\providecommand \enquote  [1]{``#1''}%
\providecommand \bibnamefont  [1]{#1}%
\providecommand \bibfnamefont [1]{#1}%
\providecommand \citenamefont [1]{#1}%
\providecommand \href@noop [0]{\@secondoftwo}%
\providecommand \href [0]{\begingroup \@sanitize@url \@href}%
\providecommand \@href[1]{\@@startlink{#1}\@@href}%
\providecommand \@@href[1]{\endgroup#1\@@endlink}%
\providecommand \@sanitize@url [0]{\catcode `\\12\catcode `\$12\catcode `\&12\catcode `\#12\catcode `\^12\catcode `\_12\catcode `\%12\relax}%
\providecommand \@@startlink[1]{}%
\providecommand \@@endlink[0]{}%
\providecommand \url  [0]{\begingroup\@sanitize@url \@url }%
\providecommand \@url [1]{\endgroup\@href {#1}{\urlprefix }}%
\providecommand \urlprefix  [0]{URL }%
\providecommand \Eprint [0]{\href }%
\providecommand \doibase [0]{https://doi.org/}%
\providecommand \selectlanguage [0]{\@gobble}%
\providecommand \bibinfo  [0]{\@secondoftwo}%
\providecommand \bibfield  [0]{\@secondoftwo}%
\providecommand \translation [1]{[#1]}%
\providecommand \BibitemOpen [0]{}%
\providecommand \bibitemStop [0]{}%
\providecommand \bibitemNoStop [0]{.\EOS\space}%
\providecommand \EOS [0]{\spacefactor3000\relax}%
\providecommand \BibitemShut  [1]{\csname bibitem#1\endcsname}%
\let\auto@bib@innerbib\@empty
\bibitem [{\citenamefont {Glendenning}(2000)}]{Glendenning2000}%
  \BibitemOpen
  \bibfield  {author} {\bibinfo {author} {\bibfnamefont {N.~K.}\ \bibnamefont {Glendenning}},\ }\href@noop {} {\emph {\bibinfo {title} {Compact Stars: Nuclear Physics, Particle Physics and General Relativity}}},\ \bibinfo {edition} {2nd}\ ed.\ (\bibinfo  {publisher} {Springer},\ \bibinfo {address} {New York},\ \bibinfo {year} {2000})\BibitemShut {NoStop}%
\bibitem [{\citenamefont {Lattimer}\ and\ \citenamefont {Prakash}(2007)}]{LattimerPrakash2007}%
  \BibitemOpen
  \bibfield  {author} {\bibinfo {author} {\bibfnamefont {J.~M.}\ \bibnamefont {Lattimer}}\ and\ \bibinfo {author} {\bibfnamefont {M.}~\bibnamefont {Prakash}},\ }\bibfield  {title} {\bibinfo {title} {Neutron star observations: Prognosis for equation of state constraints},\ }\href {https://doi.org/10.1016/j.physrep.2007.02.003} {\bibfield  {journal} {\bibinfo  {journal} {Physics Reports}\ }\textbf {\bibinfo {volume} {442}},\ \bibinfo {pages} {109} (\bibinfo {year} {2007})}\BibitemShut {NoStop}%
\bibitem [{\citenamefont {{\"O}zel}\ and\ \citenamefont {Freire}(2016)}]{Ozel_2016}%
  \BibitemOpen
  \bibfield  {author} {\bibinfo {author} {\bibfnamefont {F.}~\bibnamefont {{\"O}zel}}\ and\ \bibinfo {author} {\bibfnamefont {P.}~\bibnamefont {Freire}},\ }\bibfield  {title} {\bibinfo {title} {Masses, radii, and the equation of state of neutron stars},\ }\href {https://doi.org/10.1146/annurev-astro-081915-023322} {\bibfield  {journal} {\bibinfo  {journal} {Annual Review of Astronomy and Astrophysics}\ }\textbf {\bibinfo {volume} {54}},\ \bibinfo {pages} {401} (\bibinfo {year} {2016})}\BibitemShut {NoStop}%
\bibitem [{\citenamefont {Abbott}\ \emph {et~al.}(2017)\citenamefont {Abbott}, \citenamefont {Abbott}, \citenamefont {Abbott}, \citenamefont {Acernese}, \citenamefont {Ackley}, \citenamefont {Adams}, \citenamefont {Adams}, \citenamefont {Addesso}, \citenamefont {Adhikari}, \citenamefont {Adya}, \citenamefont {Affeldt}, \citenamefont {Afrough}, \citenamefont {Agarwal}, \citenamefont {Agathos}, \citenamefont {Agatsuma}, \citenamefont {Aggarwal}, \citenamefont {Aguiar}, \citenamefont {Aiello}, \citenamefont {Ain}, \citenamefont {Ajith}, \citenamefont {Allen}, \citenamefont {Allen}, \citenamefont {Allocca}, \citenamefont {Altin} \emph {et~al.}}]{Abbott2017}%
  \BibitemOpen
  \bibfield  {author} {\bibinfo {author} {\bibfnamefont {B.~P.}\ \bibnamefont {Abbott}}, \bibinfo {author} {\bibfnamefont {R.}~\bibnamefont {Abbott}}, \bibinfo {author} {\bibfnamefont {T.~D.}\ \bibnamefont {Abbott}}, \bibinfo {author} {\bibfnamefont {F.}~\bibnamefont {Acernese}}, \bibinfo {author} {\bibfnamefont {K.}~\bibnamefont {Ackley}}, \bibinfo {author} {\bibfnamefont {C.}~\bibnamefont {Adams}}, \bibinfo {author} {\bibfnamefont {T.}~\bibnamefont {Adams}}, \bibinfo {author} {\bibfnamefont {P.}~\bibnamefont {Addesso}}, \bibinfo {author} {\bibfnamefont {R.~X.}\ \bibnamefont {Adhikari}}, \bibinfo {author} {\bibfnamefont {V.~B.}\ \bibnamefont {Adya}}, \bibinfo {author} {\bibfnamefont {C.}~\bibnamefont {Affeldt}}, \bibinfo {author} {\bibfnamefont {M.}~\bibnamefont {Afrough}}, \bibinfo {author} {\bibfnamefont {B.}~\bibnamefont {Agarwal}}, \bibinfo {author} {\bibfnamefont {M.}~\bibnamefont {Agathos}}, \bibinfo {author} {\bibfnamefont {K.}~\bibnamefont {Agatsuma}}, \bibinfo {author} {\bibfnamefont
  {N.}~\bibnamefont {Aggarwal}}, \bibinfo {author} {\bibfnamefont {O.~D.}\ \bibnamefont {Aguiar}}, \bibinfo {author} {\bibfnamefont {L.}~\bibnamefont {Aiello}}, \bibinfo {author} {\bibfnamefont {A.}~\bibnamefont {Ain}}, \bibinfo {author} {\bibfnamefont {P.}~\bibnamefont {Ajith}}, \bibinfo {author} {\bibfnamefont {B.}~\bibnamefont {Allen}}, \bibinfo {author} {\bibfnamefont {G.}~\bibnamefont {Allen}}, \bibinfo {author} {\bibfnamefont {A.}~\bibnamefont {Allocca}}, \bibinfo {author} {\bibfnamefont {P.~A.}\ \bibnamefont {Altin}}, \emph {et~al.} (\bibinfo {collaboration} {LIGO Scientific Collaboration and Virgo Collaboration}),\ }\href {https://doi.org/10.1103/PhysRevLett.119.161101} {\bibfield  {journal} {\bibinfo  {journal} {Phys. Rev. Lett.}\ }\textbf {\bibinfo {volume} {119}},\ \bibinfo {pages} {161101} (\bibinfo {year} {2017})}\BibitemShut {NoStop}%
\bibitem [{\citenamefont {Bogdanov}\ \emph {et~al.}(2019)\citenamefont {Bogdanov} \emph {et~al.}}]{Bogdanov_2019}%
  \BibitemOpen
  \bibfield  {author} {\bibinfo {author} {\bibfnamefont {S.}~\bibnamefont {Bogdanov}} \emph {et~al.},\ }\bibfield  {title} {\bibinfo {title} {{Constraining the Neutron Star Mass{\textendash}Radius Relation and Dense Matter Equation of State with $NICER$. II. Emission from Hot Spots on a Rapidly Rotating Neutron Star}},\ }\href {https://doi.org/10.3847/2041-8213/ab5968} {\bibfield  {journal} {\bibinfo  {journal} {Astrophys. J. Lett.}\ }\textbf {\bibinfo {volume} {887}},\ \bibinfo {pages} {L26} (\bibinfo {year} {2019})},\ \Eprint {https://arxiv.org/abs/1912.05707} {arXiv:1912.05707 [astro-ph.HE]} \BibitemShut {NoStop}%
\bibitem [{\citenamefont {Bogdanov}\ \emph {et~al.}(2021)\citenamefont {Bogdanov} \emph {et~al.}}]{Bogdanov_2021}%
  \BibitemOpen
  \bibfield  {author} {\bibinfo {author} {\bibfnamefont {S.}~\bibnamefont {Bogdanov}} \emph {et~al.},\ }\bibfield  {title} {\bibinfo {title} {{Constraining the Neutron Star Mass-Radius Relation and Dense Matter Equation of State with NICER. III. Model Description and Verification of Parameter Estimation Codes}},\ }\href {https://doi.org/10.3847/2041-8213/abfb79} {\bibfield  {journal} {\bibinfo  {journal} {Astrophys. J. Lett.}\ }\textbf {\bibinfo {volume} {914}},\ \bibinfo {pages} {L15} (\bibinfo {year} {2021})},\ \Eprint {https://arxiv.org/abs/2104.06928} {arXiv:2104.06928 [astro-ph.HE]} \BibitemShut {NoStop}%
\bibitem [{\citenamefont {{The LIGO Scientific Collaboration}}\ and\ \citenamefont {{The Virgo Collaboration}}(2018)}]{Abbott_2018}%
  \BibitemOpen
  \bibfield  {author} {\bibinfo {author} {\bibnamefont {{The LIGO Scientific Collaboration}}}\ and\ \bibinfo {author} {\bibnamefont {{The Virgo Collaboration}}},\ }\bibfield  {title} {\bibinfo {title} {Gw170817: Measurements of neutron star radii and equation of state},\ }\href {https://doi.org/10.1103/PhysRevLett.121.161101} {\bibfield  {journal} {\bibinfo  {journal} {Physical Review Letters}\ }\textbf {\bibinfo {volume} {121}},\ \bibinfo {pages} {161101} (\bibinfo {year} {2018})},\ \Eprint {https://arxiv.org/abs/1805.11581} {arXiv:1805.11581 [astro-ph.HE]} \BibitemShut {NoStop}%
\bibitem [{\citenamefont {De}\ \emph {et~al.}(2018)\citenamefont {De}, \citenamefont {Finstad}, \citenamefont {Lattimer}, \citenamefont {Brown}, \citenamefont {Berger},\ and\ \citenamefont {Biwer}}]{De_2018}%
  \BibitemOpen
  \bibfield  {author} {\bibinfo {author} {\bibfnamefont {S.}~\bibnamefont {De}}, \bibinfo {author} {\bibfnamefont {D.}~\bibnamefont {Finstad}}, \bibinfo {author} {\bibfnamefont {J.~M.}\ \bibnamefont {Lattimer}}, \bibinfo {author} {\bibfnamefont {D.~A.}\ \bibnamefont {Brown}}, \bibinfo {author} {\bibfnamefont {E.}~\bibnamefont {Berger}},\ and\ \bibinfo {author} {\bibfnamefont {C.~M.}\ \bibnamefont {Biwer}},\ }\bibfield  {title} {\bibinfo {title} {Tidal deformabilities and radii of neutron stars from the observation of gw170817},\ }\href {https://doi.org/10.1103/PhysRevLett.121.091102} {\bibfield  {journal} {\bibinfo  {journal} {Physical Review Letters}\ }\textbf {\bibinfo {volume} {121}},\ \bibinfo {pages} {091102} (\bibinfo {year} {2018})},\ \Eprint {https://arxiv.org/abs/1804.08583} {arXiv:1804.08583 [astro-ph.HE]} \BibitemShut {NoStop}%
\bibitem [{\citenamefont {Miller}\ \emph {et~al.}(2019)\citenamefont {Miller}, \citenamefont {Lamb}, \citenamefont {Dittmann}, \citenamefont {Bogdanov}, \citenamefont {Arzoumanian}, \citenamefont {Gendreau}, \citenamefont {Guillot}, \citenamefont {Harding}, \citenamefont {Ho}, \citenamefont {Lattimer}, \citenamefont {Ludlam}, \citenamefont {Mahmoodifar}, \citenamefont {Morsink}, \citenamefont {Ray}, \citenamefont {Strohmayer}, \citenamefont {Wood}, \citenamefont {Enoto}, \citenamefont {Foster}, \citenamefont {Okajima}, \citenamefont {Prigozhin},\ and\ \citenamefont {Soong}}]{Miller_2019}%
  \BibitemOpen
  \bibfield  {author} {\bibinfo {author} {\bibfnamefont {M.~C.}\ \bibnamefont {Miller}}, \bibinfo {author} {\bibfnamefont {F.~K.}\ \bibnamefont {Lamb}}, \bibinfo {author} {\bibfnamefont {A.~J.}\ \bibnamefont {Dittmann}}, \bibinfo {author} {\bibfnamefont {S.}~\bibnamefont {Bogdanov}}, \bibinfo {author} {\bibfnamefont {Z.}~\bibnamefont {Arzoumanian}}, \bibinfo {author} {\bibfnamefont {K.~C.}\ \bibnamefont {Gendreau}}, \bibinfo {author} {\bibfnamefont {S.}~\bibnamefont {Guillot}}, \bibinfo {author} {\bibfnamefont {A.~K.}\ \bibnamefont {Harding}}, \bibinfo {author} {\bibfnamefont {W.~C.~G.}\ \bibnamefont {Ho}}, \bibinfo {author} {\bibfnamefont {J.~M.}\ \bibnamefont {Lattimer}}, \bibinfo {author} {\bibfnamefont {R.~M.}\ \bibnamefont {Ludlam}}, \bibinfo {author} {\bibfnamefont {S.}~\bibnamefont {Mahmoodifar}}, \bibinfo {author} {\bibfnamefont {S.~M.}\ \bibnamefont {Morsink}}, \bibinfo {author} {\bibfnamefont {P.~S.}\ \bibnamefont {Ray}}, \bibinfo {author} {\bibfnamefont {T.~E.}\ \bibnamefont {Strohmayer}}, \bibinfo
  {author} {\bibfnamefont {K.~S.}\ \bibnamefont {Wood}}, \bibinfo {author} {\bibfnamefont {T.}~\bibnamefont {Enoto}}, \bibinfo {author} {\bibfnamefont {R.}~\bibnamefont {Foster}}, \bibinfo {author} {\bibfnamefont {T.}~\bibnamefont {Okajima}}, \bibinfo {author} {\bibfnamefont {G.}~\bibnamefont {Prigozhin}},\ and\ \bibinfo {author} {\bibfnamefont {Y.}~\bibnamefont {Soong}},\ }\bibfield  {title} {\bibinfo {title} {Psr j0030+0451 mass and radius from nicer data and implications for the properties of neutron star matter},\ }\href {https://doi.org/10.3847/2041-8213/ab50c5} {\bibfield  {journal} {\bibinfo  {journal} {The Astrophysical Journal Letters}\ }\textbf {\bibinfo {volume} {887}},\ \bibinfo {pages} {L24} (\bibinfo {year} {2019})},\ \Eprint {https://arxiv.org/abs/1912.05705} {arXiv:1912.05705 [astro-ph.HE]} \BibitemShut {NoStop}%
\bibitem [{\citenamefont {Riley}\ \emph {et~al.}(2021)\citenamefont {Riley}, \citenamefont {Watts}, \citenamefont {Ray}, \citenamefont {Bogdanov}, \citenamefont {Guillot}, \citenamefont {Morsink}, \citenamefont {Bilous}, \citenamefont {Arzoumanian}, \citenamefont {Choudhury}, \citenamefont {Deneva}, \citenamefont {Gendreau}, \citenamefont {Harding}, \citenamefont {Ho}, \citenamefont {Lattimer}, \citenamefont {Loewenstein}, \citenamefont {Ludlam}, \citenamefont {Markwardt}, \citenamefont {Okajima}, \citenamefont {Prescod-Weinstein}, \citenamefont {Remillard},\ and\ \citenamefont {Wolff}}]{Riley_2021}%
  \BibitemOpen
  \bibfield  {author} {\bibinfo {author} {\bibfnamefont {T.~E.}\ \bibnamefont {Riley}}, \bibinfo {author} {\bibfnamefont {A.~L.}\ \bibnamefont {Watts}}, \bibinfo {author} {\bibfnamefont {P.~S.}\ \bibnamefont {Ray}}, \bibinfo {author} {\bibfnamefont {S.}~\bibnamefont {Bogdanov}}, \bibinfo {author} {\bibfnamefont {S.}~\bibnamefont {Guillot}}, \bibinfo {author} {\bibfnamefont {S.~M.}\ \bibnamefont {Morsink}}, \bibinfo {author} {\bibfnamefont {A.~V.}\ \bibnamefont {Bilous}}, \bibinfo {author} {\bibfnamefont {Z.}~\bibnamefont {Arzoumanian}}, \bibinfo {author} {\bibfnamefont {D.}~\bibnamefont {Choudhury}}, \bibinfo {author} {\bibfnamefont {J.~S.}\ \bibnamefont {Deneva}}, \bibinfo {author} {\bibfnamefont {K.~C.}\ \bibnamefont {Gendreau}}, \bibinfo {author} {\bibfnamefont {A.~K.}\ \bibnamefont {Harding}}, \bibinfo {author} {\bibfnamefont {W.~C.~G.}\ \bibnamefont {Ho}}, \bibinfo {author} {\bibfnamefont {J.~M.}\ \bibnamefont {Lattimer}}, \bibinfo {author} {\bibfnamefont {M.}~\bibnamefont {Loewenstein}}, \bibinfo
  {author} {\bibfnamefont {R.~M.}\ \bibnamefont {Ludlam}}, \bibinfo {author} {\bibfnamefont {C.~B.}\ \bibnamefont {Markwardt}}, \bibinfo {author} {\bibfnamefont {T.}~\bibnamefont {Okajima}}, \bibinfo {author} {\bibfnamefont {C.}~\bibnamefont {Prescod-Weinstein}}, \bibinfo {author} {\bibfnamefont {R.~A.}\ \bibnamefont {Remillard}},\ and\ \bibinfo {author} {\bibfnamefont {M.~T.}\ \bibnamefont {Wolff}},\ }\bibfield  {title} {\bibinfo {title} {A nicer view of the massive pulsar psr j0740+6620 informed by radio timing and xmm-newton spectroscopy},\ }\href {https://doi.org/10.3847/2041-8213/ac0a81} {\bibfield  {journal} {\bibinfo  {journal} {The Astrophysical Journal Letters}\ }\textbf {\bibinfo {volume} {918}},\ \bibinfo {pages} {L27} (\bibinfo {year} {2021})},\ \Eprint {https://arxiv.org/abs/2105.06980} {arXiv:2105.06980 [astro-ph.HE]} \BibitemShut {NoStop}%
\bibitem [{\citenamefont {Fasano}\ \emph {et~al.}(2019)\citenamefont {Fasano}, \citenamefont {Abdelsalhin}, \citenamefont {Maselli},\ and\ \citenamefont {Ferrari}}]{Fasano_2019}%
  \BibitemOpen
  \bibfield  {author} {\bibinfo {author} {\bibfnamefont {M.}~\bibnamefont {Fasano}}, \bibinfo {author} {\bibfnamefont {T.}~\bibnamefont {Abdelsalhin}}, \bibinfo {author} {\bibfnamefont {A.}~\bibnamefont {Maselli}},\ and\ \bibinfo {author} {\bibfnamefont {V.}~\bibnamefont {Ferrari}},\ }\bibfield  {title} {\bibinfo {title} {Constraining the neutron star equation of state using multiband independent measurements of radii and tidal deformabilities},\ }\href {https://doi.org/10.1103/PhysRevLett.123.141101} {\bibfield  {journal} {\bibinfo  {journal} {Physical Review Letters}\ }\textbf {\bibinfo {volume} {123}},\ \bibinfo {pages} {141101} (\bibinfo {year} {2019})},\ \Eprint {https://arxiv.org/abs/1902.05078} {arXiv:1902.05078 [astro-ph.HE]} \BibitemShut {NoStop}%
\bibitem [{\citenamefont {Goldman}\ and\ \citenamefont {Nussinov}(1989)}]{Goldman1989}%
  \BibitemOpen
  \bibfield  {author} {\bibinfo {author} {\bibfnamefont {I.}~\bibnamefont {Goldman}}\ and\ \bibinfo {author} {\bibfnamefont {S.}~\bibnamefont {Nussinov}},\ }\bibfield  {title} {\bibinfo {title} {{Weakly Interacting Massive Particles and Neutron Stars}},\ }\href {https://doi.org/10.1103/PhysRevD.40.3221} {\bibfield  {journal} {\bibinfo  {journal} {Phys. Rev. D}\ }\textbf {\bibinfo {volume} {40}},\ \bibinfo {pages} {3221} (\bibinfo {year} {1989})}\BibitemShut {NoStop}%
\bibitem [{\citenamefont {de~Lavallaz}\ and\ \citenamefont {Fairbairn}(2010)}]{deLavallaz2010}%
  \BibitemOpen
  \bibfield  {author} {\bibinfo {author} {\bibfnamefont {A.}~\bibnamefont {de~Lavallaz}}\ and\ \bibinfo {author} {\bibfnamefont {M.}~\bibnamefont {Fairbairn}},\ }\bibfield  {title} {\bibinfo {title} {{Neutron Stars as Dark Matter Probes}},\ }\href {https://doi.org/10.1103/PhysRevD.81.123521} {\bibfield  {journal} {\bibinfo  {journal} {Phys. Rev. D}\ }\textbf {\bibinfo {volume} {81}},\ \bibinfo {pages} {123521} (\bibinfo {year} {2010})},\ \Eprint {https://arxiv.org/abs/1004.0629} {arXiv:1004.0629 [astro-ph.GA]} \BibitemShut {NoStop}%
\bibitem [{\citenamefont {Kouvaris}(2012)}]{Kouvaris2012}%
  \BibitemOpen
  \bibfield  {author} {\bibinfo {author} {\bibfnamefont {C.}~\bibnamefont {Kouvaris}},\ }\bibfield  {title} {\bibinfo {title} {Limits on self-interacting dark matter from neutron stars},\ }\href {https://doi.org/10.1103/PhysRevLett.108.191301} {\bibfield  {journal} {\bibinfo  {journal} {Phys. Rev. Lett.}\ }\textbf {\bibinfo {volume} {108}},\ \bibinfo {pages} {191301} (\bibinfo {year} {2012})}\BibitemShut {NoStop}%
\bibitem [{\citenamefont {G{\"u}ver}\ \emph {et~al.}(2014)\citenamefont {G{\"u}ver}, \citenamefont {Erkoca}, \citenamefont {Hall~Reno},\ and\ \citenamefont {Sarcevic}}]{Guver2012}%
  \BibitemOpen
  \bibfield  {author} {\bibinfo {author} {\bibfnamefont {T.}~\bibnamefont {G{\"u}ver}}, \bibinfo {author} {\bibfnamefont {A.~E.}\ \bibnamefont {Erkoca}}, \bibinfo {author} {\bibfnamefont {M.}~\bibnamefont {Hall~Reno}},\ and\ \bibinfo {author} {\bibfnamefont {I.}~\bibnamefont {Sarcevic}},\ }\bibfield  {title} {\bibinfo {title} {{On the capture of dark matter by neutron stars}},\ }\href {https://doi.org/10.1088/1475-7516/2014/05/013} {\bibfield  {journal} {\bibinfo  {journal} {JCAP}\ }\textbf {\bibinfo {volume} {05}},\ \bibinfo {pages} {013}},\ \Eprint {https://arxiv.org/abs/1201.2400} {arXiv:1201.2400 [hep-ph]} \BibitemShut {NoStop}%
\bibitem [{\citenamefont {Bramante}\ and\ \citenamefont {Linden}(2014)}]{Bramante2014}%
  \BibitemOpen
  \bibfield  {author} {\bibinfo {author} {\bibfnamefont {J.}~\bibnamefont {Bramante}}\ and\ \bibinfo {author} {\bibfnamefont {T.}~\bibnamefont {Linden}},\ }\bibfield  {title} {\bibinfo {title} {Detecting dark matter with imploding pulsars in the galactic center},\ }\bibfield  {journal} {\bibinfo  {journal} {Physical Review Letters}\ }\textbf {\bibinfo {volume} {113}},\ \href {https://doi.org/10.1103/physrevlett.113.191301} {10.1103/physrevlett.113.191301} (\bibinfo {year} {2014})\BibitemShut {NoStop}%
\bibitem [{\citenamefont {Baryakhtar}\ \emph {et~al.}(2017)\citenamefont {Baryakhtar}, \citenamefont {Bramante}, \citenamefont {Li}, \citenamefont {Linden},\ and\ \citenamefont {Raj}}]{Baryakhtar2017}%
  \BibitemOpen
  \bibfield  {author} {\bibinfo {author} {\bibfnamefont {M.}~\bibnamefont {Baryakhtar}}, \bibinfo {author} {\bibfnamefont {J.}~\bibnamefont {Bramante}}, \bibinfo {author} {\bibfnamefont {S.~W.}\ \bibnamefont {Li}}, \bibinfo {author} {\bibfnamefont {T.}~\bibnamefont {Linden}},\ and\ \bibinfo {author} {\bibfnamefont {N.}~\bibnamefont {Raj}},\ }\bibfield  {title} {\bibinfo {title} {Dark kinetic heating of neutron stars and an infrared window on {WIMPs}, {SIMPs}, and pure {Higgsinos}},\ }\href {https://doi.org/10.1103/PhysRevLett.119.131801} {\bibfield  {journal} {\bibinfo  {journal} {Phys. Rev. Lett.}\ }\textbf {\bibinfo {volume} {119}},\ \bibinfo {pages} {131801} (\bibinfo {year} {2017})}\BibitemShut {NoStop}%
\bibitem [{\citenamefont {Kouvaris}\ and\ \citenamefont {Nielsen}(2015)}]{Kouvaris2015}%
  \BibitemOpen
  \bibfield  {author} {\bibinfo {author} {\bibfnamefont {C.}~\bibnamefont {Kouvaris}}\ and\ \bibinfo {author} {\bibfnamefont {N.~G.}\ \bibnamefont {Nielsen}},\ }\bibfield  {title} {\bibinfo {title} {{Asymmetric Dark Matter Stars}},\ }\href {https://doi.org/10.1103/PhysRevD.92.063526} {\bibfield  {journal} {\bibinfo  {journal} {Phys. Rev. D}\ }\textbf {\bibinfo {volume} {92}},\ \bibinfo {pages} {063526} (\bibinfo {year} {2015})},\ \Eprint {https://arxiv.org/abs/1507.00959} {arXiv:1507.00959 [hep-ph]} \BibitemShut {NoStop}%
\bibitem [{\citenamefont {Shawqi}\ and\ \citenamefont {Morsink}(2024)}]{Shawqi2024}%
  \BibitemOpen
  \bibfield  {author} {\bibinfo {author} {\bibfnamefont {S.}~\bibnamefont {Shawqi}}\ and\ \bibinfo {author} {\bibfnamefont {S.~M.}\ \bibnamefont {Morsink}},\ }\bibfield  {title} {\bibinfo {title} {{Interpreting Mass and Radius Measurements of Neutron Stars with Dark Matter Halos}},\ }\href {https://doi.org/10.3847/1538-4357/ad77c1} {\bibfield  {journal} {\bibinfo  {journal} {Astrophys. J.}\ }\textbf {\bibinfo {volume} {975}},\ \bibinfo {pages} {123} (\bibinfo {year} {2024})},\ \Eprint {https://arxiv.org/abs/2406.03332} {arXiv:2406.03332 [astro-ph.HE]} \BibitemShut {NoStop}%
\bibitem [{\citenamefont {Bertone}\ and\ \citenamefont {Tait}(2018)}]{Bertone2018}%
  \BibitemOpen
  \bibfield  {author} {\bibinfo {author} {\bibfnamefont {G.}~\bibnamefont {Bertone}}\ and\ \bibinfo {author} {\bibfnamefont {T.~M.~P.}\ \bibnamefont {Tait}},\ }\bibfield  {title} {\bibinfo {title} {A new era in the search for dark matter},\ }\href {https://doi.org/10.1038/s41586-018-0542-z} {\bibfield  {journal} {\bibinfo  {journal} {Nature}\ }\textbf {\bibinfo {volume} {562}},\ \bibinfo {pages} {51} (\bibinfo {year} {2018})}\BibitemShut {NoStop}%
\bibitem [{\citenamefont {Das}\ \emph {et~al.}(2022)\citenamefont {Das}, \citenamefont {Malik},\ and\ \citenamefont {Nayak}}]{Das2020}%
  \BibitemOpen
  \bibfield  {author} {\bibinfo {author} {\bibfnamefont {A.}~\bibnamefont {Das}}, \bibinfo {author} {\bibfnamefont {T.}~\bibnamefont {Malik}},\ and\ \bibinfo {author} {\bibfnamefont {A.~C.}\ \bibnamefont {Nayak}},\ }\bibfield  {title} {\bibinfo {title} {{Dark matter admixed neutron star properties in light of gravitational wave observations: A two fluid approach}},\ }\href {https://doi.org/10.1103/PhysRevD.105.123034} {\bibfield  {journal} {\bibinfo  {journal} {Phys. Rev. D}\ }\textbf {\bibinfo {volume} {105}},\ \bibinfo {pages} {123034} (\bibinfo {year} {2022})},\ \Eprint {https://arxiv.org/abs/2011.01318} {arXiv:2011.01318 [nucl-th]} \BibitemShut {NoStop}%
\bibitem [{\citenamefont {Leung}\ \emph {et~al.}(2013)\citenamefont {Leung}, \citenamefont {Chu}, \citenamefont {Lin},\ and\ \citenamefont {Wong}}]{Leung2013}%
  \BibitemOpen
  \bibfield  {author} {\bibinfo {author} {\bibfnamefont {S.~C.}\ \bibnamefont {Leung}}, \bibinfo {author} {\bibfnamefont {M.~C.}\ \bibnamefont {Chu}}, \bibinfo {author} {\bibfnamefont {L.~M.}\ \bibnamefont {Lin}},\ and\ \bibinfo {author} {\bibfnamefont {K.~W.}\ \bibnamefont {Wong}},\ }\bibfield  {title} {\bibinfo {title} {{Dark-matter admixed white dwarfs}},\ }\href {https://doi.org/10.1103/PhysRevD.87.123506} {\bibfield  {journal} {\bibinfo  {journal} {Phys. Rev. D}\ }\textbf {\bibinfo {volume} {87}},\ \bibinfo {pages} {123506} (\bibinfo {year} {2013})},\ \Eprint {https://arxiv.org/abs/1305.6142} {arXiv:1305.6142 [astro-ph.CO]} \BibitemShut {NoStop}%
\bibitem [{\citenamefont {Giangrandi}\ \emph {et~al.}(2023)\citenamefont {Giangrandi}, \citenamefont {Sagun}, \citenamefont {Ivanytskyi}, \citenamefont {Provid{\^e}ncia},\ and\ \citenamefont {Dietrich}}]{Giangrandi2022}%
  \BibitemOpen
  \bibfield  {author} {\bibinfo {author} {\bibfnamefont {E.}~\bibnamefont {Giangrandi}}, \bibinfo {author} {\bibfnamefont {V.}~\bibnamefont {Sagun}}, \bibinfo {author} {\bibfnamefont {O.}~\bibnamefont {Ivanytskyi}}, \bibinfo {author} {\bibfnamefont {C.}~\bibnamefont {Provid{\^e}ncia}},\ and\ \bibinfo {author} {\bibfnamefont {T.}~\bibnamefont {Dietrich}},\ }\bibfield  {title} {\bibinfo {title} {{The Effects of Self-interacting Bosonic Dark Matter on Neutron Star Properties}},\ }\href {https://doi.org/10.3847/1538-4357/ace104} {\bibfield  {journal} {\bibinfo  {journal} {Astrophys. J.}\ }\textbf {\bibinfo {volume} {953}},\ \bibinfo {pages} {115} (\bibinfo {year} {2023})},\ \Eprint {https://arxiv.org/abs/2209.10905} {arXiv:2209.10905 [astro-ph.HE]} \BibitemShut {NoStop}%
\bibitem [{\citenamefont {Sun}\ and\ \citenamefont {Wen}(2024)}]{Sun2023}%
  \BibitemOpen
  \bibfield  {author} {\bibinfo {author} {\bibfnamefont {H.}~\bibnamefont {Sun}}\ and\ \bibinfo {author} {\bibfnamefont {D.}~\bibnamefont {Wen}},\ }\bibfield  {title} {\bibinfo {title} {{New criterion for the existence of dark matter in neutron stars}},\ }\href {https://doi.org/10.1103/PhysRevD.109.123037} {\bibfield  {journal} {\bibinfo  {journal} {Phys. Rev. D}\ }\textbf {\bibinfo {volume} {109}},\ \bibinfo {pages} {123037} (\bibinfo {year} {2024})},\ \Eprint {https://arxiv.org/abs/2312.17288} {arXiv:2312.17288 [astro-ph.HE]} \BibitemShut {NoStop}%
\bibitem [{\citenamefont {Konstantinou}(2024)}]{Konstantinou2024}%
  \BibitemOpen
  \bibfield  {author} {\bibinfo {author} {\bibfnamefont {A.}~\bibnamefont {Konstantinou}},\ }\bibfield  {title} {\bibinfo {title} {{The Effect of a Dark Matter Core on the Structure of a Rotating Neutron Star}},\ }\href {https://doi.org/10.3847/1538-4357/ad4701} {\bibfield  {journal} {\bibinfo  {journal} {Astrophys. J.}\ }\textbf {\bibinfo {volume} {968}},\ \bibinfo {pages} {83} (\bibinfo {year} {2024})},\ \Eprint {https://arxiv.org/abs/2405.01487} {arXiv:2405.01487 [astro-ph.HE]} \BibitemShut {NoStop}%
\bibitem [{\citenamefont {Kumar}\ \emph {et~al.}(2025)\citenamefont {Kumar}, \citenamefont {Girmohanta},\ and\ \citenamefont {Sotani}}]{Kumar2025}%
  \BibitemOpen
  \bibfield  {author} {\bibinfo {author} {\bibfnamefont {A.}~\bibnamefont {Kumar}}, \bibinfo {author} {\bibfnamefont {S.}~\bibnamefont {Girmohanta}},\ and\ \bibinfo {author} {\bibfnamefont {H.}~\bibnamefont {Sotani}},\ }\bibfield  {title} {\bibinfo {title} {{Multi-messenger and cosmological constraints on dark matter through two-fluid neutron star modeling}},\ }\href {https://doi.org/10.1140/epjc/s10052-025-14849-9} {\bibfield  {journal} {\bibinfo  {journal} {Eur. Phys. J. C}\ }\textbf {\bibinfo {volume} {85}},\ \bibinfo {pages} {1109} (\bibinfo {year} {2025})},\ \Eprint {https://arxiv.org/abs/2501.16829} {arXiv:2501.16829 [astro-ph.HE]} \BibitemShut {NoStop}%
\bibitem [{\citenamefont {karan}\ \emph {et~al.}(2026)\citenamefont {karan}, \citenamefont {Malik}, \citenamefont {Saha}, \citenamefont {Provid{\^e}ncia},\ and\ \citenamefont {Mallick}}]{karan2026}%
  \BibitemOpen
  \bibfield  {author} {\bibinfo {author} {\bibfnamefont {A.}~\bibnamefont {karan}}, \bibinfo {author} {\bibfnamefont {T.}~\bibnamefont {Malik}}, \bibinfo {author} {\bibfnamefont {A.~K.}\ \bibnamefont {Saha}}, \bibinfo {author} {\bibfnamefont {C.}~\bibnamefont {Provid{\^e}ncia}},\ and\ \bibinfo {author} {\bibfnamefont {R.}~\bibnamefont {Mallick}},\ }\bibfield  {title} {\bibinfo {title} {{Neutron stars with an agnostic dark sector: Core and halo configurations from a two-fluid approach}},\ }\href {https://doi.org/10.1103/qbv7-lzqf} {\bibfield  {journal} {\bibinfo  {journal} {Phys. Rev. D}\ }\textbf {\bibinfo {volume} {114}},\ \bibinfo {pages} {103046} (\bibinfo {year} {2026})},\ \Eprint {https://arxiv.org/abs/2607.03840} {arXiv:2607.03840 [astro-ph.HE]} \BibitemShut {NoStop}%
\bibitem [{\citenamefont {Panotopoulos}\ and\ \citenamefont {Lopes}(2017)}]{Panotopoulos2017}%
  \BibitemOpen
  \bibfield  {author} {\bibinfo {author} {\bibfnamefont {G.}~\bibnamefont {Panotopoulos}}\ and\ \bibinfo {author} {\bibfnamefont {I.}~\bibnamefont {Lopes}},\ }\bibfield  {title} {\bibinfo {title} {{Dark matter effect on realistic equation of state in neutron stars}},\ }\href {https://doi.org/10.1103/PhysRevD.96.083004} {\bibfield  {journal} {\bibinfo  {journal} {Phys. Rev. D}\ }\textbf {\bibinfo {volume} {96}},\ \bibinfo {pages} {083004} (\bibinfo {year} {2017})},\ \Eprint {https://arxiv.org/abs/1709.06312} {arXiv:1709.06312 [hep-ph]} \BibitemShut {NoStop}%
\bibitem [{\citenamefont {Dutra}\ \emph {et~al.}(2022)\citenamefont {Dutra}, \citenamefont {Lenzi},\ and\ \citenamefont {Louren{\c{c}}o}}]{Dutra2022}%
  \BibitemOpen
  \bibfield  {author} {\bibinfo {author} {\bibfnamefont {M.}~\bibnamefont {Dutra}}, \bibinfo {author} {\bibfnamefont {C.~H.}\ \bibnamefont {Lenzi}},\ and\ \bibinfo {author} {\bibfnamefont {O.}~\bibnamefont {Louren{\c{c}}o}},\ }\bibfield  {title} {\bibinfo {title} {{Dark particle mass effects on neutron star properties from a short-range correlated hadronic model}},\ }\href {https://doi.org/10.1093/mnras/stac2986} {\bibfield  {journal} {\bibinfo  {journal} {Mon. Not. Roy. Astron. Soc.}\ }\textbf {\bibinfo {volume} {517}},\ \bibinfo {pages} {4265} (\bibinfo {year} {2022})},\ \Eprint {https://arxiv.org/abs/2211.10263} {arXiv:2211.10263 [nucl-th]} \BibitemShut {NoStop}%
\bibitem [{\citenamefont {Louren{\c{c}}o}\ \emph {et~al.}(2022)\citenamefont {Louren{\c{c}}o}, \citenamefont {Lenzi}, \citenamefont {Frederico},\ and\ \citenamefont {Dutra}}]{Lourenco2022}%
  \BibitemOpen
  \bibfield  {author} {\bibinfo {author} {\bibfnamefont {O.}~\bibnamefont {Louren{\c{c}}o}}, \bibinfo {author} {\bibfnamefont {C.~H.}\ \bibnamefont {Lenzi}}, \bibinfo {author} {\bibfnamefont {T.}~\bibnamefont {Frederico}},\ and\ \bibinfo {author} {\bibfnamefont {M.}~\bibnamefont {Dutra}},\ }\bibfield  {title} {\bibinfo {title} {{Dark matter effects on tidal deformabilities and moment of inertia in a hadronic model with short-range correlations}},\ }\href {https://doi.org/10.1103/PhysRevD.106.043010} {\bibfield  {journal} {\bibinfo  {journal} {Phys. Rev. D}\ }\textbf {\bibinfo {volume} {106}},\ \bibinfo {pages} {043010} (\bibinfo {year} {2022})},\ \Eprint {https://arxiv.org/abs/2208.06067} {arXiv:2208.06067 [nucl-th]} \BibitemShut {NoStop}%
\bibitem [{\citenamefont {Chen}\ and\ \citenamefont {Lin}(2018)}]{Chen2018}%
  \BibitemOpen
  \bibfield  {author} {\bibinfo {author} {\bibfnamefont {C.-S.}\ \bibnamefont {Chen}}\ and\ \bibinfo {author} {\bibfnamefont {Y.-H.}\ \bibnamefont {Lin}},\ }\bibfield  {title} {\bibinfo {title} {{Reheating neutron stars with the annihilation of self-interacting dark matter}},\ }\href {https://doi.org/10.1007/JHEP08(2018)069} {\bibfield  {journal} {\bibinfo  {journal} {JHEP}\ }\textbf {\bibinfo {volume} {08}},\ \bibinfo {pages} {069}},\ \Eprint {https://arxiv.org/abs/1804.03409} {arXiv:1804.03409 [hep-ph]} \BibitemShut {NoStop}%
\bibitem [{\citenamefont {Ávila}\ \emph {et~al.}(2024)\citenamefont {Ávila}, \citenamefont {Giangrandi}, \citenamefont {Sagun}, \citenamefont {Ivanytskyi},\ and\ \citenamefont {Providência}}]{Avila2024}%
  \BibitemOpen
  \bibfield  {author} {\bibinfo {author} {\bibfnamefont {A.}~\bibnamefont {Ávila}}, \bibinfo {author} {\bibfnamefont {E.}~\bibnamefont {Giangrandi}}, \bibinfo {author} {\bibfnamefont {V.}~\bibnamefont {Sagun}}, \bibinfo {author} {\bibfnamefont {O.}~\bibnamefont {Ivanytskyi}},\ and\ \bibinfo {author} {\bibfnamefont {C.}~\bibnamefont {Providência}},\ }\bibfield  {title} {\bibinfo {title} {Rapid neutron star cooling triggered by dark matter},\ }\href {https://doi.org/10.1093/mnras/stae337} {\bibfield  {journal} {\bibinfo  {journal} {Monthly Notices of the Royal Astronomical Society}\ }\textbf {\bibinfo {volume} {528}},\ \bibinfo {pages} {6319–6328} (\bibinfo {year} {2024})}\BibitemShut {NoStop}%
\bibitem [{\citenamefont {Fuller}\ and\ \citenamefont {Ott}(2015)}]{Fuller2014}%
  \BibitemOpen
  \bibfield  {author} {\bibinfo {author} {\bibfnamefont {J.}~\bibnamefont {Fuller}}\ and\ \bibinfo {author} {\bibfnamefont {C.}~\bibnamefont {Ott}},\ }\bibfield  {title} {\bibinfo {title} {{Dark Matter-induced Collapse of Neutron Stars: A Possible Link Between Fast Radio Bursts and the Missing Pulsar Problem}},\ }\href {https://doi.org/10.1093/mnrasl/slv049} {\bibfield  {journal} {\bibinfo  {journal} {Mon. Not. Roy. Astron. Soc.}\ }\textbf {\bibinfo {volume} {450}},\ \bibinfo {pages} {L71} (\bibinfo {year} {2015})},\ \Eprint {https://arxiv.org/abs/1412.6119} {arXiv:1412.6119 [astro-ph.HE]} \BibitemShut {NoStop}%
\bibitem [{\citenamefont {Kumar}\ \emph {et~al.}(2022)\citenamefont {Kumar}, \citenamefont {Das},\ and\ \citenamefont {Patra}}]{Kumar2022}%
  \BibitemOpen
  \bibfield  {author} {\bibinfo {author} {\bibfnamefont {A.}~\bibnamefont {Kumar}}, \bibinfo {author} {\bibfnamefont {H.~C.}\ \bibnamefont {Das}},\ and\ \bibinfo {author} {\bibfnamefont {S.~K.}\ \bibnamefont {Patra}},\ }\bibfield  {title} {\bibinfo {title} {{Thermal relaxation of dark matter admixed neutron star}},\ }\href {https://doi.org/10.1093/mnras/stac1013} {\bibfield  {journal} {\bibinfo  {journal} {Mon. Not. Roy. Astron. Soc.}\ }\textbf {\bibinfo {volume} {513}},\ \bibinfo {pages} {1820} (\bibinfo {year} {2022})},\ \Eprint {https://arxiv.org/abs/2203.02132} {arXiv:2203.02132 [astro-ph.HE]} \BibitemShut {NoStop}%
\bibitem [{\citenamefont {Acevedo}\ \emph {et~al.}(2021)\citenamefont {Acevedo}, \citenamefont {Bramante},\ and\ \citenamefont {Goodman}}]{Acevedo2020}%
  \BibitemOpen
  \bibfield  {author} {\bibinfo {author} {\bibfnamefont {J.~F.}\ \bibnamefont {Acevedo}}, \bibinfo {author} {\bibfnamefont {J.}~\bibnamefont {Bramante}},\ and\ \bibinfo {author} {\bibfnamefont {A.}~\bibnamefont {Goodman}},\ }\bibfield  {title} {\bibinfo {title} {{Nuclear fusion inside dark matter}},\ }\href {https://doi.org/10.1103/PhysRevD.103.123022} {\bibfield  {journal} {\bibinfo  {journal} {Phys. Rev. D}\ }\textbf {\bibinfo {volume} {103}},\ \bibinfo {pages} {123022} (\bibinfo {year} {2021})},\ \Eprint {https://arxiv.org/abs/2012.10998} {arXiv:2012.10998 [hep-ph]} \BibitemShut {NoStop}%
\bibitem [{\citenamefont {Ilie}\ \emph {et~al.}(2021)\citenamefont {Ilie}, \citenamefont {Levy}, \citenamefont {Pilawa},\ and\ \citenamefont {Zhang}}]{Ilie2020}%
  \BibitemOpen
  \bibfield  {author} {\bibinfo {author} {\bibfnamefont {C.}~\bibnamefont {Ilie}}, \bibinfo {author} {\bibfnamefont {C.}~\bibnamefont {Levy}}, \bibinfo {author} {\bibfnamefont {J.}~\bibnamefont {Pilawa}},\ and\ \bibinfo {author} {\bibfnamefont {S.}~\bibnamefont {Zhang}},\ }\bibfield  {title} {\bibinfo {title} {{Constraining dark matter properties with the first generation of stars}},\ }\href {https://doi.org/10.1103/PhysRevD.104.123031} {\bibfield  {journal} {\bibinfo  {journal} {Phys. Rev. D}\ }\textbf {\bibinfo {volume} {104}},\ \bibinfo {pages} {123031} (\bibinfo {year} {2021})},\ \Eprint {https://arxiv.org/abs/2009.11474} {arXiv:2009.11474 [astro-ph.CO]} \BibitemShut {NoStop}%
\bibitem [{\citenamefont {Issifu}\ \emph {et~al.}(2026)\citenamefont {Issifu}, \citenamefont {Thakur}, \citenamefont {Rafiei~Karkevandi}, \citenamefont {da~Silva}, \citenamefont {Menezes}, \citenamefont {Lim},\ and\ \citenamefont {Frederico}}]{Issifu2025}%
  \BibitemOpen
  \bibfield  {author} {\bibinfo {author} {\bibfnamefont {A.}~\bibnamefont {Issifu}}, \bibinfo {author} {\bibfnamefont {P.}~\bibnamefont {Thakur}}, \bibinfo {author} {\bibfnamefont {D.}~\bibnamefont {Rafiei~Karkevandi}}, \bibinfo {author} {\bibfnamefont {F.~M.}\ \bibnamefont {da~Silva}}, \bibinfo {author} {\bibfnamefont {D.~P.}\ \bibnamefont {Menezes}}, \bibinfo {author} {\bibfnamefont {Y.}~\bibnamefont {Lim}},\ and\ \bibinfo {author} {\bibfnamefont {T.}~\bibnamefont {Frederico}},\ }\bibfield  {title} {\bibinfo {title} {{Dark matter heating in evolving protoneutron stars: A two-fluid approach}},\ }\href {https://doi.org/10.1103/bhm3-jzjq} {\bibfield  {journal} {\bibinfo  {journal} {Phys. Rev. D}\ }\textbf {\bibinfo {volume} {113}},\ \bibinfo {pages} {103042} (\bibinfo {year} {2026})},\ \Eprint {https://arxiv.org/abs/2511.07567} {arXiv:2511.07567 [astro-ph.HE]} \BibitemShut {NoStop}%
\bibitem [{\citenamefont {Robles}\ \emph {et~al.}(2025)\citenamefont {Robles}, \citenamefont {Vatsyayan},\ and\ \citenamefont {Busoni}}]{Robles2025}%
  \BibitemOpen
  \bibfield  {author} {\bibinfo {author} {\bibfnamefont {S.}~\bibnamefont {Robles}}, \bibinfo {author} {\bibfnamefont {D.}~\bibnamefont {Vatsyayan}},\ and\ \bibinfo {author} {\bibfnamefont {G.}~\bibnamefont {Busoni}},\ }\bibfield  {title} {\bibinfo {title} {From capture to collapse: Revisiting black hole formation by fermionic asymmetric dark matter in neutron stars},\ }\bibfield  {journal} {\bibinfo  {journal} {Physical Review D}\ }\textbf {\bibinfo {volume} {112}},\ \href {https://doi.org/10.1103/d19k-zfjf} {10.1103/d19k-zfjf} (\bibinfo {year} {2025})\BibitemShut {NoStop}%
\bibitem [{\citenamefont {Ivanytskyi}\ \emph {et~al.}(2020)\citenamefont {Ivanytskyi}, \citenamefont {Sagun},\ and\ \citenamefont {Lopes}}]{Ivanytskyi2019}%
  \BibitemOpen
  \bibfield  {author} {\bibinfo {author} {\bibfnamefont {O.}~\bibnamefont {Ivanytskyi}}, \bibinfo {author} {\bibfnamefont {V.}~\bibnamefont {Sagun}},\ and\ \bibinfo {author} {\bibfnamefont {I.}~\bibnamefont {Lopes}},\ }\bibfield  {title} {\bibinfo {title} {{Neutron stars: New constraints on asymmetric dark matter}},\ }\href {https://doi.org/10.1103/PhysRevD.102.063028} {\bibfield  {journal} {\bibinfo  {journal} {Phys. Rev. D}\ }\textbf {\bibinfo {volume} {102}},\ \bibinfo {pages} {063028} (\bibinfo {year} {2020})},\ \Eprint {https://arxiv.org/abs/1910.09925} {arXiv:1910.09925 [astro-ph.HE]} \BibitemShut {NoStop}%
\bibitem [{\citenamefont {Mariani}\ \emph {et~al.}(2024)\citenamefont {Mariani}, \citenamefont {Albertus}, \citenamefont {del Rosario~Alessandroni}, \citenamefont {Orsaria}, \citenamefont {Perez-Garcia},\ and\ \citenamefont {Ranea-Sandoval}}]{Mariani2023}%
  \BibitemOpen
  \bibfield  {author} {\bibinfo {author} {\bibfnamefont {M.}~\bibnamefont {Mariani}}, \bibinfo {author} {\bibfnamefont {C.}~\bibnamefont {Albertus}}, \bibinfo {author} {\bibfnamefont {M.}~\bibnamefont {del Rosario~Alessandroni}}, \bibinfo {author} {\bibfnamefont {M.~G.}\ \bibnamefont {Orsaria}}, \bibinfo {author} {\bibfnamefont {M.~A.}\ \bibnamefont {Perez-Garcia}},\ and\ \bibinfo {author} {\bibfnamefont {I.~F.}\ \bibnamefont {Ranea-Sandoval}},\ }\bibfield  {title} {\bibinfo {title} {{Constraining self-interacting fermionic dark matter in admixed neutron stars using multimessenger astronomy}},\ }\href {https://doi.org/10.1093/mnras/stad3658} {\bibfield  {journal} {\bibinfo  {journal} {Mon. Not. Roy. Astron. Soc.}\ }\textbf {\bibinfo {volume} {527}},\ \bibinfo {pages} {6795} (\bibinfo {year} {2024})},\ \Eprint {https://arxiv.org/abs/2311.14004} {arXiv:2311.14004 [astro-ph.HE]} \BibitemShut {NoStop}%
\bibitem [{\citenamefont {Barbat}\ \emph {et~al.}(2024)\citenamefont {Barbat}, \citenamefont {Schaffner-Bielich},\ and\ \citenamefont {Tolos}}]{Barbat2024}%
  \BibitemOpen
  \bibfield  {author} {\bibinfo {author} {\bibfnamefont {M.~F.}\ \bibnamefont {Barbat}}, \bibinfo {author} {\bibfnamefont {J.}~\bibnamefont {Schaffner-Bielich}},\ and\ \bibinfo {author} {\bibfnamefont {L.}~\bibnamefont {Tolos}},\ }\bibfield  {title} {\bibinfo {title} {{Comprehensive study of compact stars with dark matter}},\ }\href {https://doi.org/10.1103/PhysRevD.110.023013} {\bibfield  {journal} {\bibinfo  {journal} {Phys. Rev. D}\ }\textbf {\bibinfo {volume} {110}},\ \bibinfo {pages} {023013} (\bibinfo {year} {2024})},\ \Eprint {https://arxiv.org/abs/2404.12875} {arXiv:2404.12875 [astro-ph.HE]} \BibitemShut {NoStop}%
\bibitem [{\citenamefont {Mafa}\ \emph {et~al.}(2024)\citenamefont {Mafa}, \citenamefont {Kakkat}, \citenamefont {Kubeka},\ and\ \citenamefont {Lekala}}]{Mafa2024}%
  \BibitemOpen
  \bibfield  {author} {\bibinfo {author} {\bibfnamefont {P.}~\bibnamefont {Mafa}}, \bibinfo {author} {\bibfnamefont {V.}~\bibnamefont {Kakkat}}, \bibinfo {author} {\bibfnamefont {A.}~\bibnamefont {Kubeka}},\ and\ \bibinfo {author} {\bibfnamefont {M.}~\bibnamefont {Lekala}},\ }\bibfield  {title} {\bibinfo {title} {{Modeling compact stars with two fluids}},\ }\href {https://doi.org/10.1016/j.newast.2024.102286} {\bibfield  {journal} {\bibinfo  {journal} {New Astron.}\ }\textbf {\bibinfo {volume} {113}},\ \bibinfo {pages} {102286} (\bibinfo {year} {2024})}\BibitemShut {NoStop}%
\bibitem [{\citenamefont {Kouvaris}\ and\ \citenamefont {Tinyakov}(2011)}]{KouvarisTinyakov2011}%
  \BibitemOpen
  \bibfield  {author} {\bibinfo {author} {\bibfnamefont {C.}~\bibnamefont {Kouvaris}}\ and\ \bibinfo {author} {\bibfnamefont {P.}~\bibnamefont {Tinyakov}},\ }\bibfield  {title} {\bibinfo {title} {Excluding light asymmetric bosonic dark matter},\ }\href {https://doi.org/10.1103/PhysRevLett.107.091301} {\bibfield  {journal} {\bibinfo  {journal} {Phys. Rev. Lett.}\ }\textbf {\bibinfo {volume} {107}},\ \bibinfo {pages} {091301} (\bibinfo {year} {2011})}\BibitemShut {NoStop}%
\bibitem [{\citenamefont {Takhistov}\ \emph {et~al.}(2021)\citenamefont {Takhistov}, \citenamefont {Fuller},\ and\ \citenamefont {Kusenko}}]{Takhistov2021}%
  \BibitemOpen
  \bibfield  {author} {\bibinfo {author} {\bibfnamefont {V.}~\bibnamefont {Takhistov}}, \bibinfo {author} {\bibfnamefont {G.~M.}\ \bibnamefont {Fuller}},\ and\ \bibinfo {author} {\bibfnamefont {A.}~\bibnamefont {Kusenko}},\ }\bibfield  {title} {\bibinfo {title} {Test for the origin of solar mass black holes},\ }\href {https://doi.org/10.1103/PhysRevLett.126.071101} {\bibfield  {journal} {\bibinfo  {journal} {Phys. Rev. Lett.}\ }\textbf {\bibinfo {volume} {126}},\ \bibinfo {pages} {071101} (\bibinfo {year} {2021})}\BibitemShut {NoStop}%
\bibitem [{\citenamefont {Dasgupta}\ \emph {et~al.}(2021)\citenamefont {Dasgupta}, \citenamefont {Laha},\ and\ \citenamefont {Ray}}]{Dasgupta2021}%
  \BibitemOpen
  \bibfield  {author} {\bibinfo {author} {\bibfnamefont {B.}~\bibnamefont {Dasgupta}}, \bibinfo {author} {\bibfnamefont {R.}~\bibnamefont {Laha}},\ and\ \bibinfo {author} {\bibfnamefont {A.}~\bibnamefont {Ray}},\ }\bibfield  {title} {\bibinfo {title} {Low mass black holes from dark core collapse},\ }\href {https://doi.org/10.1103/PhysRevLett.126.141105} {\bibfield  {journal} {\bibinfo  {journal} {Phys. Rev. Lett.}\ }\textbf {\bibinfo {volume} {126}},\ \bibinfo {pages} {141105} (\bibinfo {year} {2021})}\BibitemShut {NoStop}%
\bibitem [{\citenamefont {Chandrasekhar}(1964)}]{Chandrasekhar1964}%
  \BibitemOpen
  \bibfield  {author} {\bibinfo {author} {\bibfnamefont {S.}~\bibnamefont {Chandrasekhar}},\ }\bibfield  {title} {\bibinfo {title} {{Dynamical Instability of Gaseous Masses Approaching the Schwarzschild Limit in General Relativity}},\ }\href {https://doi.org/10.1103/PhysRevLett.12.114} {\bibfield  {journal} {\bibinfo  {journal} {Phys. Rev. Lett.}\ }\textbf {\bibinfo {volume} {12}},\ \bibinfo {pages} {114} (\bibinfo {year} {1964})}\BibitemShut {NoStop}%
\bibitem [{\citenamefont {Bardeen}\ \emph {et~al.}(1966)\citenamefont {Bardeen}, \citenamefont {Thorne},\ and\ \citenamefont {Meltzer}}]{Bardeen_1966}%
  \BibitemOpen
  \bibfield  {author} {\bibinfo {author} {\bibfnamefont {J.~M.}\ \bibnamefont {Bardeen}}, \bibinfo {author} {\bibfnamefont {K.~S.}\ \bibnamefont {Thorne}},\ and\ \bibinfo {author} {\bibfnamefont {D.~W.}\ \bibnamefont {Meltzer}},\ }\bibfield  {title} {\bibinfo {title} {A catalogue of methods for studying the normal modes of radial pulsation of general-relativistic stellar models},\ }\href {https://doi.org/10.1086/148791} {\bibfield  {journal} {\bibinfo  {journal} {The Astrophysical Journal}\ }\textbf {\bibinfo {volume} {145}},\ \bibinfo {pages} {505} (\bibinfo {year} {1966})}\BibitemShut {NoStop}%
\bibitem [{\citenamefont {Sorkin}(1982)}]{Sorkin1982}%
  \BibitemOpen
  \bibfield  {author} {\bibinfo {author} {\bibfnamefont {R.~D.}\ \bibnamefont {Sorkin}},\ }\bibfield  {title} {\bibinfo {title} {A stability criterion for many parameter equilibrium families},\ }\href {https://doi.org/10.1086/160034} {\bibfield  {journal} {\bibinfo  {journal} {Astrophys. J.}\ }\textbf {\bibinfo {volume} {257}},\ \bibinfo {pages} {847} (\bibinfo {year} {1982})}\BibitemShut {NoStop}%
\bibitem [{\citenamefont {Friedman}\ \emph {et~al.}(1988)\citenamefont {Friedman}, \citenamefont {Ipser},\ and\ \citenamefont {Sorkin}}]{Friedman1988}%
  \BibitemOpen
  \bibfield  {author} {\bibinfo {author} {\bibfnamefont {J.~L.}\ \bibnamefont {Friedman}}, \bibinfo {author} {\bibfnamefont {J.~R.}\ \bibnamefont {Ipser}},\ and\ \bibinfo {author} {\bibfnamefont {R.~D.}\ \bibnamefont {Sorkin}},\ }\bibfield  {title} {\bibinfo {title} {Turning-point method for axisymmetric stability of rotating relativistic stars},\ }\href {https://doi.org/10.1086/166043} {\bibfield  {journal} {\bibinfo  {journal} {Astrophys. J.}\ }\textbf {\bibinfo {volume} {325}},\ \bibinfo {pages} {722} (\bibinfo {year} {1988})}\BibitemShut {NoStop}%
\bibitem [{\citenamefont {Henriques}\ \emph {et~al.}(1990)\citenamefont {Henriques}, \citenamefont {Liddle},\ and\ \citenamefont {Moorhouse}}]{Henriques1990}%
  \BibitemOpen
  \bibfield  {author} {\bibinfo {author} {\bibfnamefont {A.~B.}\ \bibnamefont {Henriques}}, \bibinfo {author} {\bibfnamefont {A.~R.}\ \bibnamefont {Liddle}},\ and\ \bibinfo {author} {\bibfnamefont {R.~G.}\ \bibnamefont {Moorhouse}},\ }\bibfield  {title} {\bibinfo {title} {Stability of boson-fermion stars},\ }\href {https://doi.org/10.1016/0370-2693(90)90789-9} {\bibfield  {journal} {\bibinfo  {journal} {Phys. Lett. B}\ }\textbf {\bibinfo {volume} {251}},\ \bibinfo {pages} {511} (\bibinfo {year} {1990})}\BibitemShut {NoStop}%
\bibitem [{\citenamefont {Leung}\ \emph {et~al.}(2012)\citenamefont {Leung}, \citenamefont {Chu},\ and\ \citenamefont {Lin}}]{Leung2012}%
  \BibitemOpen
  \bibfield  {author} {\bibinfo {author} {\bibfnamefont {S.-C.}\ \bibnamefont {Leung}}, \bibinfo {author} {\bibfnamefont {M.-C.}\ \bibnamefont {Chu}},\ and\ \bibinfo {author} {\bibfnamefont {L.-M.}\ \bibnamefont {Lin}},\ }\bibfield  {title} {\bibinfo {title} {Equilibrium structure and radial oscillations of dark matter admixed neutron stars},\ }\href {https://doi.org/10.1103/PhysRevD.85.103528} {\bibfield  {journal} {\bibinfo  {journal} {Phys. Rev. D}\ }\textbf {\bibinfo {volume} {85}},\ \bibinfo {pages} {103528} (\bibinfo {year} {2012})}\BibitemShut {NoStop}%
\bibitem [{\citenamefont {Kain}(2021)}]{Kain2021}%
  \BibitemOpen
  \bibfield  {author} {\bibinfo {author} {\bibfnamefont {B.}~\bibnamefont {Kain}},\ }\bibfield  {title} {\bibinfo {title} {Dark matter admixed neutron stars},\ }\href {https://doi.org/10.1103/PhysRevD.103.043009} {\bibfield  {journal} {\bibinfo  {journal} {Phys. Rev. D}\ }\textbf {\bibinfo {volume} {103}},\ \bibinfo {pages} {043009} (\bibinfo {year} {2021})}\BibitemShut {NoStop}%
\bibitem [{\citenamefont {Hippert}\ \emph {et~al.}(2023)\citenamefont {Hippert}, \citenamefont {Dillingham}, \citenamefont {Tan} \emph {et~al.}}]{Hippert2023}%
  \BibitemOpen
  \bibfield  {author} {\bibinfo {author} {\bibfnamefont {M.}~\bibnamefont {Hippert}}, \bibinfo {author} {\bibfnamefont {E.}~\bibnamefont {Dillingham}}, \bibinfo {author} {\bibfnamefont {H.}~\bibnamefont {Tan}}, \emph {et~al.},\ }\bibfield  {title} {\bibinfo {title} {Dark matter or regular matter in neutron stars? how to tell the difference from the coalescence of compact objects},\ }\href {https://doi.org/10.1103/PhysRevD.107.115028} {\bibfield  {journal} {\bibinfo  {journal} {Phys. Rev. D}\ }\textbf {\bibinfo {volume} {107}},\ \bibinfo {pages} {115028} (\bibinfo {year} {2023})}\BibitemShut {NoStop}%
\bibitem [{\citenamefont {Chen}\ \emph {et~al.}(2025)\citenamefont {Chen}, \citenamefont {Zhou}, \citenamefont {Feng},\ and\ \citenamefont {Zhang}}]{Chen2025}%
  \BibitemOpen
  \bibfield  {author} {\bibinfo {author} {\bibfnamefont {T.-S.}\ \bibnamefont {Chen}}, \bibinfo {author} {\bibfnamefont {X.-D.}\ \bibnamefont {Zhou}}, \bibinfo {author} {\bibfnamefont {H.}~\bibnamefont {Feng}},\ and\ \bibinfo {author} {\bibfnamefont {K.}~\bibnamefont {Zhang}},\ }\bibfield  {title} {\bibinfo {title} {Equivalence of radial stability criteria for multifluid stars},\ }\bibfield  {journal} {\bibinfo  {journal} {arXiv e-prints}\ }\href {https://doi.org/10.48550/arXiv.2512.01640} {10.48550/arXiv.2512.01640} (\bibinfo {year} {2025}),\ \Eprint {https://arxiv.org/abs/2512.01640} {arXiv:2512.01640} \BibitemShut {NoStop}%
\bibitem [{\citenamefont {Gleason}\ \emph {et~al.}(2022)\citenamefont {Gleason}, \citenamefont {Brown},\ and\ \citenamefont {Kain}}]{Gleason2022}%
  \BibitemOpen
  \bibfield  {author} {\bibinfo {author} {\bibfnamefont {T.}~\bibnamefont {Gleason}}, \bibinfo {author} {\bibfnamefont {B.}~\bibnamefont {Brown}},\ and\ \bibinfo {author} {\bibfnamefont {B.}~\bibnamefont {Kain}},\ }\bibfield  {title} {\bibinfo {title} {Dynamical evolution of dark matter admixed neutron stars},\ }\href {https://doi.org/10.1103/PhysRevD.105.023010} {\bibfield  {journal} {\bibinfo  {journal} {Phys. Rev. D}\ }\textbf {\bibinfo {volume} {105}},\ \bibinfo {pages} {023010} (\bibinfo {year} {2022})}\BibitemShut {NoStop}%
\bibitem [{\citenamefont {Gondek}\ \emph {et~al.}(1997)\citenamefont {Gondek}, \citenamefont {Haensel},\ and\ \citenamefont {Zdunik}}]{Gondek1997}%
  \BibitemOpen
  \bibfield  {author} {\bibinfo {author} {\bibfnamefont {D.}~\bibnamefont {Gondek}}, \bibinfo {author} {\bibfnamefont {P.}~\bibnamefont {Haensel}},\ and\ \bibinfo {author} {\bibfnamefont {J.~L.}\ \bibnamefont {Zdunik}},\ }\href {https://arxiv.org/abs/astro-ph/9705157} {\bibinfo {title} {Radial pulsations and stability of protoneutron stars}} (\bibinfo {year} {1997}),\ \Eprint {https://arxiv.org/abs/astro-ph/9705157} {arXiv:astro-ph/9705157 [astro-ph]} \BibitemShut {NoStop}%
\bibitem [{\citenamefont {Kokkotas}\ and\ \citenamefont {Ruoff}(2001)}]{Kokkotas2001}%
  \BibitemOpen
  \bibfield  {author} {\bibinfo {author} {\bibfnamefont {K.~D.}\ \bibnamefont {Kokkotas}}\ and\ \bibinfo {author} {\bibfnamefont {J.}~\bibnamefont {Ruoff}},\ }\bibfield  {title} {\bibinfo {title} {Radial oscillations of relativistic stars},\ }\href {https://doi.org/10.1051/0004-6361:20000216} {\bibfield  {journal} {\bibinfo  {journal} {Astronomy \& Astrophysics}\ }\textbf {\bibinfo {volume} {366}},\ \bibinfo {pages} {565–572} (\bibinfo {year} {2001})}\BibitemShut {NoStop}%
\bibitem [{\citenamefont {Sagun}\ \emph {et~al.}(2020)\citenamefont {Sagun}, \citenamefont {Panotopoulos},\ and\ \citenamefont {Lopes}}]{Sagun2020}%
  \BibitemOpen
  \bibfield  {author} {\bibinfo {author} {\bibfnamefont {V.}~\bibnamefont {Sagun}}, \bibinfo {author} {\bibfnamefont {G.}~\bibnamefont {Panotopoulos}},\ and\ \bibinfo {author} {\bibfnamefont {I.}~\bibnamefont {Lopes}},\ }\bibfield  {title} {\bibinfo {title} {Asteroseismology: Radial oscillations of neutron stars with realistic equation of state},\ }\bibfield  {journal} {\bibinfo  {journal} {Physical Review D}\ }\textbf {\bibinfo {volume} {101}},\ \href {https://doi.org/10.1103/physrevd.101.063025} {10.1103/physrevd.101.063025} (\bibinfo {year} {2020})\BibitemShut {NoStop}%
\bibitem [{\citenamefont {Sun}\ \emph {et~al.}(2021)\citenamefont {Sun}, \citenamefont {Zheng}, \citenamefont {Chen}, \citenamefont {Burgio},\ and\ \citenamefont {Schulze}}]{Sun2021}%
  \BibitemOpen
  \bibfield  {author} {\bibinfo {author} {\bibfnamefont {T.-T.}\ \bibnamefont {Sun}}, \bibinfo {author} {\bibfnamefont {Z.-Y.}\ \bibnamefont {Zheng}}, \bibinfo {author} {\bibfnamefont {H.}~\bibnamefont {Chen}}, \bibinfo {author} {\bibfnamefont {G.~F.}\ \bibnamefont {Burgio}},\ and\ \bibinfo {author} {\bibfnamefont {H.-J.}\ \bibnamefont {Schulze}},\ }\bibfield  {title} {\bibinfo {title} {Equation of state and radial oscillations of neutron stars},\ }\bibfield  {journal} {\bibinfo  {journal} {Physical Review D}\ }\textbf {\bibinfo {volume} {103}},\ \href {https://doi.org/10.1103/physrevd.103.103003} {10.1103/physrevd.103.103003} (\bibinfo {year} {2021})\BibitemShut {NoStop}%
\bibitem [{\citenamefont {Sen}\ \emph {et~al.}(2022)\citenamefont {Sen}, \citenamefont {Kumar}, \citenamefont {Kunjipurayi}, \citenamefont {Routaray}, \citenamefont {Zhao},\ and\ \citenamefont {Kumar}}]{Sen2022}%
  \BibitemOpen
  \bibfield  {author} {\bibinfo {author} {\bibfnamefont {S.}~\bibnamefont {Sen}}, \bibinfo {author} {\bibfnamefont {S.}~\bibnamefont {Kumar}}, \bibinfo {author} {\bibfnamefont {A.}~\bibnamefont {Kunjipurayi}}, \bibinfo {author} {\bibfnamefont {P.}~\bibnamefont {Routaray}}, \bibinfo {author} {\bibfnamefont {T.}~\bibnamefont {Zhao}},\ and\ \bibinfo {author} {\bibfnamefont {B.}~\bibnamefont {Kumar}},\ }\href {https://arxiv.org/abs/2205.02076} {\bibinfo {title} {Radial oscillations in neutron stars from unified hadronic and quarkyonic equation of states}} (\bibinfo {year} {2022}),\ \Eprint {https://arxiv.org/abs/2205.02076} {arXiv:2205.02076 [nucl-th]} \BibitemShut {NoStop}%
\bibitem [{\citenamefont {Routaray}\ \emph {et~al.}(2023)\citenamefont {Routaray}, \citenamefont {Das}, \citenamefont {Sen}, \citenamefont {Kumar}, \citenamefont {Panotopoulos},\ and\ \citenamefont {Zhao}}]{Routaray2023}%
  \BibitemOpen
  \bibfield  {author} {\bibinfo {author} {\bibfnamefont {P.}~\bibnamefont {Routaray}}, \bibinfo {author} {\bibfnamefont {H.}~\bibnamefont {Das}}, \bibinfo {author} {\bibfnamefont {S.}~\bibnamefont {Sen}}, \bibinfo {author} {\bibfnamefont {B.}~\bibnamefont {Kumar}}, \bibinfo {author} {\bibfnamefont {G.}~\bibnamefont {Panotopoulos}},\ and\ \bibinfo {author} {\bibfnamefont {T.}~\bibnamefont {Zhao}},\ }\bibfield  {title} {\bibinfo {title} {Radial oscillations of dark matter admixed neutron stars},\ }\bibfield  {journal} {\bibinfo  {journal} {Physical Review D}\ }\textbf {\bibinfo {volume} {107}},\ \href {https://doi.org/10.1103/physrevd.107.103039} {10.1103/physrevd.107.103039} (\bibinfo {year} {2023})\BibitemShut {NoStop}%
\bibitem [{\citenamefont {Li}\ \emph {et~al.}(2024)\citenamefont {Li}, \citenamefont {Gao}, \citenamefont {Shao},\ and\ \citenamefont {Xu}}]{Li2024}%
  \BibitemOpen
  \bibfield  {author} {\bibinfo {author} {\bibfnamefont {H.-B.}\ \bibnamefont {Li}}, \bibinfo {author} {\bibfnamefont {Y.}~\bibnamefont {Gao}}, \bibinfo {author} {\bibfnamefont {L.}~\bibnamefont {Shao}},\ and\ \bibinfo {author} {\bibfnamefont {R.-X.}\ \bibnamefont {Xu}},\ }\bibfield  {title} {\bibinfo {title} {Asteroseismology of compact stars},\ }\bibfield  {journal} {\bibinfo  {journal} {Universe}\ }\textbf {\bibinfo {volume} {10}},\ \href {https://doi.org/10.3390/universe10040157} {10.3390/universe10040157} (\bibinfo {year} {2024})\BibitemShut {NoStop}%
\bibitem [{\citenamefont {Misner}\ \emph {et~al.}(1973)\citenamefont {Misner}, \citenamefont {Thorne},\ and\ \citenamefont {Wheeler}}]{Misner1973}%
  \BibitemOpen
  \bibfield  {author} {\bibinfo {author} {\bibfnamefont {C.~W.}\ \bibnamefont {Misner}}, \bibinfo {author} {\bibfnamefont {K.~S.}\ \bibnamefont {Thorne}},\ and\ \bibinfo {author} {\bibfnamefont {J.~A.}\ \bibnamefont {Wheeler}},\ }\href@noop {} {\emph {\bibinfo {title} {{Gravitation}}}}\ (\bibinfo  {publisher} {W. H. Freeman},\ \bibinfo {address} {San Francisco},\ \bibinfo {year} {1973})\BibitemShut {NoStop}%
\bibitem [{\citenamefont {Chanmugam}(1977)}]{Chanmugam_1977}%
  \BibitemOpen
  \bibfield  {author} {\bibinfo {author} {\bibfnamefont {G.}~\bibnamefont {Chanmugam}},\ }\bibfield  {title} {\bibinfo {title} {Radial oscillations of zero-temperature white dwarfs and neutron stars below nuclear densities},\ }\href {https://doi.org/10.1086/155627} {\bibfield  {journal} {\bibinfo  {journal} {The Astrophysical Journal}\ }\textbf {\bibinfo {volume} {217}},\ \bibinfo {pages} {799} (\bibinfo {year} {1977})}\BibitemShut {NoStop}%
\bibitem [{\citenamefont {Thorne}\ and\ \citenamefont {Campolattaro}(1967)}]{Thorne1967}%
  \BibitemOpen
  \bibfield  {author} {\bibinfo {author} {\bibfnamefont {K.~S.}\ \bibnamefont {Thorne}}\ and\ \bibinfo {author} {\bibfnamefont {A.}~\bibnamefont {Campolattaro}},\ }\bibfield  {title} {\bibinfo {title} {Non-radial pulsation of general-relativistic stellar models. i. analytic analysis for l >= 2},\ }\href {https://doi.org/10.1086/149288} {\bibfield  {journal} {\bibinfo  {journal} {The Astrophysical Journal}\ }\textbf {\bibinfo {volume} {149}},\ \bibinfo {pages} {591} (\bibinfo {year} {1967})}\BibitemShut {NoStop}%
\bibitem [{\citenamefont {Lindblom}\ and\ \citenamefont {Detweiler}(1983)}]{Lindblom1983}%
  \BibitemOpen
  \bibfield  {author} {\bibinfo {author} {\bibfnamefont {L.}~\bibnamefont {Lindblom}}\ and\ \bibinfo {author} {\bibfnamefont {S.~L.}\ \bibnamefont {Detweiler}},\ }\bibfield  {title} {\bibinfo {title} {The quadrupole oscillations of neutron stars},\ }\href {https://doi.org/10.1086/190884} {\bibfield  {journal} {\bibinfo  {journal} {The Astrophysical Journal Supplement Series}\ }\textbf {\bibinfo {volume} {53}},\ \bibinfo {pages} {73} (\bibinfo {year} {1983})}\BibitemShut {NoStop}%
\bibitem [{\citenamefont {Detweiler}\ and\ \citenamefont {Lindblom}(1985)}]{Detweiler1985}%
  \BibitemOpen
  \bibfield  {author} {\bibinfo {author} {\bibfnamefont {S.~L.}\ \bibnamefont {Detweiler}}\ and\ \bibinfo {author} {\bibfnamefont {L.}~\bibnamefont {Lindblom}},\ }\bibfield  {title} {\bibinfo {title} {On the nonradial pulsations of general relativistic stellar models},\ }\href {https://doi.org/10.1086/163127} {\bibfield  {journal} {\bibinfo  {journal} {The Astrophysical Journal}\ }\textbf {\bibinfo {volume} {292}},\ \bibinfo {pages} {12} (\bibinfo {year} {1985})}\BibitemShut {NoStop}%
\bibitem [{\citenamefont {Kokkotas}\ and\ \citenamefont {Schutz}(1992)}]{Kokkotas1992}%
  \BibitemOpen
  \bibfield  {author} {\bibinfo {author} {\bibfnamefont {K.~D.}\ \bibnamefont {Kokkotas}}\ and\ \bibinfo {author} {\bibfnamefont {B.~F.}\ \bibnamefont {Schutz}},\ }\bibfield  {title} {\bibinfo {title} {W-modes: A new family of normal modes of pulsating relativistic stars},\ }\href {https://doi.org/10.1093/mnras/255.1.119} {\bibfield  {journal} {\bibinfo  {journal} {Monthly Notices of the Royal Astronomical Society}\ }\textbf {\bibinfo {volume} {255}},\ \bibinfo {pages} {119} (\bibinfo {year} {1992})}\BibitemShut {NoStop}%
\bibitem [{\citenamefont {Andersson}\ and\ \citenamefont {Kokkotas}(1998)}]{Andersson1998}%
  \BibitemOpen
  \bibfield  {author} {\bibinfo {author} {\bibfnamefont {N.}~\bibnamefont {Andersson}}\ and\ \bibinfo {author} {\bibfnamefont {K.~D.}\ \bibnamefont {Kokkotas}},\ }\bibfield  {title} {\bibinfo {title} {Towards gravitational wave asteroseismology},\ }\href {https://doi.org/10.1046/j.1365-8711.1998.01840.x} {\bibfield  {journal} {\bibinfo  {journal} {Monthly Notices of the Royal Astronomical Society}\ }\textbf {\bibinfo {volume} {299}},\ \bibinfo {pages} {1059} (\bibinfo {year} {1998})},\ \Eprint {https://arxiv.org/abs/gr-qc/9711088} {arXiv:gr-qc/9711088 [gr-qc]} \BibitemShut {NoStop}%
\bibitem [{\citenamefont {Benhar}\ \emph {et~al.}(2004)\citenamefont {Benhar}, \citenamefont {Ferrari},\ and\ \citenamefont {Gualtieri}}]{Benhar2004}%
  \BibitemOpen
  \bibfield  {author} {\bibinfo {author} {\bibfnamefont {O.}~\bibnamefont {Benhar}}, \bibinfo {author} {\bibfnamefont {V.}~\bibnamefont {Ferrari}},\ and\ \bibinfo {author} {\bibfnamefont {L.}~\bibnamefont {Gualtieri}},\ }\bibfield  {title} {\bibinfo {title} {Gravitational wave asteroseismology reexamined},\ }\href {https://doi.org/10.1103/PhysRevD.70.124015} {\bibfield  {journal} {\bibinfo  {journal} {Physical Review D}\ }\textbf {\bibinfo {volume} {70}},\ \bibinfo {pages} {124015} (\bibinfo {year} {2004})},\ \Eprint {https://arxiv.org/abs/astro-ph/0407529} {arXiv:astro-ph/0407529 [astro-ph]} \BibitemShut {NoStop}%
\bibitem [{\citenamefont {Roy}\ \emph {et~al.}(2024)\citenamefont {Roy}, \citenamefont {Malik}, \citenamefont {Bhattacharya},\ and\ \citenamefont {Banik}}]{Roy2024}%
  \BibitemOpen
  \bibfield  {author} {\bibinfo {author} {\bibfnamefont {D.~G.}\ \bibnamefont {Roy}}, \bibinfo {author} {\bibfnamefont {T.}~\bibnamefont {Malik}}, \bibinfo {author} {\bibfnamefont {S.}~\bibnamefont {Bhattacharya}},\ and\ \bibinfo {author} {\bibfnamefont {S.}~\bibnamefont {Banik}},\ }\href {https://arxiv.org/abs/2312.02061} {\bibinfo {title} {Analysis of neutron star $f-$mode oscillations in general relativity with spectral representation of nuclear equations of state}} (\bibinfo {year} {2024}),\ \Eprint {https://arxiv.org/abs/2312.02061} {arXiv:2312.02061 [astro-ph.HE]} \BibitemShut {NoStop}%
\bibitem [{\citenamefont {Kumar}\ \emph {et~al.}(2024)\citenamefont {Kumar}, \citenamefont {Thakur},\ and\ \citenamefont {Sinha}}]{Kumar_A_2024}%
  \BibitemOpen
  \bibfield  {author} {\bibinfo {author} {\bibfnamefont {A.}~\bibnamefont {Kumar}}, \bibinfo {author} {\bibfnamefont {P.}~\bibnamefont {Thakur}},\ and\ \bibinfo {author} {\bibfnamefont {M.}~\bibnamefont {Sinha}},\ }\bibfield  {title} {\bibinfo {title} {Non-radial oscillations in newly born compact star considering effects of phase transition},\ }\href {https://doi.org/10.1093/mnras/stae834} {\bibfield  {journal} {\bibinfo  {journal} {Monthly Notices of the Royal Astronomical Society}\ }\textbf {\bibinfo {volume} {530}},\ \bibinfo {pages} {501–513} (\bibinfo {year} {2024})}\BibitemShut {NoStop}%
\bibitem [{\citenamefont {Roy}\ and\ \citenamefont {Banik}(2025)}]{Roy2025}%
  \BibitemOpen
  \bibfield  {author} {\bibinfo {author} {\bibfnamefont {D.~G.}\ \bibnamefont {Roy}}\ and\ \bibinfo {author} {\bibfnamefont {S.}~\bibnamefont {Banik}},\ }\href {https://arxiv.org/abs/2509.15376} {\bibinfo {title} {Signatures of $k^-$ condensation on neutron star structure and $f-$mode frequencies}} (\bibinfo {year} {2025}),\ \Eprint {https://arxiv.org/abs/2509.15376} {arXiv:2509.15376 [nucl-th]} \BibitemShut {NoStop}%
\bibitem [{\citenamefont {Guha}\ \emph {et~al.}(2025)\citenamefont {Guha}, \citenamefont {Sen},\ and\ \citenamefont {Hyun}}]{Guha2025}%
  \BibitemOpen
  \bibfield  {author} {\bibinfo {author} {\bibfnamefont {A.}~\bibnamefont {Guha}}, \bibinfo {author} {\bibfnamefont {D.}~\bibnamefont {Sen}},\ and\ \bibinfo {author} {\bibfnamefont {C.~H.}\ \bibnamefont {Hyun}},\ }\bibfield  {title} {\bibinfo {title} {Non-radial oscillations of hadronic neutron stars, quark stars, and hybrid stars: calculation of f, p, and g mode frequencies},\ }\bibfield  {journal} {\bibinfo  {journal} {The European Physical Journal C}\ }\textbf {\bibinfo {volume} {85}},\ \href {https://doi.org/10.1140/epjc/s10052-025-14183-0} {10.1140/epjc/s10052-025-14183-0} (\bibinfo {year} {2025})\BibitemShut {NoStop}%
\bibitem [{\citenamefont {Jyothilakshmi}\ \emph {et~al.}(2025)\citenamefont {Jyothilakshmi}, \citenamefont {Naik}, \citenamefont {Sen}, \citenamefont {Guha},\ and\ \citenamefont {Sreekanth}}]{Jyothilakshmi2025}%
  \BibitemOpen
  \bibfield  {author} {\bibinfo {author} {\bibfnamefont {O.~P.}\ \bibnamefont {Jyothilakshmi}}, \bibinfo {author} {\bibfnamefont {L.~J.}\ \bibnamefont {Naik}}, \bibinfo {author} {\bibfnamefont {D.}~\bibnamefont {Sen}}, \bibinfo {author} {\bibfnamefont {A.}~\bibnamefont {Guha}},\ and\ \bibinfo {author} {\bibfnamefont {V.}~\bibnamefont {Sreekanth}},\ }\bibfield  {title} {\bibinfo {title} {Effects of dark boson mediated feeble interaction between dark matter (dm) and quark matter on f-mode oscillation of dm admixed quark stars},\ }\bibfield  {journal} {\bibinfo  {journal} {The European Physical Journal C}\ }\textbf {\bibinfo {volume} {85}},\ \href {https://doi.org/10.1140/epjc/s10052-025-14109-w} {10.1140/epjc/s10052-025-14109-w} (\bibinfo {year} {2025})\BibitemShut {NoStop}%
\bibitem [{\citenamefont {Zheng}\ \emph {et~al.}(2023)\citenamefont {Zheng}, \citenamefont {Sun}, \citenamefont {Chen}, \citenamefont {Wei}, \citenamefont {Burgio},\ and\ \citenamefont {Schulze}}]{Zheng2023}%
  \BibitemOpen
  \bibfield  {author} {\bibinfo {author} {\bibfnamefont {Z.-Y.}\ \bibnamefont {Zheng}}, \bibinfo {author} {\bibfnamefont {T.-T.}\ \bibnamefont {Sun}}, \bibinfo {author} {\bibfnamefont {H.}~\bibnamefont {Chen}}, \bibinfo {author} {\bibfnamefont {J.-B.}\ \bibnamefont {Wei}}, \bibinfo {author} {\bibfnamefont {G.}~\bibnamefont {Burgio}},\ and\ \bibinfo {author} {\bibfnamefont {H.-J.}\ \bibnamefont {Schulze}},\ }\bibfield  {title} {\bibinfo {title} {Nonradial oscillations and gravitational wave emission of hybrid neutron stars},\ }\bibfield  {journal} {\bibinfo  {journal} {Physical Review D}\ }\textbf {\bibinfo {volume} {107}},\ \href {https://doi.org/10.1103/physrevd.107.103048} {10.1103/physrevd.107.103048} (\bibinfo {year} {2023})\BibitemShut {NoStop}%
\bibitem [{\citenamefont {Gao}\ \emph {et~al.}(2025)\citenamefont {Gao}, \citenamefont {Kuan}, \citenamefont {Xia}, \citenamefont {Silva},\ and\ \citenamefont {Shibata}}]{Gao2025}%
  \BibitemOpen
  \bibfield  {author} {\bibinfo {author} {\bibfnamefont {Y.}~\bibnamefont {Gao}}, \bibinfo {author} {\bibfnamefont {H.-J.}\ \bibnamefont {Kuan}}, \bibinfo {author} {\bibfnamefont {C.-J.}\ \bibnamefont {Xia}}, \bibinfo {author} {\bibfnamefont {H.~O.}\ \bibnamefont {Silva}},\ and\ \bibinfo {author} {\bibfnamefont {M.}~\bibnamefont {Shibata}},\ }\bibfield  {title} {\bibinfo {title} {Nonradial oscillations of stratified neutron stars with solid crusts: Mode characterization and tidal resonances in coalescing binaries},\ }\bibfield  {journal} {\bibinfo  {journal} {Physical Review D}\ }\textbf {\bibinfo {volume} {112}},\ \href {https://doi.org/10.1103/nbk7-8kts} {10.1103/nbk7-8kts} (\bibinfo {year} {2025})\BibitemShut {NoStop}%
\bibitem [{\citenamefont {Sotani}\ and\ \citenamefont {Kumar}(2025)}]{Sotani2025}%
  \BibitemOpen
  \bibfield  {author} {\bibinfo {author} {\bibfnamefont {H.}~\bibnamefont {Sotani}}\ and\ \bibinfo {author} {\bibfnamefont {A.}~\bibnamefont {Kumar}},\ }\bibfield  {title} {\bibinfo {title} {Emergence of new oscillation modes in dark matter admixed neutron stars},\ }\bibfield  {journal} {\bibinfo  {journal} {Physical Review D}\ }\textbf {\bibinfo {volume} {111}},\ \href {https://doi.org/10.1103/kcl2-qgxh} {10.1103/kcl2-qgxh} (\bibinfo {year} {2025})\BibitemShut {NoStop}%
\bibitem [{\citenamefont {Thakur}\ \emph {et~al.}(2024)\citenamefont {Thakur}, \citenamefont {Kumar}, \citenamefont {Thapa}, \citenamefont {Parmar},\ and\ \citenamefont {Sinha}}]{Thakur2024}%
  \BibitemOpen
  \bibfield  {author} {\bibinfo {author} {\bibfnamefont {P.}~\bibnamefont {Thakur}}, \bibinfo {author} {\bibfnamefont {A.}~\bibnamefont {Kumar}}, \bibinfo {author} {\bibfnamefont {V.~B.}\ \bibnamefont {Thapa}}, \bibinfo {author} {\bibfnamefont {V.}~\bibnamefont {Parmar}},\ and\ \bibinfo {author} {\bibfnamefont {M.}~\bibnamefont {Sinha}},\ }\bibfield  {title} {\bibinfo {title} {{Exploring non-radial oscillation modes in dark matter admixed neutron stars}},\ }\href {https://doi.org/10.1088/1475-7516/2024/12/042} {\bibfield  {journal} {\bibinfo  {journal} {JCAP}\ }\textbf {\bibinfo {volume} {12}},\ \bibinfo {pages} {042}},\ \Eprint {https://arxiv.org/abs/2406.07470} {arXiv:2406.07470 [astro-ph.HE]} \BibitemShut {NoStop}%
\bibitem [{\citenamefont {Kumar}\ \emph {et~al.}(2026)\citenamefont {Kumar}, \citenamefont {Caballero}, \citenamefont {Sotani},\ and\ \citenamefont {Yunes}}]{Kumar2026}%
  \BibitemOpen
  \bibfield  {author} {\bibinfo {author} {\bibfnamefont {A.}~\bibnamefont {Kumar}}, \bibinfo {author} {\bibfnamefont {D.~A.}\ \bibnamefont {Caballero}}, \bibinfo {author} {\bibfnamefont {H.}~\bibnamefont {Sotani}},\ and\ \bibinfo {author} {\bibfnamefont {N.}~\bibnamefont {Yunes}},\ }\bibfield  {title} {\bibinfo {title} {{Nonradial pulsations of gravitationally coupled two-fluid neutron stars in general relativity}},\ }\href {https://doi.org/10.1103/642h-xhjf} {\bibfield  {journal} {\bibinfo  {journal} {Phys. Rev. D}\ }\textbf {\bibinfo {volume} {114}},\ \bibinfo {pages} {043051} (\bibinfo {year} {2026})},\ \Eprint {https://arxiv.org/abs/2605.03305} {arXiv:2605.03305 [gr-qc]} \BibitemShut {NoStop}%
\bibitem [{\citenamefont {Zheng}\ \emph {et~al.}(2026)\citenamefont {Zheng}, \citenamefont {Sun}, \citenamefont {Chen}, \citenamefont {Zheng}, \citenamefont {Wei}, \citenamefont {Burgio},\ and\ \citenamefont {Schulze}}]{Zheng2026}%
  \BibitemOpen
  \bibfield  {author} {\bibinfo {author} {\bibfnamefont {Z.-Y.}\ \bibnamefont {Zheng}}, \bibinfo {author} {\bibfnamefont {T.-T.}\ \bibnamefont {Sun}}, \bibinfo {author} {\bibfnamefont {H.}~\bibnamefont {Chen}}, \bibinfo {author} {\bibfnamefont {X.-P.}\ \bibnamefont {Zheng}}, \bibinfo {author} {\bibfnamefont {J.-B.}\ \bibnamefont {Wei}}, \bibinfo {author} {\bibfnamefont {G.~F.}\ \bibnamefont {Burgio}},\ and\ \bibinfo {author} {\bibfnamefont {H.~J.}\ \bibnamefont {Schulze}},\ }\href {https://arxiv.org/abs/2607.12661} {\bibinfo {title} {Two-fluid $f$-mode oscillations of dark-matter-admixed neutron stars}} (\bibinfo {year} {2026}),\ \Eprint {https://arxiv.org/abs/2607.12661} {arXiv:2607.12661 [gr-qc]} \BibitemShut {NoStop}%
\bibitem [{\citenamefont {Caballero}\ \emph {et~al.}(2024)\citenamefont {Caballero}, \citenamefont {Ripley},\ and\ \citenamefont {Yunes}}]{Caballero2024}%
  \BibitemOpen
  \bibfield  {author} {\bibinfo {author} {\bibfnamefont {D.~A.}\ \bibnamefont {Caballero}}, \bibinfo {author} {\bibfnamefont {J.}~\bibnamefont {Ripley}},\ and\ \bibinfo {author} {\bibfnamefont {N.}~\bibnamefont {Yunes}},\ }\bibfield  {title} {\bibinfo {title} {Radial mode stability of two-fluid neutron stars},\ }\bibfield  {journal} {\bibinfo  {journal} {Physical Review D}\ }\textbf {\bibinfo {volume} {110}},\ \href {https://doi.org/10.1103/physrevd.110.103038} {10.1103/physrevd.110.103038} (\bibinfo {year} {2024})\BibitemShut {NoStop}%
\bibitem [{\citenamefont {Kumar}\ and\ \citenamefont {Sotani}(2025)}]{Kumar_A_2025}%
  \BibitemOpen
  \bibfield  {author} {\bibinfo {author} {\bibfnamefont {A.}~\bibnamefont {Kumar}}\ and\ \bibinfo {author} {\bibfnamefont {H.}~\bibnamefont {Sotani}},\ }\bibfield  {title} {\bibinfo {title} {{Stability analysis of two-fluid neutron stars featuring twin star and ultradense configurations}},\ }\href {https://doi.org/10.1103/jksq-q6ty} {\bibfield  {journal} {\bibinfo  {journal} {Phys. Rev. D}\ }\textbf {\bibinfo {volume} {112}},\ \bibinfo {pages} {063030} (\bibinfo {year} {2025})},\ \Eprint {https://arxiv.org/abs/2509.03862} {arXiv:2509.03862 [astro-ph.HE]} \BibitemShut {NoStop}%
\bibitem [{\citenamefont {Saha}\ and\ \citenamefont {Mallick}(2026)}]{CompanionPRL}%
  \BibitemOpen
  \bibfield  {author} {\bibinfo {author} {\bibfnamefont {A.~K.}\ \bibnamefont {Saha}}\ and\ \bibinfo {author} {\bibfnamefont {R.}~\bibnamefont {Mallick}},\ }\href@noop {} {\bibinfo {title} {Infalling dark matter collapses stable neutron stars below their maximum mass}} (\bibinfo {year} {2026}),\ \bibinfo {note} {companion Letter}\BibitemShut {NoStop}%
\bibitem [{\citenamefont {O’Connor}\ and\ \citenamefont {Ott}(2010)}]{O_Connor_2010}%
  \BibitemOpen
  \bibfield  {author} {\bibinfo {author} {\bibfnamefont {E.}~\bibnamefont {O’Connor}}\ and\ \bibinfo {author} {\bibfnamefont {C.~D.}\ \bibnamefont {Ott}},\ }\bibfield  {title} {\bibinfo {title} {A new open-source code for spherically symmetric stellar collapse to neutron stars and black holes},\ }\href {https://doi.org/10.1088/0264-9381/27/11/114103} {\bibfield  {journal} {\bibinfo  {journal} {Classical and Quantum Gravity}\ }\textbf {\bibinfo {volume} {27}},\ \bibinfo {pages} {114103} (\bibinfo {year} {2010})}\BibitemShut {NoStop}%
\bibitem [{\citenamefont {O’Connor}(2015)}]{O_Connor_2015}%
  \BibitemOpen
  \bibfield  {author} {\bibinfo {author} {\bibfnamefont {E.}~\bibnamefont {O’Connor}},\ }\bibfield  {title} {\bibinfo {title} {An open-source neutrino radiation hydrodynamics code for core-collapse supernovae},\ }\href {https://doi.org/10.1088/0067-0049/219/2/24} {\bibfield  {journal} {\bibinfo  {journal} {The Astrophysical Journal Supplement Series}\ }\textbf {\bibinfo {volume} {219}},\ \bibinfo {pages} {24} (\bibinfo {year} {2015})}\BibitemShut {NoStop}%
\bibitem [{\citenamefont {Comer}\ \emph {et~al.}(1999)\citenamefont {Comer}, \citenamefont {Langlois},\ and\ \citenamefont {Lin}}]{Comer1999}%
  \BibitemOpen
  \bibfield  {author} {\bibinfo {author} {\bibfnamefont {G.~L.}\ \bibnamefont {Comer}}, \bibinfo {author} {\bibfnamefont {D.}~\bibnamefont {Langlois}},\ and\ \bibinfo {author} {\bibfnamefont {L.-M.}\ \bibnamefont {Lin}},\ }\bibfield  {title} {\bibinfo {title} {Quasinormal modes of general relativistic superfluid neutron stars},\ }\href {https://doi.org/10.1103/PhysRevD.60.104025} {\bibfield  {journal} {\bibinfo  {journal} {Phys. Rev. D}\ }\textbf {\bibinfo {volume} {60}},\ \bibinfo {pages} {104025} (\bibinfo {year} {1999})}\BibitemShut {NoStop}%
\bibitem [{\citenamefont {Khunt}\ and\ \citenamefont {Singha}(2026)}]{KhuntSingha2026}%
  \BibitemOpen
  \bibfield  {author} {\bibinfo {author} {\bibfnamefont {A.~C.}\ \bibnamefont {Khunt}}\ and\ \bibinfo {author} {\bibfnamefont {C.}~\bibnamefont {Singha}},\ }\href {https://doi.org/10.48550/arXiv.2612.00907} {\bibinfo {title} {Radial stability and oscillation spectrum of dark-matter admixed neutron stars in energy-momentum squared gravity}} (\bibinfo {year} {2026}),\ \Eprint {https://arxiv.org/abs/2612.00907} {arXiv:2612.00907} \BibitemShut {NoStop}%
\bibitem [{\citenamefont {Jim\'enez}\ \emph {et~al.}(2026{\natexlab{a}})\citenamefont {Jim\'enez}, \citenamefont {Mamani-Ramirez},\ and\ \citenamefont {Gondek-Rosi\'nska}}]{JimenezMamani2026}%
  \BibitemOpen
  \bibfield  {author} {\bibinfo {author} {\bibfnamefont {J.~C.}\ \bibnamefont {Jim\'enez}}, \bibinfo {author} {\bibfnamefont {R.}~\bibnamefont {Mamani-Ramirez}},\ and\ \bibinfo {author} {\bibfnamefont {D.}~\bibnamefont {Gondek-Rosi\'nska}},\ }\href {https://doi.org/10.48550/arXiv.2612.10507} {\bibinfo {title} {Radial oscillations and stability of two-fluid compact stars: novel first-order equations, frozen compositions, and avoided crossings}} (\bibinfo {year} {2026}{\natexlab{a}}),\ \Eprint {https://arxiv.org/abs/2612.10507} {arXiv:2612.10507} \BibitemShut {NoStop}%
\bibitem [{\citenamefont {Jim\'enez}\ \emph {et~al.}(2026{\natexlab{b}})\citenamefont {Jim\'enez}, \citenamefont {Pastor},\ and\ \citenamefont {Tolos}}]{JimenezPastorTolos2026}%
  \BibitemOpen
  \bibfield  {author} {\bibinfo {author} {\bibfnamefont {J.~C.}\ \bibnamefont {Jim\'enez}}, \bibinfo {author} {\bibfnamefont {O.}~\bibnamefont {Pastor}},\ and\ \bibinfo {author} {\bibfnamefont {L.}~\bibnamefont {Tolos}},\ }\href {https://doi.org/10.48550/arXiv.2610.41082} {\bibinfo {title} {Two-fluid radial stability of dark-matter-admixed compact objects: dark compact planets, dark white dwarfs, dark neutron stars, and dark oysters}} (\bibinfo {year} {2026}{\natexlab{b}}),\ \Eprint {https://arxiv.org/abs/2610.41082} {arXiv:2610.41082} \BibitemShut {NoStop}%
\bibitem [{\citenamefont {Font}\ \emph {et~al.}(2002)\citenamefont {Font}, \citenamefont {Goodale}, \citenamefont {Iyer}, \citenamefont {Miller}, \citenamefont {Rezzolla}, \citenamefont {Seidel}, \citenamefont {Stergioulas}, \citenamefont {Suen},\ and\ \citenamefont {Tobias}}]{Font2002}%
  \BibitemOpen
  \bibfield  {author} {\bibinfo {author} {\bibfnamefont {J.~A.}\ \bibnamefont {Font}}, \bibinfo {author} {\bibfnamefont {T.}~\bibnamefont {Goodale}}, \bibinfo {author} {\bibfnamefont {S.}~\bibnamefont {Iyer}}, \bibinfo {author} {\bibfnamefont {M.}~\bibnamefont {Miller}}, \bibinfo {author} {\bibfnamefont {L.}~\bibnamefont {Rezzolla}}, \bibinfo {author} {\bibfnamefont {E.}~\bibnamefont {Seidel}}, \bibinfo {author} {\bibfnamefont {N.}~\bibnamefont {Stergioulas}}, \bibinfo {author} {\bibfnamefont {W.-M.}\ \bibnamefont {Suen}},\ and\ \bibinfo {author} {\bibfnamefont {M.}~\bibnamefont {Tobias}},\ }\bibfield  {title} {\bibinfo {title} {Three-dimensional numerical general relativistic hydrodynamics. ii. long-term dynamics of single relativistic stars},\ }\bibfield  {journal} {\bibinfo  {journal} {Physical Review D}\ }\textbf {\bibinfo {volume} {65}},\ \href {https://doi.org/10.1103/physrevd.65.084024} {10.1103/physrevd.65.084024} (\bibinfo {year} {2002})\BibitemShut {NoStop}%
\bibitem [{\citenamefont {Musolino}\ \emph {et~al.}(2026)\citenamefont {Musolino}, \citenamefont {Ecker}, \citenamefont {Topolski}, \citenamefont {Cassing}, \citenamefont {Miler}, \citenamefont {Ng}, \citenamefont {Pierre}, \citenamefont {Most},\ and\ \citenamefont {Rezzolla}}]{Musolino2026}%
  \BibitemOpen
  \bibfield  {author} {\bibinfo {author} {\bibfnamefont {C.}~\bibnamefont {Musolino}}, \bibinfo {author} {\bibfnamefont {C.}~\bibnamefont {Ecker}}, \bibinfo {author} {\bibfnamefont {K.}~\bibnamefont {Topolski}}, \bibinfo {author} {\bibfnamefont {M.}~\bibnamefont {Cassing}}, \bibinfo {author} {\bibfnamefont {K.}~\bibnamefont {Miler}}, \bibinfo {author} {\bibfnamefont {H.~H.-Y.}\ \bibnamefont {Ng}}, \bibinfo {author} {\bibfnamefont {K.}~\bibnamefont {Pierre}}, \bibinfo {author} {\bibfnamefont {E.~R.}\ \bibnamefont {Most}},\ and\ \bibinfo {author} {\bibfnamefont {L.}~\bibnamefont {Rezzolla}},\ }\href {https://arxiv.org/abs/2607.09854} {\bibinfo {title} {Grace: An open-source framework for gpu-accelerated numerical relativity}} (\bibinfo {year} {2026}),\ \Eprint {https://arxiv.org/abs/2607.09854} {arXiv:2607.09854 [gr-qc]} \BibitemShut {NoStop}%
\end{thebibliography}%

\appendix
\section{Derivation of the two-fluid hydrodynamic equations}\label{app:hydrodynamics}

\subsection{Spacetime metric}

We consider a spherically symmetric, dynamical spacetime in
Schwarzschild-like (areal) coordinates $x^\mu=(t,r,\theta,\phi)$ with the metric
\begin{equation}
  g_{\mu\nu}=\mathrm{diag}\!\left(-\alpha^{2},\;X^{2},\;r^{2},\;r^{2}\sin^{2}\theta\right),
  \label{eq:metric}
\end{equation}
i.e.\ $ds^{2}=-\alpha^{2}dt^{2}+X^{2}dr^{2}+r^{2}d\Omega^{2}$, where
$\alpha=\alpha(t,r)$ is the lapse function and $X=X(t,r)$ is the radial metric
function. In what follows, a dot denotes $\partial_t$ and a prime denotes
$\partial_r$.

\subsection{Stress--energy tensor and Einstein equations}

Each fluid $i\in\{\mathrm{HM},\mathrm{DM}\}$ (hadronic and dark matter) is
modelled as a perfect fluid,
\begin{equation}
  T^{(i)}_{\mu\nu}=\rho_i h_i\,u^{(i)}_\mu u^{(i)}_\nu + P_i\,g_{\mu\nu},
  \qquad h_i = 1+\epsilon_i+\frac{P_i}{\rho_i},
  \label{eq:Tperfect}
\end{equation}
where $\rho_i$ is the rest-mass density, $\epsilon_i$ the specific internal
energy, $P_i$ the pressure and $h_i$ the specific enthalpy. For purely radial
motion with the fluid velocity $v_i$ measured by the Eulerian observer,
\begin{equation}
\begin{aligned}
u^\mu_{(i)}
&=\left(\frac{W_i}{\alpha},
\frac{W_i v_i}{X},0,0\right),\\
u^{(i)}_\mu
&=\left(-\alpha W_i,
XW_i v_i,0,0\right),\\
W_i&=\frac{1}{\sqrt{1-v_i^2}}.
\end{aligned}
\label{eq:four_velocity}
\end{equation}
We define the conserved densities of each fluid,
\begin{equation}
\begin{aligned}
D_i &= X\rho_i W_i,\\
S_i &= \rho_i h_i W_i^2 v_i,\\
\tau_i &= \rho_i h_i W_i^2-P_i-D_i,\\
E_i &\equiv \tau_i+D_i\\
&= \rho_i h_i W_i^2-P_i.
\end{aligned}
\label{eq:conserved_densities}
\end{equation}
(the factor $X$ in $D_i$ follows from the continuity equation, Eq.~\eqref{eq:cont}, and matches the definition in the main text) so that $E_i$ is the energy density, $S_i$ the radial momentum density, and
$\rho_i h_i W_i^2 v_i^2 = S_i v_i$. The non-zero components of the stress--energy
tensor of fluid $i$ are then
\begin{equation}
\boxed{
\begin{aligned}
  T^{(i)}_{tt} &= \alpha^{2}E_i, \\[4pt]
  T^{(i)}_{tr} &= -\alpha X\,S_i, \\[4pt]
  T^{(i)}_{rr} &= X^{2}\left(S_i v_i+P_i\right), \\[4pt]
  T^{(i)}_{\theta\theta} &= r^{2}P_i, \\[4pt]
  T^{(i)}_{\phi\phi} &= r^{2}\sin^{2}\theta\,P_i .
\end{aligned}}
\label{eq:Tcomp}
\end{equation}

The two fluids interact only gravitationally, so the total stress--energy tensor
is the sum of the two and the Einstein field equations read
\begin{equation}
  \boxed{G_{\mu\nu}=8\pi\left(T^{\mathrm{HM}}_{\mu\nu}+T^{\mathrm{DM}}_{\mu\nu}\right)}.
  \label{eq:EFE}
\end{equation}
Writing the totals
$E=\sum_i E_i$, $S=\sum_i S_i$, $(Sv)=\sum_i S_i v_i$ and $P=\sum_i P_i$,
the five non-zero components of Eq.~\eqref{eq:EFE}, with $G_{\mu\nu}$ from the
previous subsection, are
\begin{equation}
\boxed{
\begin{aligned}
(tt):\quad & \frac{1}{r^{2}}\left(1-\frac{1}{X^{2}}
+\frac{2rX'}{X^{3}}\right)=8\pi E,\\[4pt]
(tr):\quad & \frac{2\dot X}{rX}=-8\pi\,\alpha X\,S,\\[4pt]
(rr):\quad & \frac{2\alpha'}{r\alpha}
+\frac{1-X^{2}}{r^{2}}
=8\pi X^{2}\left[(Sv)+P\right],\\[4pt]
(\theta\theta):\quad
& \frac{\alpha''}{\alpha X^{2}}
-\frac{\alpha'X'}{\alpha X^{3}}\\
&\quad
-\frac{\ddot X}{\alpha^{2}X}
+\frac{\dot X\dot\alpha}{\alpha^{3}X}
+\frac{\alpha'}{r\alpha X^{2}}
-\frac{X'}{rX^{3}}
=8\pi P,\\[4pt]
(\phi\phi):\quad
& \text{identical to }(\theta\theta).
\end{aligned}
}
\label{eq:EFEcomp}
\end{equation}

The $(tt)$ and $(tr)$ equations are the Hamiltonian and momentum constraints,
and the $(rr)$ equation determines the lapse. The $(\theta\theta)$ equation
follows from the others together with the conservation laws
$\nabla_\mu T^{\mu\nu}_{(i)}=0$, which hold for each fluid separately because
the two fluids couple only through the metric.

\subsection{Metric function $X$ and its derivatives}

The $(tt)$ constraint is linear in the energy density, so it integrates to a
cumulative mass function for each fluid,
\begin{equation}
\begin{aligned}
m_i(t,r) &= \int_0^r 4\pi r'^{2}E_i\,dr',\\
m &= m_{\mathrm{HM}}+m_{\mathrm{DM}},\\
\frac{\partial m}{\partial r}
&=4\pi r^{2}(E_{\mathrm{HM}}+E_{\mathrm{DM}}).
\end{aligned}
\label{eq:mdef}
\end{equation}
and the metric function $X$ is expressed through the total enclosed mass,
\begin{equation}
  \boxed{X=\left(1-\frac{2\left(m_{\mathrm{HM}}+m_{\mathrm{DM}}\right)}{r}\right)^{-1/2}}.
  \label{eq:Xdef}
\end{equation}

\paragraph{Radial derivative.}
Differentiating $X^{-2}=1-2m/r$ with respect to $r$ gives
$-2X^{-3}X'=-2m'/r+2m/r^{2}$, so that
\begin{equation}
\boxed{
\begin{aligned}
\frac{\partial X}{\partial r}
&= X^{3}\left(
\frac{1}{r}\frac{\partial m}{\partial r}
-\frac{m}{r^{2}}
\right)\\[4pt]
&= X^{3}\left[
4\pi r(E_{\mathrm{HM}}+E_{\mathrm{DM}})
\right.\\
&\qquad\left.
-\frac{m_{\mathrm{HM}}+m_{\mathrm{DM}}}{r^{2}}
\right].
\end{aligned}
}
\label{eq:dXdr}
\end{equation}

\paragraph{Time derivative.}
The $(tr)$ component of the Einstein equations,
$G_{tr}=8\pi\left(T^{\mathrm{HM}}_{tr}+T^{\mathrm{DM}}_{tr}\right)$ with
$T^{(i)}_{tr}=-\alpha X S_i$ and $G_{tr}=2\dot X/(rX)$, gives
\begin{equation}
  \boxed{\frac{\partial X}{\partial t}
        =-4\pi r\,\alpha\,X^{2}\left(S_{\mathrm{HM}}+S_{\mathrm{DM}}\right)}.
  \label{eq:dXdt}
\end{equation}
Since $\dot X=X^{3}\dot m/r$ from Eq.~\eqref{eq:Xdef}, this is equivalent to
the evolution equation of the total enclosed mass,
\begin{equation}
  \boxed{\frac{\partial m}{\partial t}
        =-\frac{4\pi r^{2}\alpha}{X}\left(S_{\mathrm{HM}}+S_{\mathrm{DM}}\right)},
  \label{eq:dmdt}
\end{equation}
so the mass $m$ inside a radius $r$ changes only through the total radial
momentum flux $S_{\mathrm{HM}}+S_{\mathrm{DM}}$ across it.

\subsection{The mass function}

The $(tt)$ component of the Einstein equations, $G_{tt}=8\pi\left(T^{\mathrm{HM}}_{tt}+T^{\mathrm{DM}}_{tt}\right)$,
with $T^{(i)}_{tt}=\alpha^{2}E_i$ from Eq.~\eqref{eq:Tcomp}, reads
\begin{equation}
  \frac{\alpha^{2}}{r^{2}}\left(1-\frac{1}{X^{2}}+\frac{2rX'}{X^{3}}\right)
  = 8\pi\alpha^{2}\left(E_{\mathrm{HM}}+E_{\mathrm{DM}}\right).
  \label{eq:Gtt}
\end{equation}
Since
\begin{equation}
  \frac{\partial}{\partial r}\left[r\left(1-\frac{1}{X^{2}}\right)\right]
  =1-\frac{1}{X^{2}}+\frac{2rX'}{X^{3}},
\end{equation}
the left-hand side is a total derivative, and the lapse drops out of the equation:
\begin{equation}
  \frac{1}{r^{2}}\frac{\partial}{\partial r}\left[r\left(1-\frac{1}{X^{2}}\right)\right]
  = 8\pi\left(E_{\mathrm{HM}}+E_{\mathrm{DM}}\right).
\end{equation}
We define the total gravitational mass function $m(t,r)$ by
\begin{equation}
  1-\frac{1}{X^{2}}\equiv\frac{2m}{r}
  \quad\Longleftrightarrow\quad
  \boxed{X=\left(1-\frac{2m}{r}\right)^{-1/2}},
  \label{eq:Xm}
\end{equation}
so that Eq.~\eqref{eq:Gtt} becomes $G_{tt}=2\alpha^{2}m'/r^{2}$ and
\begin{equation}
  \boxed{\frac{\partial m}{\partial r}
        =4\pi r^{2}\left(E_{\mathrm{HM}}+E_{\mathrm{DM}}\right)},
  \label{eq:dmdr}
\end{equation}
which integrates, with the regularity condition $m(t,0)=0$ at the centre, to
\begin{equation}
  m(t,r)=\int_0^{r}4\pi r'^{2}\left(E_{\mathrm{HM}}+E_{\mathrm{DM}}\right)dr'.
\end{equation}
Equation~\eqref{eq:Xm} is therefore exactly
$X=\left(1-2\left(m_{\mathrm{HM}}+m_{\mathrm{DM}}\right)/r\right)^{-1/2}$
with $m=m_{\mathrm{HM}}+m_{\mathrm{DM}}$; only the total mass enters the metric,
and no separate mass function is attached to each fluid.

\subsection{Lapse equation}

The $(rr)$ component of the Einstein equations,
$G_{rr}=8\pi\left(T^{\mathrm{HM}}_{rr}+T^{\mathrm{DM}}_{rr}\right)$, with
$T^{(i)}_{rr}=X^{2}\left(S_iv_i+P_i\right)$ from Eq.~\eqref{eq:Tcomp}, reads
\begin{equation}
  \frac{2\alpha'}{r\alpha}+\frac{1-X^{2}}{r^{2}}
  =8\pi X^{2}\left[(Sv)_{\mathrm{tot}}+P_{\mathrm{tot}}\right],
  \label{eq:Grr}
\end{equation}
where
$(Sv)_{\mathrm{tot}}=S_{\mathrm{HM}}v_{\mathrm{HM}}+S_{\mathrm{DM}}v_{\mathrm{DM}}$
and $P_{\mathrm{tot}}=P_{\mathrm{HM}}+P_{\mathrm{DM}}$. Eq.~\eqref{eq:Xm} gives
$X^{2}-1=2mX^{2}/r$, hence $(1-X^{2})/r^{2}=-2mX^{2}/r^{3}$, and
Eq.~\eqref{eq:Grr} can be solved for the logarithmic derivative of the lapse,
\begin{equation}
  \boxed{\frac{1}{\alpha}\frac{\partial\alpha}{\partial r}
        =X^{2}\left[\frac{m}{r^{2}}
          +4\pi r\left((Sv)_{\mathrm{tot}}+P_{\mathrm{tot}}\right)\right]}.
  \label{eq:dalpha}
\end{equation}
Writing the lapse as $\alpha=e^{\phi}$, so that
$\alpha'/\alpha=\partial_r\phi$, the metric potential obeys
\begin{equation}
  \boxed{\frac{\partial\phi}{\partial r}
        =X^{2}\left[\frac{m}{r^{2}}
          +4\pi r\left(S_{\mathrm{HM}}v_{\mathrm{HM}}+S_{\mathrm{DM}}v_{\mathrm{DM}}
          +P_{\mathrm{HM}}+P_{\mathrm{DM}}\right)\right]},
  \label{eq:dphidr}
\end{equation}                  
with $m=m_{\mathrm{HM}}+m_{\mathrm{DM}}$ the total mass function of
Eq.~\eqref{eq:Xm}. This is integrated outward from the centre and fixed by
matching to the exterior Schwarzschild solution at the surface of the
outer fluid, where
$\alpha^{2}=1-2m(r)/r$.

\subsection{Continuity equation}

Each fluid $i\in\{\mathrm{HM},\mathrm{DM}\}$ has its own conserved rest-mass
current, $J^{\mu}_{(i)}=\rho_i\,u^{\mu}_{(i)}$, and since the two fluids are not
converted into each other, baryon number is conserved separately for each,
\begin{equation}
  \nabla_\mu J^{\mu}_{(i)}
  =\frac{1}{\sqrt{-g}}\,\partial_\mu\!\left(\sqrt{-g}\,\rho_i u^{\mu}_{(i)}\right)=0,
  \qquad i=\mathrm{HM},\,\mathrm{DM}.
  \label{eq:cont0}
\end{equation}
For the metric~\eqref{eq:metric}, $\sqrt{-g}=\alpha X r^{2}\sin\theta$, and with
$u^{t}_{(i)}=W_i/\alpha$ and $u^{r}_{(i)}=W_iv_i/X$,
\begin{equation}
  \partial_t\!\left(\alpha X r^{2}\,\rho_i\,\frac{W_i}{\alpha}\right)
  +\partial_r\!\left(\alpha X r^{2}\,\rho_i\,\frac{W_iv_i}{X}\right)=0 .
\end{equation}
Dividing by $r^{2}$ (which is time independent) gives
\begin{equation}
  \partial_t\!\left(X\rho_iW_i\right)
  +\frac{1}{r^{2}}\,\partial_r\!\left(\frac{\alpha r^{2}}{X}\,X\rho_iW_iv_i\right)=0 .
  \label{eq:cont1}
\end{equation}
Introducing the conserved rest-mass density of each fluid,
\begin{equation}
  D_i\equiv X\rho_iW_i ,
  \label{eq:Ddef}
\end{equation}
the continuity equation takes the conservation-law form
\begin{equation}
  \boxed{\partial_t D_i+\frac{1}{r^{2}}\,\partial_r\!\left(\frac{\alpha r^{2}}{X}\,D_iv_i\right)=0,
  \qquad i=\mathrm{HM},\,\mathrm{DM}}.
  \label{eq:cont}
\end{equation}
There is no source term: the equation has the same form for both fluids and
couples to the other fluid only through the metric functions $\alpha$ and $X$.

\subsection{Momentum and energy equations}

For each fluid, the stress--energy conservation law
$\nabla_\mu T^{\mu\nu}_{(i)}=0$ holds separately, since the fluids
couple only through the metric:
\begin{equation}
\begin{aligned}
\nabla_\mu T^{\mu\nu}_{(i)}
&=\frac{1}{\sqrt{-g}}\,
\partial_\mu\!\left(\sqrt{-g}\,T^{\mu\nu}_{(i)}\right)\\
&\quad+\Gamma^{\nu}{}_{\mu\lambda}
T^{\mu\lambda}_{(i)}=0.
\end{aligned}
\end{equation}

With $\sqrt{-g}=\alpha Xr^2\sin\theta$ and Eq.~\eqref{eq:Tcomp},
the contravariant components are
\begin{equation}
\begin{aligned}
T^{tt} &= \frac{E_i}{\alpha^2},\\
T^{tr} &= \frac{S_i}{\alpha X},\\
T^{rr} &= \frac{S_iv_i+P_i}{X^2},\\
T^{\theta\theta} &= \frac{P_i}{r^2},\\
T^{\phi\phi} &= \frac{P_i}{r^2\sin^2\theta}.
\end{aligned}
\end{equation}

\subsubsection{Momentum conservation ($\nu=r$)}

Using
$\Gamma^r{}_{tt},\Gamma^r{}_{tr},\Gamma^r{}_{rr},
\Gamma^r{}_{\theta\theta},\Gamma^r{}_{\phi\phi}$
of the metric~\eqref{eq:metric}, we obtain
\begin{equation}
\begin{aligned}
\partial_t(r^2S_i)
&+\partial_r\!\left[
\frac{\alpha r^2}{X}(S_iv_i+P_i)
\right]\\
&+r^2\left[
\frac{\alpha'E_i}{X}
+\frac{2\dot X S_i}{X}\right.\\
&\qquad\left.
+\frac{\alpha X'}{X^2}(S_iv_i+P_i)
-\frac{2\alpha P_i}{rX}
\right]=0.
\end{aligned}
\end{equation}

The $X'$ terms combine into a single derivative acting only
on $\alpha r^2(S_iv_i+P_i)$, giving
\begin{equation}
\boxed{
\begin{aligned}
\partial_t S_i
&+\frac{1}{Xr^2}\,
\partial_r\!\Big[
\alpha r^2(S_iv_i+P_i)
\Big]\\
&=\frac{1}{X}\left[
\frac{2\alpha P_i}{r}
-\alpha'E_i-2\dot X S_i
\right],
\qquad i=\mathrm{HM,DM}.
\end{aligned}
}
\label{eq:momentum_conservation}
\end{equation}

where $E_i=\tau_i+D_i$. Eliminating $\dot X$ with Eq.~\eqref{eq:dXdt},
\begin{equation}
\dot X=-4\pi r\alpha X^2
(S_{\rm HM}+S_{\rm DM}),
\end{equation}
the last term becomes
\begin{equation}\label{eq:mom_source_term}
8\pi r\alpha X S_i(S_{\rm HM}+S_{\rm DM}),
\end{equation}
and $\alpha'$ is given by Eq.~\eqref{eq:dalpha},
\begin{equation}
\frac{\alpha'}{\alpha}
=X^2\left[
\frac{m}{r^2}
+4\pi r\left((Sv)_{\rm tot}+P_{\rm tot}\right)
\right].
\end{equation}

\subsubsection{Energy conservation ($\nu=t$)}

Using
$\Gamma^t{}_{tt},\Gamma^t{}_{tr},\Gamma^t{}_{rr}$
of the metric~\eqref{eq:metric}, the $\dot\alpha$ terms cancel identically, and
\begin{equation}
\begin{aligned}
\partial_t(XE_i)
&+\frac{1}{r^2}
\partial_r\!\left(\alpha r^2S_i\right)\\
&+\alpha'S_i+\dot X(S_iv_i+P_i)=0.
\end{aligned}
\end{equation}

Subtracting the rest-mass equation,
\begin{equation}
\partial_tD_i
+\frac{1}{r^2}
\partial_r\!\left(
\frac{\alpha r^2D_iv_i}{X}
\right)=0,
\end{equation}
with $D_i=X\rho_iW_i$ (Eq.~\eqref{eq:Ddef}), and using
$\tau_i=E_i-D_i$ gives
\begin{equation}
\boxed{
\begin{aligned}
\partial_t\tau_i
&+\frac{1}{r^2}\,
\partial_r\!\left[
\frac{\alpha r^2}{X}(S_i-D_iv_i)
\right]\\
&=-\frac{1}{X}\left[
\alpha'S_i+\dot X(E_i+S_iv_i+P_i)
\right] -\frac{\alpha X'}{X^2}S_i.
\end{aligned}
}
\label{eq:energy_conservation}
\end{equation}

Likewise, the momentum equation in the same flux form reads
\begin{equation}
\begin{aligned}
\partial_tS_i
&+\frac{1}{r^2}\,
\partial_r\!\left[
\frac{\alpha r^2}{X}(S_iv_i+P_i)
\right]\\
&=\frac{1}{X}\left[
\frac{2\alpha P_i}{r}
-\alpha'E_i-2\dot XS_i
\right]\\
&\quad-\frac{\alpha X'}{X^2}(S_iv_i+P_i).
\end{aligned}
\end{equation}

Inserting $\alpha'$, $X'$ and $\dot X$ from the Einstein
equations gives the sources $S^{(S)}_i$ and
$S^{(\tau)}_i$ of Eq.~\eqref{eq:hydro}.

\section{Exchanged equations of state}\label{app:swap}
The main text takes the dominant fluid to be the stiffer one: the HM has $\Gamma=2$ and the DM $\Gamma=1.795$ (Table~\ref{tab:eos}). To test whether the results depend on this choice, we exchange the two equations of state. The fluid that makes up most of the star, still called HM here, now has $\Gamma=1.795$, and the DM core has $\Gamma=2$ and $K=4\times10^{8}\,{\rm m}^{2}$ (Table~\ref{tab:swapeos}). Only the perturbative part of the analysis is repeated: the stability boundary through the critical curve (Sec.~\ref{sec:boundary}), the two families of modes (Sec.~\ref{sec:families}) and the successive turning points (Sec.~\ref{sec:later}). The code tests and the nonlinear evolutions of Secs.~\ref{sec:tests} and \ref{sec:onset} are not repeated.

\begin{table}[tb]
\caption{Polytropic parameters with the equations of state exchanged, in the format of Table~\ref{tab:eos}. The $K$ of the dominant fluid is reduced from $8.0\times10^{7}$ to $5.0\times10^{6}$ (see text).}
\label{tab:swapeos}
\begin{tabular}{lccc}
\toprule
Fluid & $\Gamma$ & $K$ [m$^{2(\Gamma-1)}$] & $K$ [$G=c=M_\odot=1$] \\
\midrule
Dominant fluid (HM) & 1.795 & $5.0\times10^{6}$ & 45.7 \\
Core fluid (DM) & 2.000 & $4.0\times10^{8}$ & 183.5 \\
\bottomrule
\end{tabular}
\end{table}

\emph{Choice of $K$.} Exchanging only the tables and keeping $K=8\times10^{7}$ for the dominant fluid gives stars that are not neutron stars: the $0.66\%$ DM reference configuration has $M=12.7\,M_\odot$ and $R_{\rm HM}=118$~km, and the sequence at $20\%$ DM has a maximum mass of $8.1\,M_\odot$ at a radius above $100$~km, because a fluid with $\Gamma=1.795$ and this $K$ has a much larger pressure at neutron-star densities than the $\Gamma=2$ fluid. We therefore lower $K$ to $5\times10^{6}\,{\rm m}^{1.59}$ (Table~\ref{tab:swapeos}), the value at which the single-fluid star reaches a maximum gravitational mass of $2.265\,M_\odot$ (baryonic mass $2.414\,M_\odot$) at $\rho_c=1.143\times10^{-3}\,M_\odot^{-2}$ and $R=19.8$~km, to be compared with $2.2176\,M_\odot$, $2.4361\,M_\odot$ and $1.735\times10^{-3}\,M_\odot^{-2}$ in Sec.~\ref{sec:equil}. This is the only parameter adjusted; it was chosen to give stars of the same size and mass as in the main text and not to improve any result below. We have tried no other pair $(\Gamma,K)$, so the statements of this appendix concern this exchange only.

\emph{Stars.} The reference star has the same DM mass fraction as in Sec.~\ref{sec:families}, $0.66\%$, and the same position relative to the first turning point, $\rho_{c,\rm HM}=0.871\,\rho_{c,\rm HM}^{\rm TP1}$. This gives $\rho_{c,\rm HM}=1.059\times10^{-3}$ and $\rho_{c,\rm DM}=1.670\times10^{-4}\,M_\odot^{-2}$, $M=2.234\,M_\odot$, $R_{\rm HM}=20.28$~km, $R_{\rm DM}=5.59$~km and $N_{\rm DM}=0.0150\,M_\odot$. The sequence of Sec.~\ref{sec:later} is again the one of fixed $N_{\rm DM}=0.0151\,M_\odot$. Its three turning points, the extrema of $N_{\rm HM}$, lie at $\rho_{c,\rm HM}=1.216\times10^{-3}$, $3.137\times10^{-2}$ and $0.2250\,M_\odot^{-2}$ (TP1 to TP3; a maximum, a minimum and a maximum of $N_{\rm HM}$).

\emph{Critical curve.} Table~\ref{tab:ccswap} is the analogue of Table~\ref{tab:cc}. The HM central densities at $\omega_0^2=0$ and at $J=0$ agree to $1.7\times10^{-5}$ at most, as in the main text ($2.7\times10^{-5}$), and the rows at $9.94\%$ and $19.79\%$ DM are the onsets of the $10\%$ and $20\%$ fixed-$N_{\rm DM}$ sequences. The ratio of the DM to the HM displacement in the zero-frequency mode agrees with the null-vector ratio of the Jacobian to $1.3\times10^{-3}$ at most, with the largest differences at the smallest DM fractions; this is less tight than the $2\times10^{-4}$ of the main text. The values themselves differ from those of Table~\ref{tab:cc}. The ratios are $0.82$ to $0.84$ instead of $1.07$ to $1.21$, the DM share of the zero-frequency mode reaches only $0.078$ at $20\%$ DM instead of $0.39$, and $\rho_{c,\rm HM}(\omega_0^2=0)$ increases with the DM fraction, from $1.179\times10^{-3}$ to $1.504\times10^{-3}\,M_\odot^{-2}$, instead of decreasing.

\begin{table*}
\caption{Critical curve with the equations of state exchanged, in the format of Table~\ref{tab:cc}. $\Delta$ is the relative difference between the HM central densities at $J=0$ and at $\omega_0^2=0$; the zero-mode ratio is the ratio of DM to HM displacement; the null-vector ratio is the prediction from the Jacobian; DM is the DM gravitational-mass fraction. The last two rows are the onsets of the $10\%$ and $20\%$ fixed-$N$ sequences.}
\label{tab:ccswap}
\small\setlength{\tabcolsep}{4pt}\begin{tabular}{ccccccc}
\toprule
$\rho_{c,\rm DM}$ [$10^{-5}M_\odot^{-2}$] & $\rho_{c,\rm HM}(\omega_0^2=0)$ [$10^{-3}M_\odot^{-2}$] & $\Delta$ & null-vector ratio & zero-mode ratio & $E_{\rm DM}/E$ & DM [\%] \\
\midrule
3.4168 & 1.17887 & $+2.8\times10^{-6}$ & 0.8263 & 0.8253 & 0.0000 & 0.01 \\
4.7509 & 1.18022 & $+4.2\times10^{-6}$ & 0.8252 & 0.8245 & 0.0000 & 0.02 \\
6.6059 & 1.18279 & $+2.1\times10^{-6}$ & 0.8237 & 0.8234 & 0.0000 & 0.05 \\
9.1852 & 1.18763 & $+5.4\times10^{-6}$ & 0.8222 & 0.8222 & 0.0000 & 0.12 \\
12.7717 & 1.19656 & $+4.4\times10^{-6}$ & 0.8210 & 0.8208 & 0.0001 & 0.27 \\
17.7585 & 1.21253 & $+1.2\times10^{-5}$ & 0.8192 & 0.8194 & 0.0003 & 0.59 \\
24.6924 & 1.23982 & $+3.9\times10^{-6}$ & 0.8187 & 0.8187 & 0.0009 & 1.24 \\
34.3337 & 1.28353 & $+1.7\times10^{-5}$ & 0.8191 & 0.8192 & 0.0027 & 2.56 \\
47.7396 & 1.34735 & $+7.8\times10^{-6}$ & 0.8219 & 0.8219 & 0.0080 & 5.10 \\
66.2385 & 1.42741 & $+1.3\times10^{-5}$ & 0.8272 & 0.8272 & 0.0239 & 9.94 \\
92.5333 & 1.50369 & $+7.8\times10^{-6}$ & 0.8351 & 0.8350 & 0.0783 & 19.79 \\
\bottomrule
\end{tabular}
\end{table*}

\emph{Two families of modes.} The spectrum of the reference star again alternates between HM-dominated modes ($E_{\rm DM}/E\le0.07$) and DM-dominated modes ($E_{\rm DM}/E\ge0.93$) (Table~\ref{tab:famswap}, Fig.~\ref{fig:swap}a). The DM oscillating inside a rigid HM reproduces the three DM-dominated modes to better than $0.8\%$, and the HM oscillating with a rigid DM reproduces the seven HM-dominated modes to better than $1.5\%$. The HM fundamental moves from $0.381$ to $0.386$~kHz when the DM is held rigid, a smaller change ($1.3\%$) than the $5\%$ of the main text; the DM core is also smaller here. In HM$_{0,0}$ the two displacements again coincide inside the DM core, and in the DM-dominated mode at $3.516$~kHz the DM moves about seven times more than the HM (Fig.~\ref{fig:swap}b). Removing all coupling coefficients lowers the DM fundamental from $3.516$ to $2.416$~kHz, so about $53\%$ of its $\omega^2$ comes from the HM, compared with $90\%$ in the main text. The node rule of Sec.~\ref{sec:families} holds: the number of HM nodes of a DM-dominated mode equals the number of HM-family frequencies below it, two for the mode at $3.516$~kHz, four at $5.986$~kHz and six at $8.343$~kHz, so these modes are labelled DM$_{0,2}$, DM$_{1,4}$ and DM$_{2,6}$. At fixed $\rho_{c,\rm HM}=7.62\times10^{-4}\,M_\odot^{-2}$ we raise $\rho_{c,\rm DM}$ from $5.2\times10^{-5}$ to $4.6\times10^{-4}\,M_\odot^{-2}$ (DM mass fraction $0.073$ to $14.5\%$, Fig.~\ref{fig:swap}d). The HM-dominated frequencies are nearly constant, and the two lowest DM-dominated modes fall from $3.22$ to $2.88$~kHz and from $5.42$ to $5.07$~kHz, a much weaker decrease than in Fig.~\ref{fig:families}(d); no mode becomes unstable in this range.

\begin{table}
\caption{Lowest radial modes of the reference star with the equations of state exchanged [kHz], in the format of Table~\ref{tab:families}. The reference star has $\rho_{c,\rm HM}=1.059\times10^{-3}$, $\rho_{c,\rm DM}=1.670\times10^{-4}\,M_\odot^{-2}$ ($M=2.234\,M_\odot$, $0.66\%$ DM, $R_{\rm HM}=20.28$~km, $R_{\rm DM}=5.59$~km).}
\label{tab:famswap}
\begin{tabular}{lcccc}
\toprule
Mode & full & DM in rigid HM & HM, rigid DM & DM, no coupling \\
\midrule
HM$_{0,0}$ & 0.381 & -- & 0.386 & -- \\
HM$_{1,0}$ & 2.463 & -- & 2.466 & -- \\
DM$_{0,2}$ & 3.516 & 3.541 & -- & 2.416 \\
HM$_{2,0}$ & 3.772 & -- & 3.755 & -- \\
HM$_{3,0}$ & 4.965 & -- & 4.962 & -- \\
DM$_{1,4}$ & 5.986 & 5.990 & -- & 5.402 \\
HM$_{4,1}$ & 6.135 & -- & 6.132 & -- \\
HM$_{5,1}$ & 7.283 & -- & 7.281 & -- \\
DM$_{2,6}$ & 8.343 & 8.344 & -- & 7.932 \\
HM$_{6,2}$ & 8.420 & -- & 8.419 & -- \\
\bottomrule
\end{tabular}
\end{table}

\begin{table}
\caption{Unstable radial modes along the fixed-$N_{\rm DM}$ sequence of the exchanged-EOS reference star ($N_{\rm DM}=0.0151\,M_\odot$), searched down to $f=-25$~kHz, in the format of Table~\ref{tab:count}; $|f|$ of each mode with $\omega^2<0$.}
\label{tab:countswap}
\begin{tabular}{cccl}
\toprule
$\rho_{c,\rm HM}$ [$M_\odot^{-2}$] & $N_{\rm HM}$ [$M_\odot$] & $n_{\rm unstable}$ & $|f|$ [kHz] \\
\midrule
$9.14\times10^{-4}$ & 2.3447 & 0 & -- \\
$1.18\times10^{-3}$ (before TP1) & 2.3714 & 0 & -- \\
$1.25\times10^{-3}$ (after TP1) & 2.3714 & 1 & 0.18 \\
$1.00\times10^{-2}$ & 1.4509 & 1 & 3.58 \\
$3.04\times10^{-2}$ (before TP2) & 1.1487 & 1 & 6.04 \\
$3.23\times10^{-2}$ (after TP2) & 1.1487 & 2 & 6.18, 0.47 \\
$9.18\times10^{-2}$ & 1.2946 & 2 & 8.33, 3.15 \\
$0.2182$ (before TP3) & 1.3582 & 2 & 9.79, 4.73 \\
$0.2320$ (after TP3) & 1.3582 & 3 & 9.89, 4.84, 0.43 \\
$0.2754$ & 1.3562 & 3 & 10.16, 5.16, 1.14 \\
\bottomrule
\end{tabular}
\end{table}

\begin{figure*}
\centering
\includegraphics[width=0.85\linewidth]{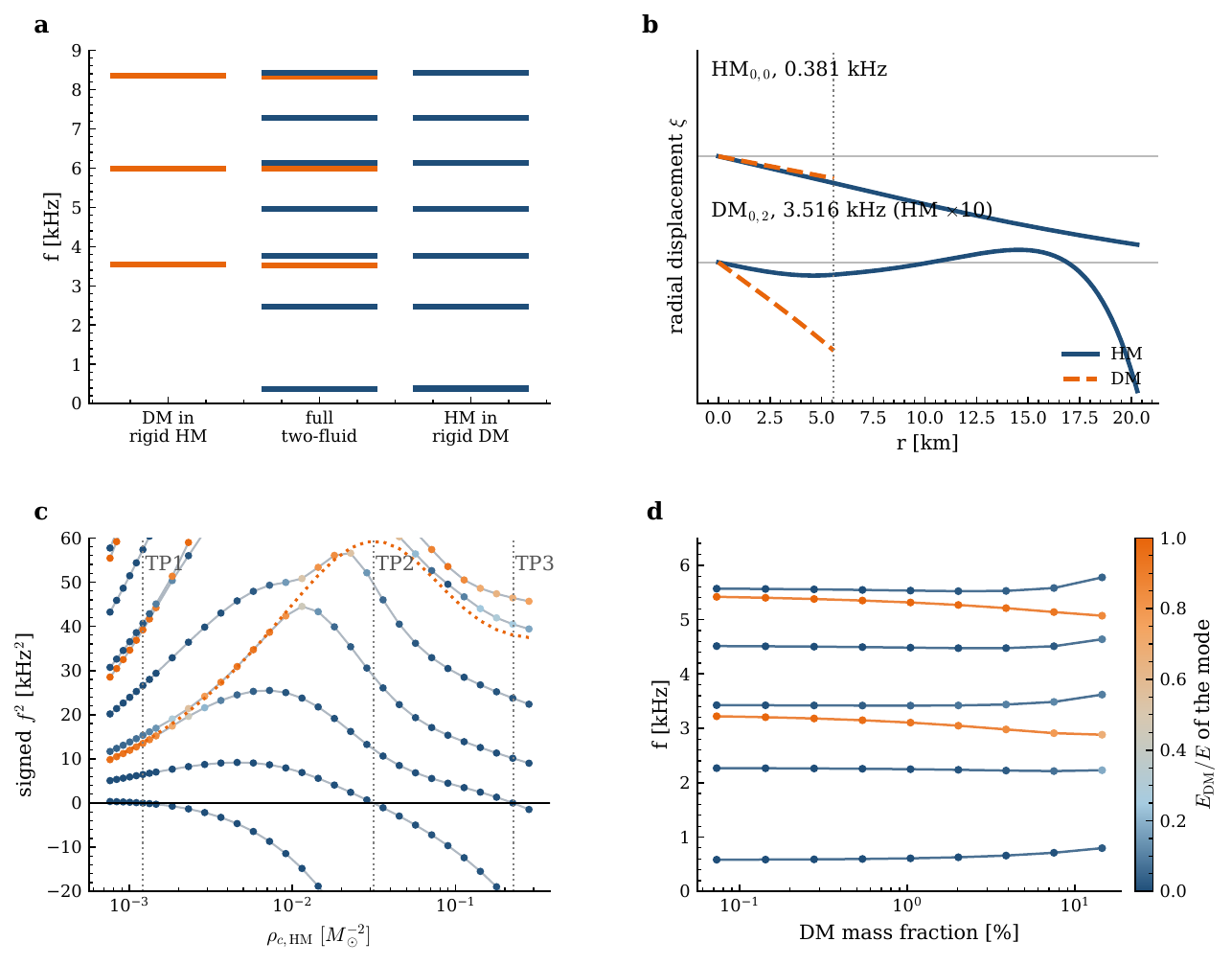}
\caption{The two families of radial modes with the equations of state exchanged, as in Fig.~\ref{fig:families}. (a) Frequencies of the reference star: full problem (centre, coloured by the DM share of the kinetic energy), the DM moving inside a rigid HM (left) and the HM moving with a rigid DM (right). (b) Radial displacements of HM$_{0,0}$ and of the first DM-dominated mode, DM$_{0,2}$ (HM magnified $10\times$); the dotted line is the DM surface. (c) Signed $f^2$ along the fixed-$N_{\rm DM}$ sequence through three turning points (dotted vertical lines); points of neighbouring stars are joined in order of frequency and the dotted orange line is the DM fundamental in a rigid HM. (d) Frequencies against DM mass fraction at fixed $\rho_{c,\rm HM}=7.62\times10^{-4}\,M_\odot^{-2}$.}
\label{fig:swap}
\end{figure*}

\emph{Successive turning points.} Along the fixed-$N_{\rm DM}$ sequence the number of modes with $\omega^2<0$ is $0$, $1$, $2$ and $3$ in the four intervals (Table~\ref{tab:countswap}, searched down to $f=-25$~kHz, and Fig.~\ref{fig:swap}c), as in Table~\ref{tab:count}. It changes by one at each extremum of $N_{\rm HM}$ (the maximum at TP1, the minimum at TP2 and the maximum at TP3), and no mode regains stability. The unstable modes deepen away from the turning point at which they appear, reaching $f^2=-(10.2\,{\rm kHz})^2$ for the fundamental at the end of the sequence. The mode that becomes unstable at each turning point is carried by the dominant fluid: in the first star beyond TP1, TP2 and TP3 its DM energy share is $E_{\rm DM}/E=0.000$, $0.008$ and $0.011$, with $(0,0)$, $(1,0)$ and $(2,1)$ nodes in the (HM, DM) eigenfunctions, and every unstable mode found at the $31$ stars of the sequence has $E_{\rm DM}/E\le0.054$. The DM-dominated modes, including the DM fundamental held up by the HM gravity, stay stable everywhere.

The qualitative results of the main text are the same with the exchanged equations of state: the spectrum splits into HM-dominated and DM-dominated families that are reproduced by holding the other fluid rigid, the zero mode at the first turning point is the HM-dominated fundamental and $\omega_0^2=0$ coincides with $J=0$, and each further turning point of $N_{\rm HM}$ adds one unstable mode of the dominant fluid while the DM family stays stable. The mode that carries the instability is therefore the one of the dominant fluid, whether that fluid is stiffer (main text) or softer than the DM. Quantities such as the DM share of the zero mode, the ratio of displacements in it, the fraction of the DM frequency that comes from the coupling, and the trend of $\rho_{c,\rm HM}(\omega_0^2=0)$ with the DM fraction do depend on the equations of state.

\section{Exchanged equations of state simulation}\label{app:swap_sim}

To validate the numerical set-up we performed two tests on an isolated hadronic star with gravitational mass $1.4\,M_\odot$, i.e.\ with no DM (DM fluid set to atmosphere density throughout the grid). The star is a $\Gamma=2$ polytrope with $K=100\,M_\odot^2$ (in $G=c=1$ units), and it has a central density $\rho_c\simeq7.9\times10^{14}\,\mathrm{g\,cm^{-3}}$ and a radius of $14.16$~km. This is a standard test configuration, and the frequencies of its radial modes are well known from the literature: the fundamental mode ($F$) and the first three overtones ($H1$, $H2$, $H3$) have frequencies of $1.450$, $3.958$, $5.935$ and $7.812$~kHz, respectively \cite{Font2002,Musolino2026}. Both fluids are surrounded by a constant atmosphere of $10^{3}\,\mathrm{g\,cm^{-3}}$ and no perturbation is applied, so the only seed of oscillation is the truncation error of the initial data. All runs are evolved for $50$~ms.

\subsection{Grid convergence}

\begin{figure}
\centering
\includegraphics[width=\columnwidth]{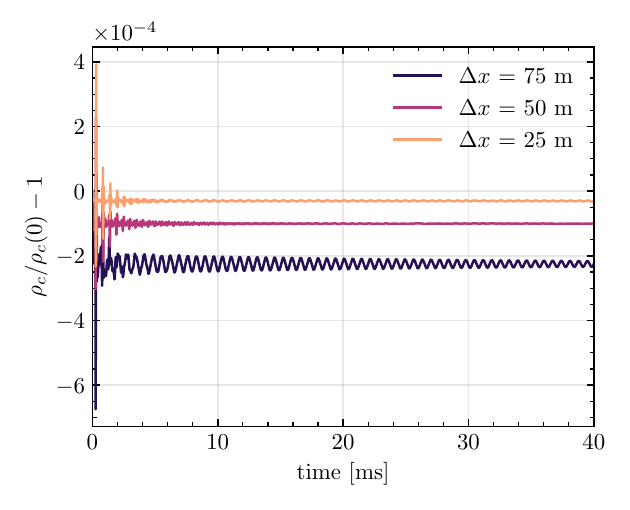}
\caption{Evolution of the central density of an isolated $1.4\,M_\odot$ star for three grid spacings.}
\label{fig:grid_rho}
\end{figure}

\begin{figure}
\centering
\includegraphics[width=\columnwidth]{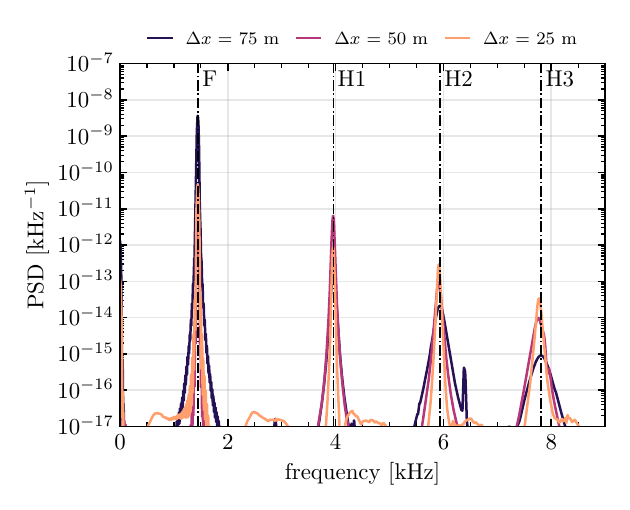}
\caption{PSD of the central density evolution in Fig.~\ref{fig:grid_rho}. The dash-dotted lines mark the frequencies of the $F$, $H1$, $H2$ and $H3$ modes.}
\label{fig:grid_psd}
\end{figure}

We evolve the star with grid spacings $\Delta x = 75$, $50$ and $25$~m. Fig.~\ref{fig:grid_rho} shows the evolution of the central density. The star stays in equilibrium on all grids, with the amplitude of the oscillations of $\rho_c$ below $10^{-3}$ of its initial value. The offset of $\rho_c$ from its initial value decreases with resolution, from $-2.25\times10^{-4}$ ($75$~m) to $-1.0\times10^{-4}$ ($50$~m) and $-3\times10^{-5}$ ($25$~m), which is consistent with approximately second-order convergence. The oscillations also damp with time. Fig.~\ref{fig:grid_psd} shows the power spectral density (PSD) of $\rho_c(t)/\rho_c(0)$. In all cases the peaks lie at the frequencies of the fundamental mode ($F$) and of the first three overtones ($H1$--$H3$), marked by the vertical lines, and their positions do not depend on the resolution. The higher the resolution the more power is found in the overtones, because the coarser grids damp the high-frequency modes more strongly.

\subsection{Exchange of the equations of state}

The two fluids are evolved by the same equations, so the dynamics must not depend on which fluid carries the star. To test this we place the same star in the dark-matter column, set the hadronic column to atmosphere, and exchange the two equations of state, so that the dark fluid is evolved with the hadronic EOS and vice versa. We run this set-up with $\Delta x=50$~m and compare it with the run in which the star is evolved as a hadronic star. Fig.~\ref{fig:swap} shows that the two central-density evolutions coincide: the difference between them is exactly zero over the full $50$~ms of evolution. The code therefore treats the two fluids symmetrically.

\begin{figure}
\centering
\includegraphics[width=\columnwidth]{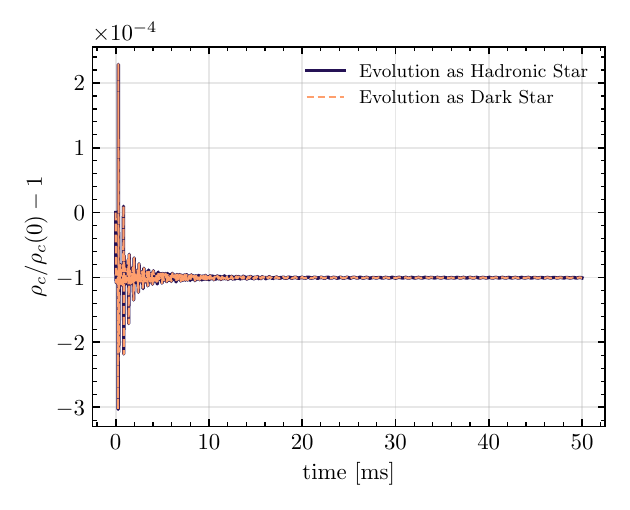}
\caption{Central density of the $1.4\,M_\odot$ star evolved as a hadronic star and as a dark-matter star with the two equations of state exchanged ($\Delta x=50$~m). The curves are indistinguishable.}
\label{fig:swap}
\end{figure}

\end{document}